\documentclass[a4paper,11pt]{article}
\pdfoutput=1
\usepackage{jheppub}
\usepackage[T1]{fontenc}
\usepackage{amsthm}
\usepackage{array}
\usepackage{booktabs}
\usepackage{enumitem}
\usepackage{physics}
\usepackage{comment}
\numberwithin{equation}{section}

\renewcommand{\d}{\mathrm{d}}
\newcommand{\E}{\mathcal{E}}
\newcommand{\Id}{\mathbb{I}}
\newcommand{\Tube}{\mathcal{T}}
\newcommand{\Nh}{\mathcal{N}_h}
\newcommand{\Nnh}{\mathcal{N}_{nh}}

\theoremstyle{plain}
\newtheorem{theorem}{Theorem}
\newtheorem*{citedtheorem}{Theorem}
\newtheorem{proposition}{Proposition}
\newtheorem{lemma}{Lemma}
\newtheorem{corollary}{Corollary}
\theoremstyle{definition}
\newtheorem{definition}{Definition}
\newtheorem{remark}{Remark}

\usepackage{etoolbox}
\newcommand{\theoremlists}{\setlist[enumerate]{topsep=4pt plus 1pt,itemsep=4pt plus 1pt}}
\AtBeginEnvironment{theorem}{\theoremlists}
\AtBeginEnvironment{proposition}{\theoremlists}
\AtBeginEnvironment{lemma}{\theoremlists}
\AtBeginEnvironment{corollary}{\theoremlists}

\makeatletter
\renewenvironment{proof}[1][\proofname]{\par
  \pushQED{\qed}
  \normalfont\topsep6\p@\@plus6\p@\relax
  \trivlist
  \item[\hskip\labelsep\bfseries #1\@addpunct{.}]\ignorespaces
}{
  \popQED\endtrivlist\@endpefalse
}
\makeatother
\newcommand{\proofitem}[1]{\par\medskip\noindent\textit{#1}}

\title{Rigorous bounds on transport for hydrodynamic models}

\author{Alexandre Serantes}
\affiliation{Department of Physics and Astronomy, Ghent University, 9000 Ghent, Belgium}
\emailAdd{alexandre.serantesrubianes@ugent.be}

\abstract{Hydrodynamic models are classical field theories in Minkowski space with a finite number of local degrees of freedom, finite-order local equations of motion, and a hydrodynamic regime in the infrared. Prominent examples are M\"uller--Israel--Stewart (MIS) and Bemfica--Disconzi--Noronha--Kovtun (BDNK) theory, both motivated by the search for a causal and stable formulation of relativistic dissipative hydrodynamics. In linear response around homogeneous and isotropic thermal equilibrium, the modes $\omega(k)$ in each channel are the roots of a polynomial spectral curve $P(\omega,k)$. Building on a determinantal representation theorem of Knese, we show that all roots obey the covariant stability condition $\Im\omega(k)\leq\lvert\Im k\rvert$ for every complex $k$ if and only if $P(\omega,k)$ is the spectral curve of a dissipative symmetric-hyperbolic system whose characteristic speeds are bounded in magnitude by the speed of light. Using this representation, we derive rigorous two-sided bounds on diffusivities and sound attenuation. We also obtain lower bounds on the radius of convergence of the small-momentum expansion for a single hydrodynamic mode and for each branch of a sound pair. Each bound admits a closed-form version in terms of the front speed, the hydrodynamic speeds, and the nonhydrodynamic frequencies at zero momentum. Our bounds do not assume a purely relaxational spectrum, nor even a normal relaxation operator. For some of the upper bounds on diffusivities and sound attenuation, saturation by a mode slower than the front speed forces a sector of the symmetric-hyperbolic realization to decouple and fixes it completely, and with it the mode's dispersion relation at all momenta. For a single diffusive mode, this selects Maxwell--Cattaneo dynamics.}

\begin{document}

\maketitle
\flushbottom

\section{Introduction and summary of results}

Generic interacting many-body quantum systems are expected to thermalize. For local relativistic systems, such as relativistic quantum field theories (QFTs), the late-time and long-distance dynamics is captured by relativistic hydrodynamics, an infrared effective field theory (IR EFT) for the behavior of the conserved densities and their associated fluxes.

The coupling constants of this IR EFT, known as \emph{transport coefficients}, provide the bridge between microscopic and macroscopic physics. As in any EFT, these coefficients must either be determined experimentally or computed from the underlying microscopic theory. The latter approach is often out of reach at generic interaction strength, even when the microscopic theory is known in full, owing to the difficulties in computing real-time quantum dynamics. Quantum chromodynamics (QCD) is a famous example: its Lagrangian is known, yet computing transport coefficients such as the shear viscosity $\eta$ from it remains a major challenge. 

A longstanding question is how far fundamental principles constrain the values that transport coefficients can take within a given class of microscopic theories. Such constraints, or \emph{bounds on transport}, play a role analogous to the uncertainty principle in quantum mechanics: they apply to any theory in the class without solving for its real-time dynamics, and they are most informative when the theory in question nearly saturates them. A paradigmatic example is the Kovtun--Son--Starinets conjecture~\cite{Kovtun:2004de}, which posits that the specific shear viscosity obeys $\eta/s \geq 1/(4\pi)$ in natural units. Saturation is attained in a broad class of isotropic holographic plasmas described by classical Einstein gravity, although the inequality is not universal~\cite{Brigante:2008,Kats:2009}. For QCD, the minimum of the temperature-dependent $\eta/s$ inferred from high-energy nuclear collisions is close to the holographic value~\cite{Bernhard:2019}. 

Recent years have seen substantial progress on such bounds from complementary angles, including Planckian bounds on dissipation and equilibration~\cite{Zaanen:2004,Hartnoll:2015,Blake:2016,Lucas:2019,Hartnoll:2022,Delacretaz:2023pxm,Qi:2026vht} and bounds from locality, causality and analyticity~\cite{Hartman:2017hhp,Han:2018,Grozdanov:2021,Heller:2022ejw,Heller:2023jtd,Creminelli:2026bgb,Pajer:2026qtt}.
Most relevantly for the present work, Ref.~\cite{Hartman:2017hhp} argued that compatibility between diffusive transport and a finite propagation speed leads to an upper bound of the form $D\lesssim v^2\tau$, with $D$ a diffusivity, $v$ a characteristic velocity, and $\tau$ a local equilibration time. Rigorous bounds were subsequently obtained in~\cite{Heller:2022ejw,Heller:2023jtd}. They use the fact that microcausality and temperedness make retarded Green's functions $G_R(\omega,\mathbf{k})$ analytic in the forward tube $\Im\omega>\lvert\Im\mathbf{k}\rvert$ of complex momentum space, where the imaginary part of the four-momentum is future timelike. Their singularities, or \emph{modes}, $\omega=\omega(\mathbf{k})$, therefore lie outside the tube and obey the fundamental inequality
\begin{equation}\label{eq:causality_vec}
\Im \omega(\mathbf{k}) \leq \lvert\Im \mathbf{k}\rvert, \quad \forall\,\mathbf{k} \in \mathbb{C}^{d-1},
\end{equation}
where $d$ is the spacetime dimension. An intuitive way to understand the inequality \eqref{eq:causality_vec} is as follows: if the mode had $\Im\omega(\mathbf{k})>\lvert\Im\mathbf{k}\rvert$, a suitable Lorentz boost would then give $\Im\mathbf{k}'=0$ and $\Im\omega'(\mathbf{k}')>0$, corresponding to an exponentially growing excitation at real spatial momentum~\cite{Gavassino:2023myj}. For this reason, \eqref{eq:causality_vec} is also referred to as the \emph{covariant stability} condition.

We will consider linearized perturbations around a homogeneous and isotropic thermal state. Such linearized perturbations decompose into independent channels classified by their transformation under rotations preserving the wave vector $\mathbf{k}$. We choose the wave vector along a fixed real unit vector $\mathbf{n}$, $\mathbf{k}=k\mathbf{n}$, and analytically continue the signed component $k$ to the complex plane, writing the modes as $\omega=\omega(k)$.\footnote{Opposite sound branches may be exchanged under $k\to-k$.} On this complex momentum slice the imaginary parts of $\mathbf{k}$ and $k$ have the same modulus, so \eqref{eq:causality_vec} becomes
\begin{equation}\label{eq:causality}
\Im\omega(k)\leq\lvert\Im k\rvert, \quad \forall\, k \in \mathbb{C}.
\end{equation}
For isotropic states no information is lost by restricting to this slice.\footnote{For $d\geq3$, the full spectral determinant is invariant under complex rotations and therefore depends on $\mathbf{k}$ only through $\mathbf{k}\cdot\mathbf{k}=\kappa^2$. Write $\mathbf{k}=\mathbf{a}+i\mathbf{b}$ and $\kappa=\alpha+i\beta$. The relations $\mathbf{a}^2-\mathbf{b}^2=\alpha^2-\beta^2$ and $\mathbf{a}\cdot\mathbf{b}=\alpha\beta$ imply $|\mathbf{b}|\geq|\beta|$: otherwise $|\mathbf{a}|<|\alpha|$, and then $|\mathbf{a}\cdot\mathbf{b}|<|\alpha\beta|$. Hence $\lvert\Im\mathbf{k}\rvert\geq\lvert\Im\kappa\rvert$, and \eqref{eq:causality} on the real-direction slice implies \eqref{eq:causality_vec} for all complex $\mathbf{k}$. For $d=2$ the slice is all of momentum space.} Equation \eqref{eq:causality}, when combined with the assumption that hydrodynamic mode frequencies are analytic at $k=0$, leads to the \emph{hydrohedron}~\cite{Heller:2023jtd}: a universal convex geometry in the infinite-dimensional space spanned by the transport coefficients appearing in hydrodynamic dispersion relations, which contains the landscape of consistent non-fluctuating relativistic theories of transport.

The motivation behind this work is to make progress on three questions that~\cite{Heller:2022ejw,Heller:2023jtd} left open: 
\begin{enumerate}
\item[(1)] The universality of the hydrohedron comes at a price: the bounds on transport giving rise to it are expressed in units of the convergence radius $R$ of the small-momentum expansion of the mode's dispersion relation. This radius can be thought of as the natural ultraviolet (UV) cutoff of the on-shell gradient expansion of the mode,\footnote{Unless stated otherwise, to simplify our discussion we assume that, throughout its convergence disk, the dispersion relation is realized by a mode of the microscopic theory. In strongly coupled holographic theories this is usually the case~\cite{Gavassino:2026acausal}; the residue of the mode in a given correlator can still vanish at isolated pole-skipping points, as in the shear and sound channels of strongly coupled $\mathcal{N}=4$ supersymmetric Yang--Mills theory~\cite{Grozdanov:2019uhi}. It might not hold in kinetic theory. The hydrohedron bounds then hold with $R$ replaced by the \emph{validity radius}, the radius of the largest disk in which the dispersion relation is realized within the theory~\cite{Gavassino:2026acausal}. In the hydrodynamic models considered in this work every root of the spectral curve is a mode, and this subtlety does not arise. 
} and it subsumes the dependence on dimension, coupling strength, and thermodynamic potentials. A general relation between this microscopic scale and independently accessible ones remains to be established.
\item[(2)] It is unknown whether the additional structure of specific classes of non-fluctuating QFTs can be leveraged to obtain causality-based bounds on transport tighter than the universal ones encoded in the hydrohedron.  
\item[(3)] The bounds on transport obtained in Ref.~\cite{Heller:2023jtd} arise both from a moment problem and from a local analysis around $k=0$. The formal dispersion relations saturating the moment bounds studied there violate covariant stability somewhere in the complex $k$-plane; the local bounds, on the other hand, 
can be saturated by covariantly stable modes. In particular, saturation
of the bound on the speed of sound fixes the full dispersion relation to
$\omega_\pm(k)=\pm k$. If tighter bounds as in (2) exist, one would like to know whether saturating them singles out specific microscopic theories
with nontrivial dynamics.
\end{enumerate}
Holographic QFTs in the 't Hooft limit provide a natural arena in which to explore these questions, and doing so is the long-term goal that motivates this work. Here we take a step back and restrict ourselves to classical field theories in $d$-dimensional Minkowski space with (i) a finite number of degrees of freedom per spacetime point and (ii) equations of motion involving finitely many derivatives. Theories of this kind with a hydrodynamic regime in the IR are known as \emph{hydrodynamic models}. They include popular approaches that extend classical relativistic hydrodynamics beyond its strict IR regime, with the aim of providing a well-defined initial-value problem suitable for practical applications. As such, they play a key role in the phenomenological modeling of dissipative relativistic fluids, including the quark-gluon plasma formed in high-energy nuclear collisions. Examples include M\"uller--Israel--Stewart (MIS) theory~\cite{Muller:1967,Israel:1979}, Bemfica--Disconzi--Noronha--Kovtun (BDNK) theory~\cite{Bemfica:2018,Bemfica:2019,Kovtun:2019hdm}, and their generalizations.

In this setting, we answer questions (1), (2) and (3): 
\begin{enumerate}
\item[(1)] We will find rigorous lower bounds on $R$ for both a single hydrodynamic mode and a pair of sound modes, with explicit expressions involving the front speed, the spectrum of nonhydrodynamic modes at zero momentum and, in the latter case, also the speed of sound. 
\item[(2)] We will find new two-sided bounds on diffusivities and sound attenuation that hold in any covariantly stable hydrodynamic model and do not follow from the hydrohedron.  
\item[(3)] Finally, we will demonstrate that the upper bounds in a family of these new two-sided bounds are rigid: for a mode strictly slower than the front speed, saturating one of them completely constrains a sector of the theory and identifies it with a well-known hydrodynamic model with nontrivial dynamics. 
\end{enumerate}
For purely relaxational spectra, i.e., spectra in which $\omega(k)$ is imaginary whenever $k$ is, Gavassino has already answered question (2) in the affirmative. His setting is that of systems of finite or infinite dimension with a self-adjoint relaxation operator, a bounded self-adjoint streaming operator and a gapped nonhydrodynamic sector, as realized in weakly coupled kinetic theories whose collision operator has a spectral gap~\cite{Gavassino:2026seq,Gavassino:2026diamond}. On question (1), he proved, under his assumptions on the collision operator, that in relativistic kinetic theory with a gapped nonhydrodynamic sector every hydrodynamic mode has a nonzero convergence radius, which for shear waves is at least half the gap~\cite[Theorem~1]{Gavassino:2024conv}. For purely relaxational spectra, he then bounded from below the radius of validity of hydrodynamics along imaginary momenta~\cite[Eq.~(16)]{Gavassino:2026seq}. An explicit lower bound on the convergence radius of each sound mode in the complex momentum plane was not obtained. He also exhibited models that saturate his bounds: Maxwell--Cattaneo theory for the diffusivity, and a four-component model for the sound attenuation. Our work is complementary to his in two respects. First, while the theories we consider are finite-dimensional, our results are completely agnostic about the particular form of the spectrum of collective excitations beyond the basic requirement of covariant stability. In particular, we cover the case of non-normal relaxation, which we view as a stepping stone towards holographic QFTs, whose quasinormal-mode problems have been found to be strongly non-normal in the channels and norms studied so far~\cite{Arean:2023,Cownden:2024,Carballo:2024,Carballo:2025,Garcia-Farina:2026qug}. Second, on question (3) we supply the converse, which turns saturation into an if and only if statement: a mode saturates the bounds of ours that generalize his if and only if it belongs to a copy of the saturating model that decouples from all the other fields.\footnote{More precisely, this holds for modes slower than the front speed. The fields in question are those of a first-order system with the same spectral curve as the model, so that this spectral curve factorizes and, for the mode to saturate the bound, the copy must have the same front speed and the same relaxation time as that system.} 

\paragraph{Summary of results.} Because a hydrodynamic model has a finite number of local degrees of freedom and finite-order local equations of motion, its modes in a given channel are the roots of a polynomial spectral curve $P(\omega,k)$.\footnote{We assume that, once constraints have been eliminated and any gauge freedom has been fixed, the linearized equations of the channel form a square system whose Fourier symbol has a determinant that does not vanish identically. The spectral curve $P$ is this determinant.} We call $P$ \emph{covariantly stable} if all of its roots satisfy \eqref{eq:causality}. Our first main result characterizes covariantly stable polynomial spectral curves completely. It is the structural result on which our answers to questions (1), (2) and (3) rest. 

\begin{center}
\setlength{\fboxsep}{.02\columnwidth}
\setlength{\fboxrule}{0.6pt}
\fbox{
\parbox{.93\columnwidth}{
\begin{theorem}[Knese~\cite{Knese:2019}; Baran, Pikul, Woerdeman and Wojtylak~\cite{Baran:2026}]\label{thm:main}
A nonconstant polynomial $P(\omega,k)$ is covariantly stable if and only if it can be represented as
\begin{equation}\label{eq:representation}
P(\omega, k) = c \det\left(- i \omega \Id + i k V + H\right),
\end{equation}
where $c\neq0$ and $V$, $H$ are $n\times n$ matrices, with $n=\deg P$, such that the velocity operator $V$ is Hermitian with operator norm at most one, and the relaxation operator $H$ is accretive:
\begin{equation}\label{eq:VH_conditions}
V=V^\dagger,\qquad \norm{V}\leq1,\qquad \Re H\succeq0 .
\end{equation}
If, moreover, $P$ has real coefficients as a polynomial in $-i\omega$ and $ik$, then $V$ and $H$ can be chosen real.
\end{theorem}
}}
\end{center}

\noindent Here $X\succeq0$ means that $X$ is positive semidefinite, and
\begin{equation}
\Re X = \frac{X + X^\dagger}{2},\qquad \norm{X} = \sup_{\mathbf y\neq0} \frac{\norm{X \mathbf y}}{\norm{\mathbf y}},\qquad \norm{\mathbf y} = \sqrt{\mathbf y^\dagger \mathbf y}.
\end{equation}
We call any pair $(V,H)$ as in \eqref{eq:representation} an \emph{admissible realization} of $P$.

The hard direction of Theorem~\ref{thm:main} is a reformulation, in the variables of the causality problem, of a determinantal representation theorem of Knese for polynomials with no zeros in the product of two upper half-planes~\cite{Knese:2019}: in the light-cone variables $\omega\pm k$, the forward tube $\Im \omega > \lvert\Im k\rvert$ becomes such a product. Knese's theorem rests on the contractive determinantal representation of polynomials with no zeros in the open bidisk, due to Grinshpan, Kaliuzhnyi-Verbovetskyi, Vinnikov and Woerdeman~\cite{grinshpan2016stable}, which extends Kummert's representation for the closed bidisk~\cite[Theorem~1]{Kummert:2002}, with a systems-theoretic precursor in~\cite{Kummert:1989}. The real version of Knese's theorem, which gives the last statement of Theorem~\ref{thm:main}, was recently established by Baran, Pikul, Woerdeman and Wojtylak~\cite{Baran:2026}. See e.g.~\cite{Borcea:2008,Helton:2007,Lewis:2005} for determinantal representations of stable and hyperbolic polynomials more generally.

In position space, \eqref{eq:representation} is the spectral curve of the first-order system
\begin{equation}\label{eq:aux_system}
(\partial_t + V \partial_x + H)\psi = 0.
\end{equation}
This is a symmetric-hyperbolic system~\cite{Friedrichs:1954} with a dissipative relaxation term. 
The eigenvalues of $V$ are its characteristic speeds, and they are fixed by the principal part of $P$. In particular, as we demonstrate in Corollary~\ref{cor:principal},  
\begin{equation}
\nu \equiv \norm{V}
\end{equation}
is the largest characteristic speed in absolute value, i.e., the front speed,\footnote{The spectral curve $P$ describes one channel, and $\nu$ is the front speed of that channel. The front speed of the full model is the largest of the front speeds of its channels, and our bounds hold channel by channel, each with its own $\nu$.} and it does not depend on the choice of realization. The same corollary recovers the causality criteria of Hoult and Kovtun~\cite{Hoult:2023caus}. It also shows that the causality inequality improves itself: every mode of a covariantly stable polynomial spectral curve obeys $\Im\omega(k)\leq\nu\lvert\Im k\rvert$, so that the light cone in \eqref{eq:causality} can be replaced by the cone of the characteristic speeds.

Theorem~\ref{thm:main} thus states that the linearized dynamics of a hydrodynamic model is covariantly stable precisely when its spectral curve is that of a dissipative symmetric-hyperbolic system whose characteristic speeds are bounded by the speed of light. This makes precise, at the level of spectral curves, the expectation of~\cite{Gavassino:2023symhyp} that linearized relativistic hydrodynamics is symmetric hyperbolic.\footnote{The argument of~\cite{Gavassino:2023symhyp} rests on the Onsager--Casimir principle and assumes the absence of macroscopic magnetic fields and spins.} It should be emphasized that Theorem~\ref{thm:main} is ultimately a statement about the spectral curve: given a hydrodynamic model with a covariantly stable spectral curve, what Theorem~\ref{thm:main} guarantees is the existence of a dissipative symmetric-hyperbolic system that realizes this spectral curve. Whether the original model is a dissipative symmetric-hyperbolic system in its own variables is a different question, and Appendix~\ref{sec:hyperbolicity} gives two examples in which it is not.

For purely relaxational spectra, Gavassino obtained first-order systems with Hermitian $V$ and $H$ from the Lax conjecture~\cite{Gavassino:2026seq,Lewis:2005,Helton:2007}. Theorem~\ref{thm:main} does not assume this property. It covers spectra that are not purely relaxational even when $H$ can be chosen normal, as in the Goldstone model of Section~\ref{sec:goldstones} when its gapped modes oscillate at zero momentum, and also allows $H$ to be non-normal, which is essential: conformal BDNK sound is covariantly stable in its causal region, but none of its admissible realizations has a normal $H$ (Proposition~\ref{prop:BDNK_nonnormal}). These three cases, purely relaxational spectra, spectra that are not purely relaxational but admit a normal $H$, and spectra that admit none, organize our examples in Section~\ref{sec:examples}.

As we establish in Corollary~\ref{cor:current}, any system of the form \eqref{eq:aux_system} with $(V,H)$ admissible carries a positive, future-directed causal current with nonpositive divergence. This current is boost invariant: boosts along the slice map admissible realizations to admissible realizations of the boosted spectral curve, extending a transformation of Gavassino~\cite{Gavassino:2026seq} to non-Hermitian $H$, and the current constructed in the boosted frame is the same vector field (Lemma~\ref{lem:boost}). This current parallels the information current of~\cite{Gavassino:2022}, which links thermodynamic stability and causality. Up to normalization, it coincides with the information current of Maxwell--Cattaneo theory~\cite{Gavassino:2022}, with the relaxation entropy for the linearized Jin--Xin system~\cite{Chen:1994,BessemoulinChatard:2025}, with the current of $H-\mu N$ for the Goldstone model, and with the established Israel--Stewart information current for conformal MIS theory~\cite{Hiscock:1983,Gavassino:2021Gibbs,Gavassino:2022}.

The kernel of $H$ splits every admissible realization into a hydrodynamic sector, whose dimension equals the number of modes that vanish at zero momentum, and a nonhydrodynamic one. On the nonhydrodynamic sector, $H$ restricts to an invertible accretive matrix $H_{nh}$ (Lemma~\ref{lem:kernel}). Its eigenvalues are $i\Omega_n$, where the $\Omega_n$ are the nonhydrodynamic frequencies at zero momentum, i.e., the nonzero roots of $P(\omega,0)$, and $\gamma_n\equiv-\Im\Omega_n\geq0$ are their damping rates. Integrating out the nonhydrodynamic sector exactly, in the frequency-space form of the Mori--Zwanzig projection~\cite{Mori:1965,Zwanzig:1961}, yields the memory matrix
\begin{equation}
\widetilde{\mathcal M}(\omega, k) = \Phi^{\dagger}(-i\omega \Id + i k V_{nh} + H_{nh})^{-1}\Phi,
\end{equation}
where $\Phi$ is the block of $V$ that couples the two sectors and $V_{h}$, $V_{nh}$ are the compressions of $V$ to the hydrodynamic and nonhydrodynamic sectors. Near the origin of the $(\omega,k)$ plane the spectral equation becomes
\begin{equation}
\det[-i\omega \Id + i k V_{h} + k^2 \widetilde{\mathcal M}(\omega, k)] = 0,
\end{equation}
and the diffusivity matrix is the value of the memory matrix at the origin,
\begin{equation}\label{D_def_appetizer}
\mathcal{D} = \widetilde{\mathcal M}(0,0) = \Phi^\dagger H_{nh}^{-1} \Phi.
\end{equation}
This is the first Chapman--Enskog correction of Chen, Levermore and Liu for hyperbolic relaxation systems~\cite{Chen:1994}. The diffusivities are therefore fixed by the nonhydrodynamic sector, through its inverse relaxation operator and its coupling to the hydrodynamic modes. The memory matrix is positive-real, and it is the transform of a retarded kernel supported in $|x|\leq\nu t$ (Corollaries~\ref{cor:posreal} and~\ref{cor:causal}), in line with the microcausality--analyticity theorem discussed in~\cite{Creminelli:2026}. Its poles are modes of the nonhydrodynamic sector alone. At real momentum, the damping rates of all modes add up to the total damping rate at zero momentum, which therefore bounds each of them (Lemma~\ref{lem:damping}). 

In the rest of this summary we take $\nu>0$ and a nonhydrodynamic sector with at least one mode; otherwise the hydrodynamic modes are exactly linear in $k$. The natural time scale of the nonhydrodynamic sector is
\begin{equation}
\tau_\star = \norm{H_{nh}^{-1}} = \frac{1}{\sigma_{\min}(H_{nh})},
\end{equation}
the inverse of the smallest singular value of $H_{nh}$. Unlike $\nu$, $\tau_\star$ depends on the chosen realization (Section~\ref{sec:realization_dependence}), and hence it acquires an operational meaning only once the variables of the realization have been identified with physical fields and sources. Its dependence on the realization is, however, confined to a window fixed by the zero-momentum spectrum. Let $\check\tau_\star$ be the smallest value of $\tau_\star$ over the admissible realizations of $P$, and let $\hat\tau_\star$ be the largest value of $\norm{X^{-1}}$ among the accretive matrices $X$ with eigenvalues $i\Omega_n$, which depends on the $\Omega_n$ alone. Every admissible realization obeys (Lemma~\ref{lem:tau_star} and Propositions~\ref{prop:tauP} and~\ref{prop:tauOmega})
\begin{equation}
\frac{1}{\min_n|\Omega_n|}\leq\check\tau_\star\leq\tau_\star\leq\hat\tau_\star\leq\tau_\Omega\leq\sqrt2\,\sum_n\frac{1}{|\Omega_n|} ,
\end{equation}
where $\hat\tau_\star$ is the norm of an explicit triangular matrix built from the $\Omega_n$, given in \eqref{eq:T_Omega}, and $\tau_\Omega$, given in \eqref{eq:tauOmega}, is a closed-form upper bound on it. The lower end of the window is attained, $\tau_\star=1/\min_n|\Omega_n|$, if $H_{nh}$ is normal and, for $2\times2$ $H_{nh}$, only then. Unless at least two of the $\Omega_n$ are damped, $H_{nh}$ is normal and all these time scales up to $\tau_\Omega$ coincide. Every bound below that contains $\tau_\star$ therefore implies one that depends on $P$ alone, through the front speed, the hydrodynamic speeds and the roots of $P(\omega,0)$.

Table~\ref{tab:bounds} collects our bounds. We present them in the order of the three questions.
\begin{table}[h!]
\centering
\small
\renewcommand{\arraystretch}{1.5}
\begin{tabular}{@{}p{0.27\textwidth}p{0.46\textwidth}>{\raggedright\arraybackslash}p{0.20\textwidth}@{}}
\toprule
Hydrodynamic sector & Bound & Saturated by \\
\midrule
general, \newline diffusivity matrix $\mathcal D$ & $\norm{\mathcal D}\leq\nu^2\tau_\star$ \newline $0\preceq\Re\mathcal D \preceq(\nu^2\Id-V_h^2)\min\big\{\tau_\star,\sum_n\gamma_n/|\Omega_n|^2\big\}$ & Goldstone model~\cite{Minami:2018} \\
single diffusive mode, \newline $\omega=-iDk^2+\ldots$ & $0\leq D\leq\nu^2\min\big\{\tau_\star,\ \sum_n\gamma_n/|\Omega_n|^2\big\}$ & Maxwell--Cattaneo~\cite{Cattaneo:1948,Vernotte:1958} \\
single drifting mode, \newline $\omega=v_hk-iDk^2+\ldots$ & $0\leq D\leq(\nu^2-v_h^2)\min\big\{\tau_\star,\ \sum_n\gamma_n/|\Omega_n|^2\big\}$ & linearized Jin--Xin system~\cite{Jin:1995} \\
sound pair, \newline $\omega_\pm=\pm c_sk-\tfrac{i}{2}\Gamma_sk^2+\ldots$ & $0\leq\Gamma_s\leq(\nu^2-c_s^2)\min\big\{2\tau_\star,\ \sum_n\gamma_n/|\Omega_n|^2\big\}$ & pair of Jin--Xin systems~\cite{Gavassino:2026seq} \\
sound pair, a density with \newline purely hydrodynamic flux & $0\leq\Gamma_s\leq(\nu^2-c_s^2)\min\big\{\tau_\star,\ \sum_n\gamma_n/|\Omega_n|^2\big\}$ & conformal MIS theory~\cite{Muller:1967,Israel:1979} \\
single mode & $R\geq 1/(2\nu\tau_\star)\geq1/(2\nu\tau_\Omega)$ & Maxwell--Cattaneo \\
sound pair, each mode & $R_\pm\geq\min\{1,2c_s/\nu\}/(2\nu\tau_\star)$ \newline $\phantom{R_\pm}\geq\min\{1,2c_s/\nu\}/(2\nu\tau_\Omega)$ & pair of Jin--Xin systems, \newline model \eqref{eq:R_sound_example} \\
\bottomrule
\end{tabular}
\caption{Summary of our bounds. The first column specifies the hydrodynamic sector, the second gives the bounds, and the third names a model that saturates them. Here $\nu$ is the front speed, $\tau_\star=\norm{H_{nh}^{-1}}$ is the time scale of the nonhydrodynamic sector of an admissible realization, $\Omega_n$ are the nonhydrodynamic frequencies at zero momentum, $\gamma_n=-\Im\Omega_n\geq0$, and $\tau_\Omega\geq\tau_\star$ is a closed-form function of the $\Omega_n$, given in \eqref{eq:tauOmega}, so that every bound with $\tau_\star$ implies one that depends on $P$ alone. Rows 1--5 bound the diffusivities and the sound attenuation (Propositions~\ref{prop:general}, \ref{prop:1d} and~\ref{prop:sound}). In row 1, the eigenvalues of $V_h$ are the hydrodynamic speeds. Rows 2--5 assume real equations of motion, rows 4 and 5 parity invariance, and row 5 a realization in which a conserved density has a purely hydrodynamic flux. Rows 6 and 7 bound the convergence radii of the small-momentum expansions (Propositions~\ref{prop:R} and~\ref{prop:R_sound}). The models in the last column saturate the bound with $\tau_\star$ of their row (in row 1, the bound on $\norm{\mathcal D}$; in row 7, the first model for $\nu/2\leq c_s<\nu$ and the second for $c_s<\nu/2$), and are discussed in Section~\ref{sec:examples}, except the model \eqref{eq:R_sound_example}, which is discussed in Section~\ref{sec:R}. By Proposition~\ref{prop:rigidity}, for hydrodynamic speeds below $\nu$ the bounds with $\tau_\star$ in rows 2--5 are saturated only by these models, with a general speed of sound in row 5 and up to fields that decouple in the realization.}
\label{tab:bounds}
\end{table}

\emph{Question (1): the convergence radius.} When the hydrodynamic sector consists of a single mode, diffusive or drifting, its small-momentum expansion has convergence radius
\begin{equation}
R \geq R_\star \equiv \frac{1}{2 \nu \tau_\star},
\end{equation}
saturated by Maxwell--Cattaneo theory. Gavassino obtained a bound of the same form for shear waves in relativistic kinetic theory, with the speed of light and the relaxation time of the gap in place of $\nu$ and $\tau_\star$~\cite[Theorem~1]{Gavassino:2024conv}, and, for purely relaxational spectra, for the mode of a single conserved charge~\cite[Eq.~(23)]{Gavassino:2026boosts} and along imaginary momenta~\cite[Eq.~(16)]{Gavassino:2026seq}, where he combined it with the hydrohedron. Here $R\geq R_\star$ follows from the classical analytic perturbation theory of Kato~\cite{Kato:1995}, with a resolvent bound on $H$ as the only input specific to our setting. The proof also shows that the mode stays inside the frequency disk of radius $1/(2\tau_\star)$ throughout the momentum disk of radius $R_\star$, which bounds every Taylor coefficient of the dispersion relation. Since the mode is analytic and covariantly stable in this disk, the infinite hierarchy of hydrohedron bounds~\cite{Heller:2022ejw,Heller:2023jtd} also applies with $R$ replaced by $R_\star$, each bound under its own assumptions on the Taylor coefficients of the mode. In this class of theories they thus become bounds expressed through the front speed and $\tau_\star$, instead of the a priori unknown radius $R$. Combined with $\tau_\star\leq\hat\tau_\star\leq\tau_\Omega$, this gives
\begin{equation}
R \geq R_\Omega \equiv \frac{1}{2\nu\tau_\Omega},
\end{equation}
a lower bound that is independent of the realization and in closed form: it involves only the front speed and the nonhydrodynamic frequencies at zero momentum (Corollary~\ref{cor:R_intrinsic}). Maxwell--Cattaneo theory saturates it. With $R_\Omega$ in place of $R_\star$, the hydrohedron bounds acquire both properties. For hydrodynamic models with a single hydrodynamic mode, this is the relation asked for in question (1). 

When the hydrodynamic sector consists of two sound modes, with speeds $\pm c_s$, the convergence radius of each of them obeys
\begin{equation}
R_\pm\geq\varkappa R_\star,\qquad \varkappa\equiv\min\{1,2c_s/\nu\}
\end{equation}
(Proposition~\ref{prop:R_sound}). The factor $\varkappa$ is the price of a possible collision between the two modes: at nonzero momentum they can collide below $R_\star$ only if $c_s<\nu/2$, and then never below $(2c_s/\nu)R_\star$. The hydrohedron bounds therefore apply to each sound mode with $\varkappa R_\star$ or $\varkappa R_\Omega$ in place of $R$. This extends the answer to question (1) to sound.

\emph{Question (2): bounds on transport.} For real equations of motion and a single diffusive mode, with dispersion relation $\omega(k)=-iDk^2+\ldots$, the hydrohedron with $R\geq R_\star$ gives $D\leq\frac{32}{3\pi}\nu^2\tau_\star$, as in~\cite[Eq.~(24)]{Gavassino:2026seq}. The realization gives a stronger bound directly,
\begin{equation}
0 \leq D \leq \nu^2 \tau_\star.
\end{equation}
This is a rigorous analog of the bound of~\cite{Hartman:2017hhp}, with the front speed in the role of $v$ and $\tau_\star$ in that of the equilibration time. There is also a version that depends on $P$ alone,
\begin{equation}
D\leq\nu^2\sum_n\frac{\gamma_n}{|\Omega_n|^2},\qquad \gamma_n=-\Im\Omega_n .
\end{equation}
For a drifting mode, $\omega(k)=v_hk-iDk^2+\ldots$, both bounds hold with $\nu^2$ replaced by $\nu^2-v_h^2$, and for a general hydrodynamic sector the diffusivity matrix obeys
\begin{equation}
\norm{\mathcal D}\leq\nu^2\tau_\star,\qquad 0\preceq\Re\mathcal D\preceq(\nu^2\Id-V_h^2)\,\min\Big\{\tau_\star,\ \sum_n\frac{\gamma_n}{|\Omega_n|^2}\Big\} ,
\end{equation}
where the eigenvalues of $V_h$ are the hydrodynamic speeds. For real, parity-invariant equations of motion and a hydrodynamic sector consisting of a pair of sound modes,
\begin{equation}
\omega_\pm = \pm c_s k - \frac{i}{2}\Gamma_s k^2 + O(k^3),\qquad 0 \leq \frac{\Gamma_s}{2} \leq (\nu^2-c_s^2) \tau_\star,
\end{equation}
which improves by a factor of two for realizations in which some combination of the two conservation laws has a purely hydrodynamic flux, as in our realizations of MIS and BDNK sound. In addition, 
\begin{equation}
\Gamma_s\leq(\nu^2-c_s^2)\sum_n\gamma_n/|\Omega_n|^2,     
\end{equation}
a bound with no factor of two that depends on $P$ alone and requires no condition on the realization. These bounds quantify the subcharacteristic condition of hyperbolic relaxation systems~\cite{Liu:1987,Chen:1994}. Hydrodynamic speeds cannot exceed the front speed, and dissipation is controlled by the gap $\nu^2-c_s^2$. In particular, a hydrodynamic mode whose speed equals the front speed is exactly linear, with no dissipative corrections (Corollary~\ref{cor:trivial}), which, for hydrodynamic models, extends the $c_s=1$ result of~\cite{Heller:2023jtd}, anticipated at leading order in~\cite{Gavassino:2023myj}, to modes whose speed equals $\nu$.

Our bounds generalize the corresponding rigorous bounds found by Gavassino for purely relaxational spectra~\cite{Gavassino:2026seq} to finite-dimensional systems that are not purely relaxational, with normal $H_{nh}$, as in the Goldstone model when its gapped modes oscillate at zero momentum (Section~\ref{sec:goldstones}), or non-normal $H_{nh}$, as in conformal BDNK sound (Section~\ref{sec:BDNK}). They answer question (2): the additional structure of hydrodynamic models, namely the realization of Theorem~\ref{thm:main}, gives bounds on transport that the hydrohedron does not contain.

\emph{Question (3): saturation.} Every upper bound with $\tau_\star$ in Table~\ref{tab:bounds} is saturated by an explicit model, so none can be improved as a bound in terms of the quantities that appear in it: the front speed, $\tau_\star$ and, in rows 3--5, the speed of the mode. In rows 2--5 the converse also holds for hydrodynamic speeds below $\nu$, so that saturation of these bounds is an if and only if statement. This is our answer to question (3) (Proposition~\ref{prop:rigidity}). For real equations of motion, a single hydrodynamic mode with $|v_h|<\nu$ that saturates the bound on its diffusivity is exactly the mode of the linearized Jin--Xin system, which is Maxwell--Cattaneo theory for a mode at rest. It belongs to a copy of this system that decouples from all the other fields of the realization, and its convergence radius is exactly $R_\star$. Likewise, a pair of sound modes with $c_s<\nu$ that saturates the bound on $\Gamma_s$ belongs to a pair of Jin--Xin systems or, for the improved bound, to MIS sound. Saturation thus fixes a sector of the realization, and with it a factor of the spectral curve and the saturating modes at all momenta. Unlike the formal dispersion relations that saturate the moment bounds of Ref.~\cite{Heller:2023jtd}, the saturating models are covariantly stable for all complex momenta. In rows 2--5, saturation also requires $\tau_\star=1/|\Omega_n|$ for one of the nonhydrodynamic frequencies, which a non-normal $H_{nh}$ can prevent: conformal BDNK sound cannot saturate the bounds with $\tau_\star$ on the sound attenuation, and it stays below them by more than a factor of two (Section~\ref{sec:BDNK}). The bounds with $\sum_n\gamma_n/|\Omega_n|^2$ are sharp as well, but they can be saturated by models in which no sector decouples (Section~\ref{sec:saturation} and Appendix~\ref{sec:trace_examples}).

All our bounds hold for every admissible realization, except the improved sound bound, which holds for the realizations in which some conserved density has a purely hydrodynamic flux. Those on the intrinsic quantities $D$, $\Gamma_s$ and $R$ are therefore sharpest with $\tau_\star$ replaced by its smallest value over the realizations to which they apply: $\check\tau_\star$ or, for the improved sound bound, the infimum $\check\tau_\star^{\rm s}\geq\check\tau_\star$ over the realizations just mentioned, when there are any. Neither time scale needs to be computed to obtain bounds that depend on $P$ alone, since $\check\tau_\star\leq\check\tau_\star^{\rm s}\leq\hat\tau_\star\leq\tau_\Omega$. Admissible realizations are indeed not unique. Beyond unitary changes of basis, two admissible realizations of the same $P$ can be related by a similarity transformation, as in the example of Section~\ref{sec:realization_dependence}, or by none. We do not characterize this freedom here.

\paragraph{Outline.} Section~\ref{sec:proof} proves Theorem~\ref{thm:main}. Section~\ref{sec:consequences} draws three general consequences, which do not depend on the splitting into hydrodynamic and nonhydrodynamic sectors: the principal part and front speed, which we relate to the causality criteria of Hoult and Kovtun~\cite{Hoult:2023caus}, a positive causal current for the auxiliary system \eqref{eq:aux_system}, and the transformation of admissible realizations under Lorentz boosts, which leave this current invariant. Section~\ref{sec:sectors} splits realizations into hydrodynamic and nonhydrodynamic sectors and derives a sum rule for the damping rates of the modes, and Section~\ref{sec:tau_star} discusses the time scale $\tau_\star$, its dependence on the realization and its bounds in terms of the zero-momentum spectrum. Section~\ref{sec:bounds} derives our bounds on transport and on the convergence radius, characterizes the models that saturate them, and discusses how the reference to a realization is removed from them. Section~\ref{sec:examples} collects our examples, which we relate to the saturating models of Proposition~\ref{prop:rigidity}. They are grouped into purely relaxational spectra (Maxwell--Cattaneo theory, the linearized Jin--Xin system, a pair of Jin--Xin systems that saturates the general sound bound, and the sound channel of conformal MIS theory), spectra that are not purely relaxational but admit a normal relaxation operator (a model of dissipative Goldstone modes), and spectra that admit none (the sound channel of conformal BDNK theory). For Maxwell--Cattaneo theory, the Jin--Xin system, the Goldstone model and conformal MIS theory we identify the current of Corollary~\ref{cor:current} with known information and energy currents. For conformal BDNK sound we prove that no admissible realization has a normal relaxation operator, which excludes saturation of the bounds with $\tau_\star$ on the sound attenuation. Section~\ref{sec:outlook} returns to the three questions above and discusses the generalization to holographic theories. Appendix~\ref{sec:hyperbolicity} gives two covariantly stable models that are not dissipative symmetric-hyperbolic systems, not even after a constant change of variables. Appendix~\ref{sec:trace_examples} collects models that saturate the trace bounds but not the bounds with $\tau_\star$, obtained by deforming those of Section~\ref{sec:examples}.

\section{A determinantal representation for covariantly stable polynomial spectral curves}
\label{sec:proof}

We first fix the terminology.

\begin{definition}[Covariant stability]\label{def:tube}
The forward tube is
\begin{equation}
\Tube=\{(\omega,k)\in\mathbb{C}^2:\ \Im\omega>\lvert\Im k\rvert\}.
\end{equation}
A polynomial $P\in\mathbb{C}[\omega,k]$ is \emph{covariantly stable} if it has no zeros in $\Tube$.
\end{definition}

\noindent With this terminology, Theorem~\ref{thm:main} characterizes covariantly stable polynomial spectral curves completely in terms of a determinantal representation. We now prove it.

\begin{proof}[Proof of Theorem~\ref{thm:main}]
\textit{Sufficiency.} Let $(V,H)$ satisfy \eqref{eq:VH_conditions} and write
\begin{equation}
\mathcal{L}(\omega,k)=-i\omega\Id+ikV+H .
\end{equation}
A direct computation gives
\begin{equation}
\Re \mathcal{L}=(\Im\omega)\,\Id-(\Im k)\,V+\Re H .
\end{equation}
Since $V$ is Hermitian with $\norm{V}\leq1$ and $H$ is accretive,
\begin{equation}
(\Im k)\,V\preceq\lvert\Im k\rvert\,\norm{V}\,\Id\preceq\lvert\Im k\rvert\,\Id,\qquad \Re H\succeq0,
\end{equation}
and therefore
\begin{equation}\label{eq:ReO}
\Re \mathcal{L}\succeq(\Im\omega-\lvert\Im k\rvert)\,\Id .
\end{equation}
In $\Tube$ the right-hand side is positive definite. If $\mathcal{L}\psi=0$, then
\begin{equation}
0=\Re(\psi^\dagger\mathcal{L}\psi)=\psi^\dagger(\Re\mathcal{L})\psi\geq(\Im\omega-\lvert\Im k\rvert)\norm{\psi}^2,
\end{equation}
so $\psi=0$. Hence $\mathcal{L}$ is invertible in $\Tube$, and $P=c\det\mathcal{L}$ has no zeros there.

\proofitem{Necessity.} This is the hard direction. It follows from a theorem of Knese on polynomials with no zeros in a product of two half-planes, which also fixes the size of the representation, and from its real version, recently established by Baran, Pikul, Woerdeman and Wojtylak. Knese derives it from the contractive determinantal representation of polynomials with no zeros in the open bidisk, due to Grinshpan, Kaliuzhnyi-Verbovetskyi, Vinnikov and Woerdeman~\cite{grinshpan2016stable}, which in turn extends Kummert's representation for polynomials with no zeros in the closed bidisk~\cite[Theorem~1]{Kummert:2002} (see also~\cite{Kummert:1989}), and Baran et al.\ carry out the construction of~\cite{grinshpan2016stable} over the reals~\cite[Theorem~A.7]{Baran:2026}. We state both for the product $\mathbb{C}_{\rm r}^2$ of two right half-planes, $\mathbb{C}_{\rm r}=\{u\in\mathbb{C}:\Re u>0\}$.\footnote{Knese states the theorem for the upper half-plane $\mathbb C_+$. With $z_j=iu_j$, the polynomial $Q(z_1,z_2)=\tilde Q(u_1,u_2)$ has no zeros in $\mathbb C_+^2$, and his representation $Q=c''\det(A_{\rm K}+z_1B_1+z_2B_2)$, with $(A_{\rm K}-A_{\rm K}^\dagger)/(2i)\succeq0$, becomes \eqref{eq:knese} with $A=-iA_{\rm K}$ and $c'=i^nc''$.}
\begin{citedtheorem}[Knese~{\cite[Theorem~3.2]{Knese:2019}}; Baran, Pikul, Woerdeman and Wojtylak~{\cite[Theorem~A.10]{Baran:2026}}]
Let $\tilde Q\in\mathbb{C}[u_1,u_2]$ have total degree $n$ and no zeros in $\mathbb{C}_{\rm r}^2$. Then there exist $n\times n$ matrices $A$, $B_1$, $B_2$ and a constant $c'$ such that
\begin{equation}\label{eq:knese}
\tilde Q(u_1,u_2)=c'\det\left(A+u_1B_1+u_2B_2\right),\quad B_1,B_2\succeq0,\quad B_1+B_2=\Id,\quad \frac{A+A^\dagger}{2}\succeq0 .
\end{equation}
If $\tilde Q$ has real coefficients, $A$, $B_1$, $B_2$ and $c'$ can be chosen real.
\end{citedtheorem}
\noindent Let $P$ be nonconstant and covariantly stable, and introduce the variables $u_{1,2}=-i(\omega\pm k)$. Since $\Re u_{1,2}=\Im\omega\pm\Im k$, they map $\Tube$ onto $\mathbb{C}_{\rm r}^2$, and
\begin{equation}\label{eq:lightcone}
-i\omega=\frac{u_1+u_2}{2},\qquad ik=\frac{u_2-u_1}{2} .
\end{equation}
Hence $\tilde Q(u_1,u_2)\equiv P(\omega,k)$ has no zeros in $\mathbb{C}_{\rm r}^2$, and its total degree is $n=\deg P\geq1$, because the change of variables is linear and invertible. By \eqref{eq:knese}, \eqref{eq:lightcone} and $B_1+B_2=\Id$, there are $n\times n$ matrices with
\begin{equation}
P(\omega,k)=c'\det\left[\frac{u_1+u_2}{2}\,\Id+\frac{u_2-u_1}{2}\,(B_2-B_1)+A\right]=c'\det\left[-i\omega\Id+ik(B_2-B_1)+A\right].
\end{equation}
This is \eqref{eq:representation} with
\begin{equation}
V=B_2-B_1,\qquad H=A,\qquad c=c'\neq0 .
\end{equation}
The matrix $V$ is Hermitian. For every unit vector $\mathbf y$, the numbers $\mathbf y^\dagger B_{1,2}\mathbf y$ lie in $[0,1]$ and add up to one, so $|\mathbf y^\dagger V\mathbf y|\leq1$ and $\norm{V}\leq1$. Finally, $\Re H=(A+A^\dagger)/2\succeq0$, so $H$ is accretive.

\proofitem{Real coefficients.} Suppose now that $P$ has real coefficients as a polynomial in $-i\omega$ and $ik$. By \eqref{eq:lightcone}, $\tilde Q$ then has real coefficients, and the last statement of the theorem gives real $A$, $B_1$ and $B_2$, i.e., real $V$ and $H$.
\end{proof}

\begin{definition}[Admissible realization]\label{def:admissible}
An \emph{admissible realization} of $P$ of dimension $n$ is a pair $(V,H)$ of $n\times n$ complex matrices satisfying \eqref{eq:VH_conditions}, such that \eqref{eq:representation} holds for some $c\neq0$.
\end{definition}

\noindent Theorem~\ref{thm:main} states that a nonconstant polynomial is covariantly stable if and only if it allows for an admissible realization. Admissible realizations are not unique: if $(V,H)$ is one, so is $(UVU^\dagger,UHU^\dagger)$ for any unitary $U$, and in general there are further realizations not related to it by a unitary (Section~\ref{sec:realization_dependence}). We call a quantity \emph{intrinsic} if it depends only on $P$. When the equations of motion of the channel are real, $P$ can be chosen as a real polynomial in $-i\omega$ and $ik$, the symbols of $\partial_t$ and $\partial_x$.\footnote{A complex channel of real equations of motion, such as a helicity channel, can have a complex $P$. Its product with the polynomial of the conjugate channel is real, and it is covariantly stable if $P$ is.} The last statement of Theorem~\ref{thm:main} then provides a real realization, for which the auxiliary system \eqref{eq:aux_system} is real.

\section{General consequences}
\label{sec:consequences}

We now draw three general consequences of Theorem~\ref{thm:main}. They follow from the structure of an admissible realization alone, and do not depend on its splitting into hydrodynamic and nonhydrodynamic sectors, which Section~\ref{sec:sectors} introduces. The first fixes the principal part of $P$, and with it the front speed and the behavior of all modes at large momentum. It also strengthens the causality inequality \eqref{eq:causality}, and recovers the causality criteria of Hoult and Kovtun~\cite{Hoult:2023caus}. The second is a positive causal quadratic current for the auxiliary system \eqref{eq:aux_system}, the position-space counterpart of the bound \eqref{eq:ReO}. The third, following Gavassino~\cite{Gavassino:2026seq}, is the transformation of admissible realizations under Lorentz boosts, which leave this current invariant.

\subsection{Principal part and front speed}
\label{sec:principal}

\begin{corollary}[Principal part and front speed]\label{cor:principal}
Let $P$ be a covariantly stable polynomial, and let $(V,H)$ be an admissible realization of $P$ of dimension $n$. Then $n=\deg P$, and:
\begin{enumerate}
\item[(i)] The principal part of $P$, i.e., its homogeneous component of degree $n$, is
\begin{equation}\label{eq:principal}
P_n(\omega,k)=c(-i)^n\det(\omega\Id-kV)=c(-i)^n\prod_{j=1}^n(\omega-\lambda_jk),
\end{equation}
where $\lambda_1,\dots,\lambda_n\in[-1,1]$ are the eigenvalues of $V$, repeated according to multiplicity. These are the characteristic speeds of the model: if $\omega_1(k),\dots,\omega_n(k)$ are the roots of $P(\cdot,k)$, then the multiset of ratios $\omega_j(k)/k$ converges to $\{\lambda_j\}$ as $|k|\to\infty$.
\item[(ii)] The number of modes equals the total degree: the degree of $P$ in $\omega$ alone is $\deg_\omega P=\deg P$.
\item[(iii)] $\nu\equiv\norm{V}=\max_j|\lambda_j|$ depends only on $P$. It is the largest characteristic speed in absolute value, i.e., the front speed of the model.
\item[(iv)] The causality inequality improves itself. Every root of $P$ obeys
\begin{equation}\label{eq:causality_improved}
\Im\omega(k)\leq\max_j\big(\lambda_j\,\Im k\big)\leq\nu\,\lvert\Im k\rvert\leq\lvert\Im k\rvert\qquad\text{for all }k\in\mathbb C,
\end{equation}
and the slopes in the first bound, the largest $\lambda_j$ for $\Im k>0$ and the smallest for $\Im k<0$, cannot be improved.
\end{enumerate}
\end{corollary}
\begin{proof}
Everything follows from one scaling identity. For $\xi\neq0$, the matrix in \eqref{eq:representation} evaluated at $(\xi\omega,\xi k)$ is $\xi\left[-i(\omega\Id-kV)+\xi^{-1}H\right]$, so
\begin{equation}\label{eq:scaling}
P(\xi\omega,\xi k)=c\,\xi^n\det\left[-i(\omega\Id-kV)+\xi^{-1}H\right].
\end{equation}
The determinant on the right is a polynomial in $\xi^{-1}$ whose constant term is $(-i)^n\det(\omega\Id-kV)$.

\proofitem{(i)} Let $P_j$ be the homogeneous component of $P$ of degree $j$, so that
\begin{equation}\label{eq:homog_expansion}
P(\xi\omega,\xi k)=\sum_{j\geq0}\xi^j\,P_j(\omega,k).
\end{equation}
By \eqref{eq:scaling}, $P(\xi\omega,\xi k)$ is a polynomial in $\xi$ of degree at most $n$, and its coefficient of $\xi^n$ is $c(-i)^n\det(\omega\Id-kV)$. Comparing with \eqref{eq:homog_expansion}, $P_j\equiv0$ for $j>n$, and $P_n$ is given by \eqref{eq:principal}. Since $P_n(\omega,0)=c(-i)^n\omega^n$, $P_n$ does not vanish identically. Hence $\deg P=n$, and $P_n$ is the principal part. The eigenvalues $\lambda_j$ of the Hermitian matrix $V$ are real, with $\max_j|\lambda_j|=\norm{V}\leq1$.

To identify the $\lambda_j$ with the characteristic speeds, set $(\omega,k)\to(\sigma,1)$ and $\xi=k\neq0$ in \eqref{eq:scaling}. This gives
\begin{equation}
P(k\sigma,k)=c(-ik)^n\det\left[\sigma\Id-\left(V-\tfrac{i}{k}H\right)\right].
\end{equation}
Thus the modes at momentum $k$ are $\omega_j(k)=k\,\sigma_j(k)$, where the $\sigma_j(k)$ are the eigenvalues of $V-iH/k$. As $|k|\to\infty$ this matrix tends to $V$. Since the eigenvalues of a matrix depend continuously on its entries, the multiset $\{\sigma_j(k)\}$ converges to $\{\lambda_j\}$.

\proofitem{(ii)} Since $\deg P=n$, no power of $\omega$ higher than $\omega^n$ occurs in $P$, and the coefficient of $\omega^n$ is that of $P_n$, namely $c(-i)^n\neq0$. Hence $\deg_\omega P=n=\deg P$.

\proofitem{(iii)} By \eqref{eq:principal}, the $\lambda_j$ are the roots of $P_n(\sigma,1)$, counted with multiplicity. They therefore depend only on $P$, and so does $\nu=\max_j|\lambda_j|$. By (i), $\nu$ is the largest characteristic speed in absolute value.

\proofitem{(iv)} Since $V$ is Hermitian with eigenvalues $\lambda_j$, we have $(\Im k)V\preceq\max_j(\lambda_j\Im k)\,\Id$, and the argument leading to \eqref{eq:ReO} gives
\begin{equation}
\Re\mathcal L\succeq\big[\Im\omega-\max_j(\lambda_j\,\Im k)\big]\,\Id .
\end{equation}
As in the proof of Theorem~\ref{thm:main}, $\mathcal L$ is invertible wherever the bracket is positive, which gives the first inequality in \eqref{eq:causality_improved}. The others follow from $|\lambda_j|\leq\nu\leq1$. Finally, by (i), the roots can be labeled at large $|k|$ so that $\omega_j(k)/k\to\lambda_j$ as $|k|\to\infty$. Along $k=i\kappa$ with real $\kappa\to\pm\infty$, this gives $\Im\omega_j/\Im k\to\lambda_j$, so neither slope can be improved.
\end{proof}

\noindent By (iv), covariant stability with respect to the light cone implies covariant stability with respect to the cone of the characteristic speeds. It is this form of the inequality, with the front speed $\nu$ in place of the speed of light, that enters the hydrohedron bounds in Section~\ref{sec:R}.

\begin{remark}[Relation to the causality criteria of Hoult and Kovtun]\label{rem:HK}
Hoult and Kovtun~\cite{Hoult:2023caus} showed\footnote{Their derivation is written for systems of equations of the same differential order with constant real coefficients, and they note that it can be repeated for mixed orders~\cite[Appendix~A]{Hoult:2023caus}.} that a linear classical theory whose dispersion relations follow from a finite set of partial differential equations is causal, in the sense that its equations are at least weakly hyperbolic and the normals to their characteristics are spacelike or null, if and only if, first, for real momenta~\cite[Eq.~(5)]{Hoult:2023caus},
\begin{equation}\label{eq:HK5}
0\leq\lim_{|k|\to\infty}\frac{\lvert\Re\omega(k)\rvert}{|k|}\leq1,\qquad \lim_{|k|\to\infty}\frac{\Im\omega(k)}{|k|}=0 ,
\end{equation}
and, second, the order of the spectral curve in $\omega$, i.e., the number of modes, equals its large-$|k|$ order along $\omega=\sigma|k|$~\cite[Eq.~(6)]{Hoult:2023caus}. Corollary~\ref{cor:principal} recovers both conditions as algebraic consequences of Theorem~\ref{thm:main}. By (i), with the modes labeled at large $|k|$, $\omega_j(k)/k\to\lambda_j\in[-1,1]$ as $|k|\to\infty$, which implies \eqref{eq:HK5}. By \eqref{eq:homog_expansion}, $P(\sigma k,k)=\sum_jk^jP_j(\sigma,1)$ has order $\deg P$ in $k$ for generic $\sigma$, so the second condition is $\deg_\omega P=\deg P$, i.e., (ii).

Both conditions constrain only the principal part $P_n$, and causal theories need not be covariantly stable~\cite{Hoult:2023caus}. Theorem~\ref{thm:main} locates the difference. The principal-part content of covariant stability is Corollary~\ref{cor:principal} (i)-(iii). Everything else, including stability at zero momentum and the conditions on the subleading coefficients of the large-$|k|$ expansion~\cite[Eq.~(7)]{Hoult:2023caus}, is encoded in the realization, and in particular in the accretivity of $H$. Moreover, the whole of $P$, and not only $P_n$, is the spectral curve of a single symmetric-hyperbolic system \eqref{eq:aux_system}, whose principal symbol is the Hermitian contraction $V$, with $\norm{V}$ equal to the front speed. This system is well posed, whereas weak hyperbolicity alone does not guarantee local well-posedness~\cite{Hoult:2023caus}. We have not shown, however, that the original model is well posed.
\end{remark}

\subsection{A positive causal quadratic current}
\label{sec:current}

\begin{corollary}[Positive causal quadratic current]\label{cor:current}
Let $(V,H)$ be an admissible realization of a covariantly stable polynomial $P$, and let $\psi$ be a smooth solution of \eqref{eq:aux_system}. Then the current
\begin{equation}
J = J^t \partial_t + J^x \partial_x,\qquad J^t = \psi^\dagger \psi,\qquad J^x = \psi^\dagger V \psi,
\end{equation}
is future-directed and non-spacelike, $J^t\geq|J^x|$, and its divergence is nonpositive,
\begin{equation}\label{eq:current_div}
\partial_t J^t + \partial_x J^x = - 2 \psi^\dagger (\Re H) \psi \leq 0 .
\end{equation}
\end{corollary}
\begin{proof}
Since $V$ is Hermitian with $\norm{V}\leq1$, the matrices $\Id\pm V$ are positive semidefinite, and
\begin{equation}
J^t\pm J^x=\psi^\dagger(\Id\pm V)\psi\geq0,
\end{equation}
i.e., $J^t\geq|J^x|$. By \eqref{eq:aux_system}, $\partial_t\psi=-V\partial_x\psi-H\psi$. Using $V=V^\dagger$,
\begin{equation}
\partial_t(\psi^\dagger\psi)=-(\partial_x\psi)^\dagger V\psi-\psi^\dagger V\partial_x\psi-\psi^\dagger(H+H^\dagger)\psi=-\partial_x(\psi^\dagger V\psi)-2\psi^\dagger(\Re H)\psi ,
\end{equation}
which is \eqref{eq:current_div}. The right-hand side is nonpositive because $H$ is accretive.
\end{proof}

\noindent The two conditions in \eqref{eq:VH_conditions} play separate roles. Since $\Id\pm V$ are both positive semidefinite if and only if $\norm{V}\leq1$, the bound on $\norm{V}$ is precisely what makes $J$ non-spacelike for every $\psi$. Accretivity of $H$, in turn, makes $J$ dissipative, through the right-hand side of \eqref{eq:current_div}.

Integrating \eqref{eq:current_div} over space shows that $\int J^t\,\d x$ is nonincreasing in time whenever the flux at infinity vanishes. This is the standard energy estimate for Friedrichs symmetric-hyperbolic systems~\cite{Friedrichs:1954}, and it also implies causal propagation. The same argument with $\nu\Id\pm V\succeq0$ gives $\nu J^t\geq|J^x|$, so the integral of $J^t$ over an interval whose endpoints move inward at speed $\nu$ cannot increase either. Data that vanish on an interval therefore leave $\psi=0$ on the shrinking interval: solutions of \eqref{eq:aux_system} propagate with speed at most $\nu$.

The current, the energy estimate and the propagation bound all concern the auxiliary system, which shares its spectral curve with the original model. They carry over to the model only through a correspondence between the solutions of the two systems, which we have not established in general (Section~\ref{sec:outlook}). The propagation speed is an exception, since the front speed is fixed by the principal part, which the two systems share (Corollary~\ref{cor:principal}). Interpreting $J$ as the thermodynamic information current of~\cite{Gavassino:2022}, by contrast, requires such a correspondence, together with an identification of $J^t$ with the density of the entropy deficit with respect to equilibrium at fixed conserved charges, to quadratic order in the perturbations.

\subsection{Boosted frames}
\label{sec:boosts}

The realization and the current of Corollary~\ref{cor:current} refer to a given inertial frame. For an observer moving with velocity $u$ along the slice, with $|u|<1$ and $\gamma_u=(1-u^2)^{-1/2}$, the coordinates are $t'=\gamma_u(t-ux)$ and $x'=\gamma_u(x-ut)$, and a plane wave $e^{-i\omega t+ikx}$ equals $e^{-i\omega't'+ik'x'}$ with $\omega=\gamma_u(\omega'+uk')$ and $k=\gamma_u(k'+u\omega')$. The spectral curve in the boosted frame is therefore
\begin{equation}\label{eq:boosted_curve}
P'(\omega',k')=P\big(\gamma_u(\omega'+uk'),\,\gamma_u(k'+u\omega')\big),
\end{equation}
which is also the spectral curve, on the slice along the motion, of the same equilibrium moving with velocity $-u$. The boost acts in the same way on $(\Im\omega,\Im k)$ and maps the forward tube $\Tube$ onto itself, so $P'$ is covariantly stable if and only if $P$ is.

Gavassino has shown how first-order relaxation systems with Hermitian $H$ transform under boosts~\cite[Eq.~(17)]{Gavassino:2026seq}, and how this reshapes their relaxation spectra~\cite{Gavassino:2026boosts}. In the covariant form $\mathbb E^\mu\partial_\mu\psi+H\psi=0$ of \eqref{eq:aux_system}, with $\mathbb E^t=\Id$ and $\mathbb E^x=V$, the coefficients $\mathbb E^\mu$ transform as the components of a vector, and normalizing $\mathbb E^{t'}=\gamma_u(\Id-uV)$ to the identity gives the boosted realization. His transformation applies verbatim to accretive $H$.

\begin{lemma}[Boosts]\label{lem:boost}
Let $(V,H)$ be an admissible realization of $P$, and let $B=\gamma_u(\Id-uV)$. Then
\begin{equation}\label{eq:boost_VH}
V'=(V-u\Id)(\Id-uV)^{-1},\qquad H'=B^{-1/2}HB^{-1/2}
\end{equation}
form an admissible realization of $P'$, with $P'(\omega',k')=c\det B\,\det(-i\omega'\Id+ik'V'+H')$, and $\psi$ solves \eqref{eq:aux_system} if and only if $\psi'(t',x')=B^{1/2}\psi(t,x)$ solves $(\partial_{t'}+V'\partial_{x'}+H')\psi'=0$. The characteristic speeds transform as $\lambda_j\mapsto(\lambda_j-u)/(1-u\lambda_j)$. The current of Corollary~\ref{cor:current} is boost invariant: built from $(V',H')$ and $\psi'$, it is the same vector field, and its dissipation is a Lorentz scalar, $\psi'^\dagger(\Re H')\psi'=\psi^\dagger(\Re H)\psi$.
\end{lemma}
\begin{proof}
Throughout, $B$, its powers and $V'$ are functions of $V$, so they commute with one another and with $V$. Moreover, $B$ is positive definite: its eigenvalues are $\gamma_u(1-u\lambda_j)\geq\gamma_u(1-|u|)>0$, because $|\lambda_j|\leq\norm{V}\leq1$ and $|u|<1$.

\proofitem{The equations of motion.} By the chain rule, $\partial_t=\gamma_u(\partial_{t'}-u\,\partial_{x'})$ and $\partial_x=\gamma_u(\partial_{x'}-u\,\partial_{t'})$, so that
\begin{equation}
\partial_t+V\partial_x+H=\gamma_u(\Id-uV)\,\partial_{t'}+\gamma_u(V-u\Id)\,\partial_{x'}+H .
\end{equation}
The first coefficient is $B$, and the second is $\gamma_u(V-u\Id)=BV'=B^{1/2}V'B^{1/2}$. By \eqref{eq:boost_VH}, moreover, $H=B^{1/2}H'B^{1/2}$. Hence, as in~\cite{Gavassino:2026seq},
\begin{equation}\label{eq:boost_identity}
\partial_t+V\partial_x+H=B^{1/2}\big(\partial_{t'}+V'\partial_{x'}+H'\big)B^{1/2} .
\end{equation}
Since $B^{1/2}$ is constant and invertible, $\psi$ solves \eqref{eq:aux_system} if and only if $\psi'=B^{1/2}\psi$ solves the boosted system.

\proofitem{The spectral curve.} On a plane wave $e^{-i\omega t+ikx}=e^{-i\omega't'+ik'x'}$, \eqref{eq:boost_identity} reads
\begin{equation}
-i\omega\Id+ikV+H=B^{1/2}\big(-i\omega'\Id+ik'V'+H'\big)B^{1/2} .
\end{equation}
Taking determinants and using \eqref{eq:boosted_curve},
\begin{equation}
P'(\omega',k')=P(\omega,k)=c\,\det B\,\det\big(-i\omega'\Id+ik'V'+H'\big) .
\end{equation}

\proofitem{Admissibility.} The matrix $V'$ is a real function of the Hermitian matrix $V$, so it is Hermitian, with eigenvalues
\begin{equation}
\lambda_j'=\frac{\lambda_j-u}{1-u\lambda_j} .
\end{equation}
For fixed $|u|<1$, the function $\lambda\mapsto(\lambda-u)/(1-u\lambda)$ is increasing on $[-1,1]$ and it maps $\pm1$ to $\pm1$, so $\lambda_j'\in[-1,1]$ and $\norm{V'}\leq1$. Moreover, since $B^{-1/2}$ is Hermitian,
\begin{equation}
\Re H'=B^{-1/2}(\Re H)\,B^{-1/2}\succeq0 .
\end{equation}

\proofitem{The current.} With $\psi'=B^{1/2}\psi$, and with $J^t$ and $J^x$ the components of the current built from $(V,H)$ and $\psi$,
\begin{equation}
\psi'^\dagger\psi'=\psi^\dagger B\,\psi=\gamma_u\big(J^t-uJ^x\big),\qquad \psi'^\dagger V'\psi'=\psi^\dagger B\,V'\psi=\gamma_u\big(J^x-uJ^t\big) .
\end{equation}
These are the components of the same vector field in the boosted frame. Likewise,
\begin{equation}
\psi'^\dagger(\Re H')\,\psi'=\psi^\dagger B^{1/2}\,B^{-1/2}(\Re H)\,B^{-1/2}\,B^{1/2}\psi=\psi^\dagger(\Re H)\,\psi .
\end{equation}
\end{proof}

\noindent Hence $J^t\geq|J^x|$ and $\partial_\mu J^\mu\leq0$ hold in every inertial frame, as befits the frame-independent condition of covariant stability. We return to equilibria in uniform motion in Section~\ref{sec:outlook}.

\section{Hydrodynamic and nonhydrodynamic sectors}
\label{sec:sectors}

The results of Sections~\ref{sec:proof} and~\ref{sec:consequences} hold for every covariantly stable polynomial spectral curve. In this section we specialize to spectral curves with hydrodynamic modes. Section~\ref{sec:kernel} splits an admissible realization into a hydrodynamic and a nonhydrodynamic sector, and Section~\ref{sec:memory} eliminates the latter, which gives the memory matrix. Section~\ref{sec:memory_props} establishes its positivity, causality and analyticity, and Section~\ref{sec:poles} locates its poles and derives a sum rule for the damping rates of the modes. The value of the memory matrix at the origin is the diffusivity matrix which, according to our analysis, is set by the coupling between the hydrodynamic and the nonhydrodynamic sectors and by the restriction of the relaxation operator to the latter. This is the key observation underlying our bounds. It brings in the time scale $\tau_\star$ of the nonhydrodynamic sector, which Section~\ref{sec:tau_star} analyzes before Section~\ref{sec:bounds} derives the bounds.

\subsection{The kernel of the relaxation operator}
\label{sec:kernel}

\begin{lemma}\label{lem:kernel}
Let $H$ be accretive. Then $\ker H=\ker H^\dagger$, and the subspaces
\begin{equation}
\Nh\equiv\ker H,\qquad \Nnh\equiv\Nh^\perp
\end{equation}
are invariant under $H$ and $H^\dagger$. In an adapted orthonormal basis,
\begin{equation}
H = \begin{pmatrix}
0 & 0 \\
0 & H_{nh}
\end{pmatrix},
\end{equation}
with $H_{nh}$ invertible and accretive. Consequently:
\begin{enumerate}
\item[(i)] With $n_h=\dim\Nh$,
\begin{equation}
P(\omega,0)=c(-i\omega)^{n_h}\det(-i\omega\Id+H_{nh}).
\end{equation}
Thus $n_h$ is the multiplicity of $\omega=0$ as a root of $P(\omega,0)$, and it is intrinsic. It is also the same in every inertial frame: the boosted realization of Lemma~\ref{lem:boost} has $\ker H'=B^{1/2}\ker H$.
\item[(ii)] Write the eigenvalues of $H_{nh}$, counted with algebraic multiplicity, as $i\Omega_n$. The remaining zero-momentum roots $\Omega_n$ lie in the closed lower half-plane,\footnote{Notice that the inequality is not strict: accretivity does not exclude the possibility of purely oscillatory nonhydrodynamic modes at zero momentum.}
\begin{equation}
\gamma_n\equiv-\Im\Omega_n=\Re(i\Omega_n)\geq0 .
\end{equation}
\end{enumerate}
\end{lemma}
\begin{proof}
\proofitem{The two kernels coincide.} Let $\mathbf u\in\ker H$. Then
\begin{equation}
0=\mathbf u^\dagger(H+H^\dagger)\,\mathbf u=2\,\mathbf u^\dagger(\Re H)\,\mathbf u=2\,\norm{(\Re H)^{1/2}\mathbf u}^2 ,
\end{equation}
where the square root exists because $\Re H\succeq0$. Hence $(\Re H)^{1/2}\mathbf u=0$, so $(\Re H)\,\mathbf u=0$, and
\begin{equation}
H^\dagger \mathbf u=2(\Re H)\,\mathbf u-H\mathbf u=0 .
\end{equation}
Thus $\ker H\subseteq\ker H^\dagger$. Since $\Re H^\dagger=\Re H$, the same argument applied to $H^\dagger$ gives the reverse inclusion, so $\ker H=\ker H^\dagger$.

\proofitem{The invariant subspaces.} Both $H$ and $H^\dagger$ vanish on $\Nh$, which is therefore invariant under them. If $\mathbf u\in\Nh$ and $\mathbf f\in\Nnh$, then
\begin{equation}
(H\mathbf f)^\dagger \mathbf u=\mathbf f^\dagger H^\dagger \mathbf u=0,\qquad (H^\dagger \mathbf f)^\dagger \mathbf u=\mathbf f^\dagger H\mathbf u=0,
\end{equation}
so $H\mathbf f$ and $H^\dagger \mathbf f$ are orthogonal to $\Nh$, i.e., $\Nnh$ is invariant under $H$ and $H^\dagger$. In an orthonormal basis adapted to $\mathbb C^n=\Nh\oplus\Nnh$, $H$ is therefore block diagonal, $H=0\oplus H_{nh}$. The kernel of $H_{nh}$ is $\ker H\cap\Nnh=0$, so $H_{nh}$ is invertible, and $\Re H_{nh}$ is the restriction of $\Re H\succeq0$ to $\Nnh$, so $H_{nh}$ is accretive.

\proofitem{(i)} At $k=0$, $\mathcal L=-i\omega\Id+H$ is block diagonal, with blocks $-i\omega\Id_{n_h}$ and $-i\omega\Id+H_{nh}$, and its determinant gives the stated form of $P(\omega,0)$. The second factor does not vanish at $\omega=0$, because $H_{nh}$ is invertible, so the root $\omega=0$ has multiplicity exactly $n_h$. For the boosted realization, $H'=B^{-1/2}HB^{-1/2}$ with $B$ invertible. Hence $H'\mathbf u'=0$ if and only if $HB^{-1/2}\mathbf u'=0$, i.e., $\ker H'=B^{1/2}\ker H$, which has the same dimension.

\proofitem{(ii)} Let $\mathbf f$ be a unit eigenvector of $H_{nh}$ with eigenvalue $i\Omega_n$. Then
\begin{equation}
\gamma_n=\Re(i\Omega_n)=\Re\big(\mathbf f^\dagger H_{nh}\,\mathbf f\big)=\mathbf f^\dagger(\Re H_{nh})\,\mathbf f\geq0 .
\end{equation}
\end{proof}

\noindent We call the $n_h$ roots of $P(\cdot,k)$ that vanish at $k=0$ the \emph{hydrodynamic modes}, and the remaining ones nonhydrodynamic. Lemma~\ref{lem:kernel} shows that accretivity rules out nontrivial Jordan blocks at $\omega=0$: by (i), the algebraic multiplicity of the eigenvalue $0$ of $H$ is $n_h=\dim\ker H$, so this eigenvalue is semisimple and every hydrodynamic mode at $k=0$ corresponds to a direction in $\ker H$. Each such direction gives a conservation law of the auxiliary system. For $\mathbf u\in\Nh=\ker H^\dagger$, contracting \eqref{eq:aux_system} with $\mathbf u^\dagger$ gives
\begin{equation}\label{eq:conservation}
\partial_t(\mathbf u^\dagger\psi)+\partial_x(\mathbf u^\dagger V\psi)=0 ,
\end{equation}
and a density $\mathbf u^\dagger\psi$ is conserved for all solutions only if $H^\dagger\mathbf u=0$. The hydrodynamic modes of a covariantly stable spectral curve are thus the modes of $n_h$ conservation laws in each of its admissible realizations. 

The same property of the kernel splits a realization along suitable invariant subspaces, which we use repeatedly.

\begin{lemma}[Reducing subspaces]\label{lem:reducing}
Let $(V,H)$ be an admissible realization of $P$, and let $W\subseteq\mathbb C^n$ be a subspace invariant under $V$, $H$ and $H^\dagger$. Then its orthogonal complement $W_\perp$ is invariant under $V$, $H$ and $H^\dagger$, and in an orthonormal basis adapted to $\mathbb C^n=W\oplus W_\perp$,
\begin{equation}\label{eq:reducing}
V=V_W\oplus V_{W_\perp},\qquad H=H_W\oplus H_{W_\perp},\qquad P=c\,\det\mathcal L_W\,\det\mathcal L_{W_\perp} ,
\end{equation}
with $\mathcal L_W=-i\omega\Id+ikV_W+H_W$ and likewise $\mathcal L_{W_\perp}$. The restrictions $(V_W,H_W)$ and $(V_{W_\perp},H_{W_\perp})$ are admissible realizations of $\det\mathcal L_W$ and $\det\mathcal L_{W_\perp}$, with front speeds at most $\nu$ and $\ker H_W=W\cap\Nh$. Their nonhydrodynamic blocks, when present, are the restrictions of $H_{nh}$ to $W\cap\Nnh$ and $W_\perp\cap\Nnh$, and the inverses of these blocks have norm at most $\norm{H_{nh}^{-1}}$. A subspace of $\Nh$ that is invariant under $V$ satisfies the hypotheses.
\end{lemma}
\begin{proof}
\proofitem{The orthogonal complement.} Let $\mathbf w\in W$ and $\mathbf w_\perp\in W_\perp$. Since $V$ is Hermitian and $W$ is invariant under $V$, $H$ and $H^\dagger$,
\begin{equation}
\begin{gathered}
\mathbf w^\dagger V\mathbf w_\perp=(V\mathbf w)^\dagger \mathbf w_\perp=0,\qquad \mathbf w^\dagger H\mathbf w_\perp=(H^\dagger \mathbf w)^\dagger \mathbf w_\perp=0,\\
\mathbf w^\dagger H^\dagger \mathbf w_\perp=(H\mathbf w)^\dagger \mathbf w_\perp=0 .
\end{gathered}
\end{equation}
Hence $V\mathbf w_\perp$, $H\mathbf w_\perp$ and $H^\dagger \mathbf w_\perp$ are orthogonal to every vector of $W$, i.e., they lie in $W_\perp$, and $W_\perp$ is invariant under $V$, $H$ and $H^\dagger$. It thus satisfies the same hypotheses as $W$, so everything shown below for $W$ holds for $W_\perp$ as well.

Take an orthonormal basis whose first vectors span $W$ and whose remaining vectors span $W_\perp$. A matrix that maps each of these two subspaces into itself is block diagonal in this basis. This applies to $V$, $H$ and $H^\dagger$, and therefore to $\mathcal L=\mathcal L_W\oplus\mathcal L_{W_\perp}$. The determinant of a block-diagonal matrix is the product of the determinants of its blocks, which gives \eqref{eq:reducing}.

\proofitem{The restrictions are admissible.} The block $V_W$ of the Hermitian matrix $V$ is Hermitian. Its norm is at most that of $V$, because the norm of the restriction of a matrix to an invariant subspace is a supremum over fewer unit vectors than the norm of the matrix. The front speed of the restriction is therefore $\norm{V_W}\leq\norm{V}=\nu$. Since the blocks of $H^\dagger$ are $H_W^\dagger$ and $H_{W_\perp}^\dagger$, the matrix $\Re H_W$ is the block of $\Re H$ on $W$, so that $\mathbf w^\dagger(\Re H_W)\,\mathbf w=\mathbf w^\dagger(\Re H)\,\mathbf w\geq0$ for every $\mathbf w\in W$, and $H_W$ is accretive. Thus $(V_W,H_W)$ is an admissible realization of $\det\mathcal L_W$. Finally, $H_W\mathbf w=H\mathbf w$ for $\mathbf w\in W$, so that
\begin{equation}
\ker H_W=W\cap\ker H=W\cap\Nh .
\end{equation}

\proofitem{The sectors of the restrictions.} We first show that the components in $\Nh$ and in $\Nnh$ of a vector of $W$ lie in $W$, i.e.,
\begin{equation}\label{eq:W_split}
W=(W\cap\Nh)\oplus(W\cap\Nnh) .
\end{equation}
This is not automatic for a subspace, and it holds here because $W$ and $W_\perp$ are invariant under $H$. Let $\Pi_W$ be the orthogonal projector onto $W$. In the basis above $\Pi_W=\Id\oplus0$, which commutes with the block-diagonal matrix $H$. As a consequence, $\Pi_W$ maps $\Nh$ into itself, because $H\Pi_W\mathbf u=\Pi_WH\mathbf u=0$ for $\mathbf u\in\Nh$. It also maps $\Nnh$ into itself: by Lemma~\ref{lem:kernel}, $H=0\oplus H_{nh}$ with $H_{nh}$ invertible, so the vectors of $\Nnh$ are exactly those of the form $H\mathbf y$, and $\Pi_WH\mathbf y=H\Pi_W\mathbf y$ is again of this form. Now let $\mathbf w\in W$, and let $\mathbf w=\mathbf u+\mathbf f$ with $\mathbf u\in\Nh$ and $\mathbf f\in\Nnh$. Then
\begin{equation}
\mathbf w=\Pi_W\mathbf w=\Pi_W\mathbf u+\Pi_W\mathbf f,\qquad \Pi_W\mathbf u\in\Nh,\qquad \Pi_W\mathbf f\in\Nnh .
\end{equation}
Since the components of a vector in $\Nh$ and in $\Nnh$ are unique, $\Pi_W\mathbf u=\mathbf u$ and $\Pi_W\mathbf f=\mathbf f$. Both components of $\mathbf w$ thus lie in $W$, which is \eqref{eq:W_split}.

The first summand of \eqref{eq:W_split} is $\ker H_W$, the hydrodynamic subspace of the restriction $(V_W,H_W)$, and the second is its orthogonal complement in $W$, i.e., the nonhydrodynamic subspace of the restriction. This subspace is invariant under $H$, because $W$ and $\Nnh$ are, and $H$ acts on $\Nnh$ as $H_{nh}$. The nonhydrodynamic block of $H_W$ is therefore the restriction of $H_{nh}$ to $W\cap\Nnh$. Since $H_{nh}$ is invertible, it maps this subspace onto itself. So does $H_{nh}^{-1}$, and the inverse of the block is the restriction of $H_{nh}^{-1}$. As for $V_W$ above, its norm is at most $\norm{H_{nh}^{-1}}$. If $W\subseteq\Nh$, there is no such block.

\proofitem{Subspaces of $\Nh$.} By Lemma~\ref{lem:kernel}, $H$ and $H^\dagger$ vanish on $\Nh$. Every subspace of $\Nh$ is therefore invariant under both, and it satisfies the hypotheses if it is also invariant under $V$.
\end{proof}

\subsection{The memory matrix}
\label{sec:memory}

Decomposing $V$ in the adapted basis of Lemma~\ref{lem:kernel},
\begin{equation}
V = \begin{pmatrix}
V_h & \Phi^\dagger \\
\Phi & V_{nh}
\end{pmatrix},
\end{equation}
the spectral problem becomes
\begin{equation}\label{eq:master}
\mathcal{L}(\omega,k)\psi = \begin{pmatrix}
-i \omega \Id + i k V_h & i k \Phi^\dagger \\
i k \Phi & L_{nh}(\omega,k)
\end{pmatrix}\begin{pmatrix}
\psi_h \\
\psi_{nh}
\end{pmatrix}  = 0,
\qquad L_{nh}=-i\omega\Id+ikV_{nh}+H_{nh}.
\end{equation}
Here $\Phi$ determines how the hydrodynamic sector sources the nonhydrodynamic one, and $\Phi^\dagger$ the converse. Since $V_{nh}$ is a compression of $V$, its norm, $\nu_{nh}\equiv\norm{V_{nh}}$, is at most $\nu$. Since $H_{nh}$ is accretive (Lemma~\ref{lem:kernel}), the argument leading to \eqref{eq:ReO} gives
\begin{equation}\label{eq:ReL}
\Re L_{nh}\succeq(\Im\omega-\nu\lvert\Im k\rvert)\,\Id .
\end{equation}
We use this bound through the following elementary lemma.

\begin{lemma}\label{lem:inverse_bound}
Let $\Re X\succeq\mu\Id$ for some real $\mu$. Then:
\begin{enumerate}
\item[(i)] $\norm{e^{-tX}}\leq e^{-\mu t}$ for $t\geq0$.
\item[(ii)] If the eigenvalues of $X$ have positive real parts, as they do when $\mu>0$, then $X$ is invertible, with
\begin{equation}\label{eq:inverse_bound}
X^{-1}=\int_0^\infty e^{-tX}\,\d t,\qquad \norm{X^{-1}}\leq\mu^{-1}\quad(\mu>0) .
\end{equation}
\item[(iii)] If $\mu\geq0$ and $X$ is invertible, then $\Re(X^{-1})\succeq0$.
\end{enumerate}
\end{lemma}
\begin{proof}
\proofitem{(i)} For every vector $\mathbf y$, the function $f(t)=\norm{e^{-tX}\mathbf y}^2$ obeys
\begin{equation}
f'(t)=-2\big(e^{-tX}\mathbf y\big)^\dagger(\Re X)\big(e^{-tX}\mathbf y\big)\leq-2\mu f(t).
\end{equation}
Hence $e^{2\mu t}f(t)$ is nonincreasing, so that $f(t)\leq e^{-2\mu t}f(0)$, i.e., $\norm{e^{-tX}\mathbf y}\leq e^{-\mu t}\norm{\mathbf y}$.

\proofitem{(ii) The eigenvalues.} If $\mathbf y$ is a unit eigenvector of $X$ with eigenvalue $\lambda$, then
\begin{equation}
\Re\lambda=\Re\big(\mathbf y^\dagger X\mathbf y\big)=\mathbf y^\dagger(\Re X)\,\mathbf y\geq\mu ,
\end{equation}
so the eigenvalues have positive real parts when $\mu>0$.

\proofitem{The integral.} Let the eigenvalues of $X$ have positive real parts. Then $X$ is invertible, and $e^{-TX}\to0$ as $T\to\infty$ by Liapunov's stability theorem~\cite[Theorem~I.2.10]{Engel:2000}. Integrating the exponential series term by term gives
\begin{equation}
X\int_0^Te^{-tX}\,\d t=\Id-e^{-TX},
\end{equation}
so that $\int_0^Te^{-tX}\,\d t=X^{-1}\big(\Id-e^{-TX}\big)\to X^{-1}$ as $T\to\infty$. For $\mu>0$, (i) bounds its norm,
\begin{equation}
\norm{X^{-1}}\leq\int_0^\infty\norm{e^{-tX}}\,\d t\leq\int_0^\infty e^{-\mu t}\,\d t=\frac1\mu .
\end{equation}

\proofitem{(iii)} For every vector $\mathbf w$, let $\mathbf z=X^{-1}\mathbf w$, so that $\mathbf w=X\mathbf z$. Then
\begin{equation}
\mathbf w^\dagger\,\Re(X^{-1})\,\mathbf w=\Re\big(\mathbf w^\dagger X^{-1}\mathbf w\big)=\Re\big((X\mathbf z)^\dagger \mathbf z\big)=\mathbf z^\dagger(\Re X)\,\mathbf z\geq\mu\norm{\mathbf z}^2\geq0 .
\end{equation}
\end{proof}

\noindent By \eqref{eq:ReL} and Lemma~\ref{lem:inverse_bound}(ii), $L_{nh}$ is invertible wherever $\Im\omega>\nu\lvert\Im k\rvert$, in particular throughout $\Tube$ since $\nu\leq1$, with $\norm{L_{nh}^{-1}}\leq(\Im\omega-\nu\lvert\Im k\rvert)^{-1}$. Since $H_{nh}$ is invertible, $L_{nh}$ is also invertible in a neighborhood of the origin. 

Wherever $L_{nh}$ is invertible, eliminating $\psi_{nh}$ gives the Schur complement. This is the frequency-space form of the projection method underlying the Mori--Zwanzig memory equation~\cite{Mori:1965,Zwanzig:1961}:
\begin{equation}\label{eq:schur}
\det\mathcal L=\det L_{nh}\,\det F,\qquad F(\omega,k) = - i \omega \Id + i k V_h + k^2 \widetilde{\mathcal M}(\omega, k),
\end{equation}
with the \emph{memory matrix}
\begin{equation}\label{D_def}
\widetilde{\mathcal M}(\omega,k) = \Phi^\dagger L_{nh}^{-1} \Phi.
\end{equation}
Thus, wherever $L_{nh}$ is invertible, the modes are the zeros of $\det F$, with eigenvectors
\begin{equation}\label{eq:modes}
\psi=\begin{pmatrix}\psi_h\\ -ik\,L_{nh}^{-1}\Phi\,\psi_h\end{pmatrix}.
\end{equation}
For $k\neq0$, $F\psi_h=0$ states that $\omega/k$ is an eigenvalue of $V_h-ik\widetilde{\mathcal M}(\omega,k)$. Since $\widetilde{\mathcal M}$ is analytic near the origin, $\omega/k$ tends to an eigenvalue of $V_h$ as $k\to0$ for every hydrodynamic mode, and we call this eigenvalue the speed of the mode. At the origin the memory matrix reduces to the \emph{diffusivity matrix},
\begin{equation}\label{eq:D0}
\mathcal{D} = \widetilde{\mathcal M}(0,0) = \Phi^\dagger H_{nh}^{-1} \Phi.
\end{equation}
The connection to the memory equation is explicit in the time domain. For real $k$, solving $\partial_t\psi_{nh}+L_{nh}(0,k)\psi_{nh}=-ik\Phi\psi_h$ forward in time by variation of constants and inserting the result into the hydrodynamic equation gives
\begin{equation}\label{eq:memory_time}
\begin{aligned}
\partial_t\psi_h(t,k)+ikV_h\psi_h(t,k)
&+k^2\int_0^t \mathcal M(t-s,k)\psi_h(s,k)\,\d s\\
&=-ik\Phi^\dagger e^{-tL_{nh}(0,k)}\psi_{nh}(0,k),
\end{aligned}
\end{equation}
where
\begin{equation}\label{eq:memory_kernel}
\begin{aligned}
\mathcal M(t,k)&=\Phi^\dagger e^{-tL_{nh}(0,k)}\Phi,\\
\widetilde{\mathcal M}(\omega,k)&=\int_0^\infty e^{i\omega t}\mathcal M(t,k)\,\d t,
\qquad \Im\omega>0.
\end{aligned}
\end{equation}
The kernel $\mathcal M(t,k)$ is defined only for $t\geq0$, because the memory integral runs over the past. The second relation follows from $e^{i\omega t}e^{-tL_{nh}(0,k)}=e^{-tL_{nh}(\omega,k)}$ and the integral representation \eqref{eq:inverse_bound}, since for real $k$, \eqref{eq:ReL} holds with $\mu=\Im\omega>0$.

In \eqref{eq:memory_time}, $k^2\mathcal M(t,k)$ is the memory kernel of the reduced equation, while the right-hand side retains the dependence on the initial nonhydrodynamic variables. The Schur complement \eqref{eq:schur} retains the full frequency and momentum dependence, without a hydrodynamic expansion.

The local hydrodynamic closure follows by expanding $L_{nh}^{-1}$ around $(\omega,k)=(0,0)$, an expansion that converges in the causal diamond of Corollary~\ref{cor:diamond} below. In a derivative expansion, its leading term gives
\begin{equation}\label{eq:CE_closure}
\begin{aligned}
\psi_{nh}&=-H_{nh}^{-1}\Phi\,\partial_x\psi_h+O(\partial^2),\\
\partial_t\psi_h+V_h\partial_x\psi_h
&=\mathcal D\,\partial_x^2\psi_h+O(\partial^3).
\end{aligned}
\end{equation}
These are the linear, constant-coefficient forms of the first Chapman--Enskog correction derived by Chen, Levermore and Liu for hyperbolic relaxation systems~\cite[Section~2, Eqs.~(2.20) and (2.23)]{Chen:1994}. The formula \eqref{eq:D0} is therefore the standard relaxation-induced diffusivity matrix, here applied to the realizations of Theorem~\ref{thm:main}. 

\subsection{Properties of the memory matrix}
\label{sec:memory_props}

\begin{corollary}[Positivity of the memory matrix]\label{cor:posreal}
$\Re\mathcal D\succeq0$. More generally, $\Re\widetilde{\mathcal M}(\omega,k)\succeq0$ wherever $\Im\omega\geq\nu\lvert\Im k\rvert$ and $L_{nh}$ is invertible, and in particular throughout the region $\Im\omega>\nu\lvert\Im k\rvert$, which contains $\Tube$.
\end{corollary}
\begin{proof}
\proofitem{The inverse of $L_{nh}$.} In the region $\Im\omega\geq\nu\lvert\Im k\rvert$, \eqref{eq:ReL} gives $\Re L_{nh}\succeq\mu\Id$ with $\mu=\Im\omega-\nu\lvert\Im k\rvert\geq0$. Wherever $L_{nh}$ is invertible there, Lemma~\ref{lem:inverse_bound}(iii) gives
\begin{equation}
\Re\big(L_{nh}^{-1}\big)\succeq0 .
\end{equation}

\proofitem{The memory matrix.} By \eqref{D_def}, for every $\mathbf u\in\Nh$,
\begin{equation}
\mathbf u^\dagger\big(\Re\widetilde{\mathcal M}\big)\,\mathbf u=\Re\big[(\Phi \mathbf u)^\dagger L_{nh}^{-1}(\Phi \mathbf u)\big]=(\Phi \mathbf u)^\dagger\,\Re\big(L_{nh}^{-1}\big)\,(\Phi \mathbf u)\geq0 ,
\end{equation}
so that $\Re\widetilde{\mathcal M}\succeq0$.

\proofitem{Invertibility.} In the region $\Im\omega>\nu\lvert\Im k\rvert$ we have $\mu>0$, so that $L_{nh}$ is invertible by Lemma~\ref{lem:inverse_bound}(ii). At the origin, where $\mu=0$, $L_{nh}=H_{nh}$ is invertible by Lemma~\ref{lem:kernel}, and $\widetilde{\mathcal M}(0,0)=\mathcal D$. Hence $\Re\mathcal D\succeq0$.
\end{proof}

\noindent At real $k$, the region of Corollary~\ref{cor:posreal} is the closed upper half-plane, so $\widetilde{\mathcal M}$ is positive-real as a function of $s=-i\omega$: analytic, with nonnegative real part, for $\Re s>0$. On the real axis, $\Re\widetilde{\mathcal M}(\omega,k)\succeq0$ for both signs of $\omega$, wherever $L_{nh}$ is invertible. For the retarded correlator of a Hermitian operator in thermal equilibrium,\footnote{In the presence of chemical potentials, this holds for operators that commute with the corresponding charges.} the corresponding nonnegative quantity is therefore not the spectral function $\rho(\omega,k)$, which is nonnegative only for $\omega>0$, but $\rho(\omega,k)/\omega$ at real $\omega\neq0$, which measures the dissipative response; at $\omega=0$ it is defined by its limit when a finite regular limit exists. For a suitable operator and kinematics, such as a conserved current at $k=0$, the Kubo formulas identify it, up to normalization, with the dissipative part of a frequency-dependent transport coefficient~\cite{Kovtun:2012rj}, the role played here by $\widetilde{\mathcal M}$. The corollary also extends this positivity to complex $k$, throughout $\Im\omega\geq\nu\lvert\Im k\rvert$, wherever $L_{nh}$ is invertible.

\begin{corollary}[Causality of the memory matrix]\label{cor:causal}
$\widetilde{\mathcal M}$ is the Fourier--Laplace transform of a tempered retarded kernel $\mathcal M(t,x)$ with
\begin{equation}\label{eq:memory_causal_support}
\operatorname{supp}\mathcal M\subseteq\{(t,x):t\geq0,\ |x|\leq\nu_{nh}\,t\},\qquad \nu_{nh}=\norm{V_{nh}} .
\end{equation}
Since $\nu_{nh}\leq\nu\leq1$, this support lies inside the cone $|x|\leq\nu t$ of the characteristic speeds of the full system, and hence inside the future light cone.
\end{corollary}
\begin{proof}
Throughout the proof, $k$ is real and $t\geq0$. As in \eqref{eq:memory_kernel}, we denote a function of $x$ and its Fourier transform, $f(k)=\int e^{-ikx}f(x)\,\d x$, by the same letter. We write $\langle f,\chi\rangle$ for the action of a tempered distribution $f$ on a test function $\chi$, a smooth function that decays faster than any power together with all its derivatives. If $f$ is a function, $\langle f,\chi\rangle=\int f\chi$, and by Parseval's identity
\begin{equation}\label{eq:parseval}
\langle f,\chi\rangle=\int_{\mathbb R}\frac{\d k}{2\pi}\,f(k)\,\chi(-k) ,
\end{equation}
which defines the distribution $f(x)$ whenever $f(k)$ is a bounded function. A distribution $f$ is supported in a closed set $K$ if $\langle f,\chi\rangle=0$ for every $\chi$ that vanishes on a neighborhood of $K$.

\proofitem{Step 1: the memory kernel as a propagator.} The pair $(V_{nh},H_{nh})$ is itself an admissible realization, with front speed $\nu_{nh}$. Its auxiliary system,
\begin{equation}\label{eq:nh_system}
(\partial_t+V_{nh}\partial_x+H_{nh})\,\psi_{nh}=0,
\end{equation}
describes the nonhydrodynamic sector with the hydrodynamic variables set to zero. Its solutions are $\psi_{nh}(t,k)=G_{nh}(t,k)\,\psi_{nh}(0,k)$, where
\begin{equation}\label{eq:Gnh}
G_{nh}(t,k)\equiv e^{-tL_{nh}(0,k)}
\end{equation}
is the Fourier transform of the propagator $G_{nh}(t,x)$ of \eqref{eq:nh_system}, i.e., of its matrix solution with initial data $\delta(x)\Id$. In these terms, the memory kernel \eqref{eq:memory_kernel} is
\begin{equation}\label{eq:memory_propagator}
\mathcal M(t,k)=\Phi^\dagger G_{nh}(t,k)\,\Phi,\qquad\text{i.e.,}\qquad \mathcal M(t,x)=\Phi^\dagger G_{nh}(t,x)\,\Phi .
\end{equation}
It is the propagator of the nonhydrodynamic sector between the two couplings: the hydrodynamic variables source the nonhydrodynamic ones through $\Phi$, these propagate on their own, and they act back through $\Phi^\dagger$. Since $\Re L_{nh}(0,k)=\Re H_{nh}\succeq0$, Lemma~\ref{lem:inverse_bound}(i) gives
\begin{equation}\label{eq:propagator_bound}
\norm{G_{nh}(t,k)}\leq1,\qquad \norm{\mathcal M(t,k)}\leq\norm{\Phi}^2 .
\end{equation}
At fixed $t$, both are therefore bounded functions of $k$, and \eqref{eq:parseval} defines $G_{nh}(t,x)$ and $\mathcal M(t,x)$ as tempered distributions in $x$.

\proofitem{Step 2: support at fixed $t$.} At fixed $t$, $G_{nh}(t,k)$ is an entire function of $k\in\mathbb C$. For complex $k$, $\Re L_{nh}(0,k)=-(\Im k)\,V_{nh}+\Re H_{nh}\succeq-\nu_{nh}\lvert\Im k\rvert\,\Id$, so Lemma~\ref{lem:inverse_bound}(i) gives
\begin{equation}\label{eq:propagator_type}
\norm{G_{nh}(t,k)}\leq e^{\nu_{nh}t\,\lvert\Im k\rvert} .
\end{equation}
By the Paley--Wiener--Schwartz theorem~\cite[Theorem~7.3.1]{Hormander:1990}, an entire function with this bound is the Fourier transform of a distribution supported in $[-\nu_{nh}t,\nu_{nh}t]$. Hence $G_{nh}(t,x)$, and by \eqref{eq:memory_propagator} also $\mathcal M(t,x)$, is supported in $|x|\leq\nu_{nh}t$.

\proofitem{Step 3: the retarded kernel.} Extended by zero to $t<0$, $\mathcal M(t,k)$ is by \eqref{eq:propagator_bound} a bounded function of $(t,k)\in\mathbb R^2$, even when it does not decay in $t$, as can happen when some $\gamma_n=0$. The retarded kernel $\mathcal M(t,x)$ is the tempered distribution on $\mathbb R^2$ that it defines: for a test function $\chi(t,x)$, with Fourier transform $\chi(t,k)$ in $x$,
\begin{equation}\label{eq:memory_position_kernel}
\langle\mathcal M,\chi\rangle=\int_0^\infty\d t\int_{\mathbb R}\frac{\d k}{2\pi}\,\mathcal M(t,k)\,\chi(t,-k)=\int_0^\infty\langle\mathcal M(t,\cdot),\chi(t,\cdot)\rangle\,\d t .
\end{equation}
The double integral converges absolutely, because $\mathcal M(t,k)$ is bounded and $\chi(t,k)$ decays rapidly, and the second equality is \eqref{eq:parseval} at fixed $t$. If $\chi$ vanishes on an open set $U$ containing the set in \eqref{eq:memory_causal_support}, then for each $t\geq0$ the function $\chi(t,\cdot)$ vanishes on the open set $\{x:(t,x)\in U\}$, which contains $[-\nu_{nh}t,\nu_{nh}t]$. By Step~2, the integrand on the right-hand side then vanishes for every $t$, so $\mathcal M(t,x)$ has the support \eqref{eq:memory_causal_support}.

\proofitem{Step 4: frequency space.} It remains to relate the retarded kernel to $\widetilde{\mathcal M}$. We work with $\mathcal M(t,k)$, extended by zero to $t<0$ as in Step~3, and show that its Fourier transform in $t$ is the boundary value of $\widetilde{\mathcal M}$ on the real $\omega$ axis. To this end we damp the kernel. For $\eta>0$ and real $\omega$, \eqref{eq:memory_kernel} gives
\begin{equation}
\int_0^\infty e^{i\omega t}e^{-\eta t}\mathcal M(t,k)\,\d t=\widetilde{\mathcal M}(\omega+i\eta,k) ,
\end{equation}
i.e., $\widetilde{\mathcal M}(\omega+i\eta,k)$ is the Fourier transform in $t$ of the damped kernel $e^{-\eta t}\mathcal M(t,k)$. As $\eta\to0^+$, the damped kernel converges to $\mathcal M(t,k)$ as a tempered distribution in $(t,k)$, i.e., for every test function $\chi(t,k)$,
\begin{equation}
\int_0^\infty\d t\int_{\mathbb R}\d k\;e^{-\eta t}\mathcal M(t,k)\,\chi(t,k)\ \longrightarrow\ \int_0^\infty\d t\int_{\mathbb R}\d k\;\mathcal M(t,k)\,\chi(t,k) .
\end{equation}
This follows from the dominated convergence theorem: the integrand converges pointwise, and by \eqref{eq:propagator_bound} its norm is at most $\norm{\Phi}^2\,|\chi(t,k)|$ for every $\eta>0$, which is integrable because $\chi$ decays rapidly.

We now show that this convergence carries over to the Fourier transforms in $t$. The Fourier transform in $t$ of a tempered distribution $f$, which we write $\mathcal F_tf$, is defined by moving it onto the test function, $\langle\mathcal F_tf,\chi\rangle=\langle f,\mathcal F_t\chi\rangle$, where $\mathcal F_t\chi$ is again a test function. It therefore preserves convergence: if a family of tempered distributions $f_\eta$ converges to $f$ as $\eta\to0^+$, i.e., $\langle f_\eta,\chi\rangle\to\langle f,\chi\rangle$ for every test function $\chi$, then
\begin{equation}
\langle\mathcal F_tf_\eta,\chi\rangle=\langle f_\eta,\mathcal F_t\chi\rangle\ \longrightarrow\ \langle f,\mathcal F_t\chi\rangle=\langle\mathcal F_tf,\chi\rangle .
\end{equation}
Since the Fourier transform in $t$ of the damped kernel is $\widetilde{\mathcal M}(\omega+i\eta,k)$, that of $\mathcal M(t,k)$ is its limit as $\eta\to0^+$, i.e., the boundary value \mbox{$\widetilde{\mathcal M}(\omega+i0^+,k)$}. By Step~3, $\mathcal M(t,k)$ is in turn the Fourier transform in $x$ of the retarded kernel $\mathcal M(t,x)$. The boundary value is therefore the Fourier transform of the retarded kernel in $(t,x)$, and for $\Im\omega>0$ its Fourier--Laplace transform is $\widetilde{\mathcal M}$ itself.
\end{proof}

\noindent The telegrapher's equation of Maxwell--Cattaneo theory (Section~\ref{sec:MC}) illustrates the corollary. There $V_{nh}=0$, $\Phi=v$ and $H_{nh}=\tau^{-1}$, so that $G_{nh}(t,x)=e^{-t/\tau}\delta(x)$ and
\begin{equation}\label{eq:memory_MC}
\mathcal M(t,x)=v^2e^{-t/\tau}\,\delta(x)\quad(t\geq0),\qquad \widetilde{\mathcal M}(\omega,k)=\frac{v^2\tau}{1-i\omega\tau} .
\end{equation}
The memory equation \eqref{eq:memory_time} is then the continuity equation with the flux given by Cattaneo's law in integral form,
\begin{equation}
\partial_t\rho(t,x)=v^2\int_0^te^{-(t-s)/\tau}\,\partial_x^2\rho(s,x)\,\d s-e^{-t/\tau}\,\partial_xq(0,x) .
\end{equation}
The kernel is local in space, $\nu_{nh}=0$, although the front speed of the full system is $\nu=|v|$. The support \eqref{eq:memory_causal_support} can thus be strictly smaller than the cone of the characteristic speeds: fronts are also generated by the coupling $\Phi$ between the two sectors, and not only by propagation within the nonhydrodynamic one.

The causality statement also connects directly to the microcausality--analyticity theorem as formulated and proved in~\cite[Section~3 and Appendix~A.3]{Creminelli:2026}. In that formulation, the theorem requires analyticity in the tube together with a polynomial growth bound, including control near the tube boundary, and both follow from \eqref{eq:ReL} in the region $\Im\omega>\nu\lvert\Im k\rvert$, which contains $\Tube$. There, by Lemma~\ref{lem:inverse_bound}(ii), $L_{nh}$ is invertible, with $\norm{L_{nh}^{-1}}\leq(\Im\omega-\nu\lvert\Im k\rvert)^{-1}$. The entries of $\widetilde{\mathcal M}$ are therefore rational functions of $(\omega,k)$ whose denominator, $\det L_{nh}$, does not vanish, so $\widetilde{\mathcal M}$ is analytic there, and $\norm{\widetilde{\mathcal M}}\leq\norm{\Phi}^2\norm{L_{nh}^{-1}}$ gives the resolvent estimate
\begin{equation}\label{eq:memory_tube_bound}
\norm{\widetilde{\mathcal M}(\omega,k)}
\leq\frac{\norm{\Phi}^2}{\Im\omega-\nu\lvert\Im k\rvert},
\qquad \Im\omega>\nu\lvert\Im k\rvert .
\end{equation}
With the front speed $\nu$, their theorem gives the support $|x|\leq\nu t$. The proof above obtains the sharper support \eqref{eq:memory_causal_support} directly from the finite propagation speed of the nonhydrodynamic sector. It corresponds to the larger region of analyticity $\Im\omega>\nu_{nh}\lvert\Im k\rvert$, in which \eqref{eq:ReL} and \eqref{eq:memory_tube_bound} hold with $\nu_{nh}$ in place of $\nu$.

For an admissible realization with a nontrivial nonhydrodynamic sector we define the time scale
\begin{equation}
\tau_\star = \norm{H_{nh}^{-1}} ,
\end{equation}
whose characterizations are collected in Section~\ref{sec:tau_star}. If the nonhydrodynamic sector is trivial, all modes are hydrodynamic and $\mathcal D=0$. We assume that it is nontrivial whenever $\tau_\star$ appears. In these terms, Lemma~\ref{lem:reducing} states that the restrictions of $(V,H)$ to the subspaces $W$ and $W_\perp$ of that lemma have time scales at most $\tau_\star$. The time scale $\tau_\star$ and the front speed $\nu$ fix a region of analyticity of the memory matrix around the origin.

\begin{corollary}[Causal diamond of the memory matrix]\label{cor:diamond}
Let the nonhydrodynamic sector be nontrivial. In the causal diamond
\begin{equation}\label{eq:diamond}
|\omega|+\nu|k|<\frac{1}{\tau_\star},
\end{equation}
$L_{nh}$ is invertible, the Neumann series of $L_{nh}^{-1}$ in powers of $H_{nh}^{-1}(i\omega\Id-ikV_{nh})$ converges absolutely, and
\begin{equation}\label{eq:diamond_Lnh}
\norm{L_{nh}(\omega,k)^{-1}}\leq\frac{\tau_\star}{1-\tau_\star(|\omega|+\nu|k|)} .
\end{equation}
Moreover, $\widetilde{\mathcal M}$ is analytic, with
\begin{equation}\label{eq:diamond_series}
\widetilde{\mathcal M}(\omega,k)=\sum_{j\geq0}\Phi^\dagger\left[H_{nh}^{-1}(i\omega\Id-ikV_{nh})\right]^jH_{nh}^{-1}\Phi,\qquad
\norm{\widetilde{\mathcal M}(\omega,k)}\leq\frac{\norm{\Phi}^2\tau_\star}{1-\tau_\star(|\omega|+\nu|k|)} .
\end{equation}
The $j$-th term is a homogeneous polynomial of degree $j$ in $(\omega,k)$. This series is therefore the gradient expansion of $\widetilde{\mathcal M}$, i.e., its Taylor expansion around the origin ordered by degree, and it converges absolutely in \eqref{eq:diamond}.
\end{corollary}
\begin{proof}
\proofitem{The Neumann series.} Write
\begin{equation}
L_{nh}=H_{nh}\,(\Id-K),\qquad K\equiv H_{nh}^{-1}(i\omega\Id-ikV_{nh}) .
\end{equation}
Since $\norm{H_{nh}^{-1}}=\tau_\star$ and $\norm{V_{nh}}\leq\nu$,
\begin{equation}
\norm{K}\leq\tau_\star(|\omega|+\nu|k|),
\end{equation}
which is smaller than one in \eqref{eq:diamond}. There, $\Id-K$ is invertible, and the Neumann series
\begin{equation}
L_{nh}^{-1}=(\Id-K)^{-1}H_{nh}^{-1}=\sum_{j\geq0}K^jH_{nh}^{-1}
\end{equation}
converges absolutely, with
\begin{equation}
\norm{L_{nh}^{-1}}\leq\sum_{j\geq0}\norm{K}^j\,\tau_\star\leq\frac{\tau_\star}{1-\tau_\star(|\omega|+\nu|k|)} .
\end{equation}
This is \eqref{eq:diamond_Lnh}.

\proofitem{The memory matrix.} Multiplying the series by $\Phi^\dagger$ on the left and by $\Phi$ on the right gives the series in \eqref{eq:diamond_series}, which converges absolutely for the same reason, and $\norm{\widetilde{\mathcal M}}\leq\norm{\Phi}^2\norm{L_{nh}^{-1}}$ gives the bound next to it. By Cramer's rule, the entries of $L_{nh}^{-1}$ are ratios of polynomials in $(\omega,k)$ with denominator $\det L_{nh}$, which does not vanish where $L_{nh}$ is invertible, so $\widetilde{\mathcal M}$ is analytic in the diamond. Finally, $K$ is linear in $(\omega,k)$, so the $j$-th term of the series is a homogeneous polynomial of degree $j$. Since the Taylor expansion of an analytic function is unique, the series is the Taylor expansion of $\widetilde{\mathcal M}$ around the origin, ordered by degree.
\end{proof}

\noindent Corollary~\ref{cor:diamond} is the counterpart, for generic covariantly stable polynomial spectral curves, of the causal diamond that Gavassino established for purely relaxational systems of arbitrary dimension~\cite{Gavassino:2026diamond}, whose resummed diffusivities are the entries of $\widetilde{\mathcal M}$ for Hermitian $V$ and $H$. His maximal information speed $w$ becomes the front speed $\nu$, and his gap $\tau_g^{-1}$ becomes the pseudospectral gap $\tau_\star^{-1}=\sigma_{\min}(H_{nh})$ (Lemma~\ref{lem:tau_star}). For normal $H_{nh}$, $\tau_\star^{-1}=\min_n|\Omega_n|$, which has the form of his diamond even when the $\Omega_n$ are not imaginary, as in the Goldstone model of Section~\ref{sec:goldstones} when its gapped modes oscillate at zero momentum.

\subsection{Poles of the memory matrix and damping rates}
\label{sec:poles}

The poles of $\widetilde{\mathcal M}$ are among the zeros of $\det L_{nh}$, and generically coincide with them. These zeros are the modes of $(V_{nh},H_{nh})$, i.e., of the nonhydrodynamic sector with $\psi_h$ set to zero. This pair is itself an admissible realization, without hydrodynamic sector, with front speed $\nu_{nh}\leq\nu$ and time scale $\norm{H_{nh}^{-1}}=\tau_\star$. By \eqref{eq:ReL} and Lemma~\ref{lem:inverse_bound}(ii), its modes obey $\Im\omega\leq\nu\lvert\Im k\rvert$, and by Corollary~\ref{cor:diamond} they lie outside the diamond \eqref{eq:diamond}.

The modes of the full system obey a sum rule, which at real momentum constrains their damping rates.

\begin{lemma}[Sum rule for the damping rates]\label{lem:damping}
Let $(V,H)$ be an admissible realization, with modes $\omega_j(k)$, $j=1,\ldots,n$. For every $k\in\mathbb C$,
\begin{equation}\label{eq:sum_rule_modes}
\sum_{j=1}^n\omega_j(k)=k\tr V+\sum_n\Omega_n ,
\end{equation}
where $\tr V=\sum_j\lambda_j$ is the sum of the characteristic speeds. In particular, for real $k$,
\begin{equation}\label{eq:damping_sum_rule}
\sum_{j=1}^n\big[-\Im\omega_j(k)\big]=\sum_n\gamma_n,\qquad 0\leq-\Im\omega_j(k)\leq\sum_n\gamma_n\quad\text{for every }j .
\end{equation}
\end{lemma}
\begin{proof}
\proofitem{The sum of the modes.} The modes are the zeros of $\det\mathcal L$, and $\mathcal L=-i\big[\omega\Id-T(k)\big]$ with $T(k)\equiv kV-iH$. They are therefore the eigenvalues of $T(k)$, and the sum of the eigenvalues of a matrix is its trace, so that
\begin{equation}
\sum_{j=1}^n\omega_j(k)=\tr T(k)=k\tr V-i\tr H .
\end{equation}
By Lemma~\ref{lem:kernel}, the eigenvalues of $H$ are $0$, with multiplicity $n_h$, and the $i\Omega_n$. Hence $-i\tr H=\sum_n\Omega_n$, which gives \eqref{eq:sum_rule_modes}.

\proofitem{Real momentum.} For real $k$, $k\tr V$ is real, and the imaginary part of \eqref{eq:sum_rule_modes} is
\begin{equation}
\sum_{j=1}^n\big[-\Im\omega_j(k)\big]=\sum_n\big(-\Im\Omega_n\big)=\sum_n\gamma_n .
\end{equation}
Every term on the left-hand side is nonnegative, because covariant stability gives $\Im\omega_j(k)\leq0$ at real $k$. Each of them is therefore at most the whole sum, which is the second statement in \eqref{eq:damping_sum_rule}.
\end{proof}

\noindent At real momentum, the total damping rate of the modes is thus independent of $k$ and equal to its value at $k=0$, where only the nonhydrodynamic modes contribute: whatever damping the hydrodynamic modes acquire at $k\neq0$ is lost by the nonhydrodynamic ones. No mode, hydrodynamic or not, is ever damped faster than the total zero-momentum rate $\sum_n\gamma_n$, which depends on $P$ alone. For a diffusive mode, this bounds $-\Im\omega(k)=\Re D\,k^2+\ldots$ at all real momenta, also beyond the radius of convergence of its small-momentum expansion.

\section{The time scale $\tau_\star$}
\label{sec:tau_star}

We now turn to the time scale $\tau_\star=\norm{H_{nh}^{-1}}$ introduced in Section~\ref{sec:memory_props}. Section~\ref{sec:tau_readings} characterizes it and discusses its physical interpretations. Section~\ref{sec:realization_dependence} shows that $\tau_\star$ depends on the realization, but only within a window fixed by $P$ alone, $\check\tau_\star\leq\tau_\star\leq\hat\tau_\star\leq\tau_\Omega$, where $\tau_\Omega$ is an explicit function of the nonhydrodynamic frequencies at zero momentum.

\subsection{Characterizations and interpretations}
\label{sec:tau_readings}

\begin{lemma}\label{lem:tau_star}
Let $H_{nh}$ be invertible and accretive, with eigenvalues $i\Omega_n$. Then:
\begin{enumerate}
\item[(i)] The inverse of $\tau_\star$ is the smallest singular value of $H_{nh}$,
\begin{equation}
\tau_\star^{-1}=\sigma_{\min}(H_{nh})=\min_{\norm{\mathbf y}=1}\norm{H_{nh}\mathbf y}=\min\{\norm{\delta H}:\ H_{nh}+\delta H\ \text{singular}\}.
\end{equation}
\item[(ii)] $\tau_\star$ is bounded below by the zero-momentum spectrum,
\begin{equation}\label{eq:tau_lower}
\max_n\frac{1}{|\Omega_n|}\leq\tau_\star ,
\end{equation}
with equality if $H_{nh}$ is normal and, when $H_{nh}$ is $2\times2$, only then.
\item[(iii)] If $\Re H_{nh}$ is positive definite, then
\begin{equation}
\tau_\star\leq\frac{1}{\lambda_{\min}(\Re H_{nh})} .
\end{equation}
\end{enumerate}
\end{lemma}
\begin{proof}
\proofitem{(i)} These are standard properties of singular values~\cite{Horn:2013}: the norm of the inverse of a matrix is the inverse of its smallest singular value, which is the minimum of $\norm{H_{nh}\mathbf y}$ over the unit vectors $\mathbf y$ and the distance from $H_{nh}$ to the singular matrices.

\proofitem{(ii) The lower bound.} The eigenvalues of $A\equiv H_{nh}^{-1}$ are the $1/(i\Omega_n)$. If $\mathbf y$ is a unit eigenvector of $A$ with eigenvalue $\mu$, then $|\mu|=\norm{A\mathbf y}\leq\norm{A}$. Hence
\begin{equation}
\max_n\frac{1}{|\Omega_n|}\leq\norm{A}=\tau_\star .
\end{equation}
If $H_{nh}$ is normal, so is $A$, and the norm of a normal matrix is the largest modulus of its eigenvalues, so equality holds.

\proofitem{Equality splits off an eigenspace.} Conversely, suppose that \eqref{eq:tau_lower} is an equality, and let $\mu$ be an eigenvalue of $A$ of largest modulus, so that $|\mu|=\norm{A}$. Its eigenvectors are directions of maximal stretching, $\norm{A\mathbf y}=\norm{A}\norm{\mathbf y}$. Equivalently, $B\equiv A/\mu$ has norm one and the eigenvalue one. The matrix $X\equiv\Id-B$ is then accretive, because for every $\mathbf x$
\begin{equation}
\Re\big(\mathbf x^\dagger X\mathbf x\big)=\norm{\mathbf x}^2-\Re\big(\mathbf x^\dagger B\mathbf x\big)\geq\norm{\mathbf x}^2-\norm{\mathbf x}\norm{B\mathbf x}\geq0 ,
\end{equation}
where the first inequality uses $\Re z\leq|z|$ and the Cauchy--Schwarz inequality, and the second uses $\norm{B}=1$. The kernel of $X$ is the eigenspace $E_\mu$ of $A$ with eigenvalue $\mu$. By Lemma~\ref{lem:kernel}, applied to $X$, $E_\mu$ and $E_\mu^\perp$ are invariant under $X$ and $X^\dagger$, hence under $A=\mu(\Id-X)$ and $A^\dagger$. In an adapted orthonormal basis, $X=0\oplus X'$ with $X'$ invertible, so that
\begin{equation}
A=\mu\Id\oplus A',\qquad A'=\mu(\Id-X'),\qquad H_{nh}=\mu^{-1}\Id\oplus A'^{-1} ,
\end{equation}
where $A'$ does not have the eigenvalue $\mu$. Just as accretivity rules out a Jordan block at the eigenvalue $0$ of $H$, equality in \eqref{eq:tau_lower} rules out one at the eigenvalue $\mu$ of $A$, and makes its eigenspace orthogonal to the rest of the spectrum.

\proofitem{Two-by-two matrices.} For $2\times2$ $H_{nh}$, either $E_\mu$ is the whole space and $A=\mu\Id$, or $E_\mu$ and $E_\mu^\perp$ are one-dimensional and $A$ is diagonal in an orthonormal basis. In both cases $A$ is normal, and so is $H_{nh}$.

\proofitem{Larger matrices.} For larger $H_{nh}$, equality only splits off $E_\mu$, and the block $A'$ need not be normal. For instance,
\begin{equation}
H_{nh}=\varepsilon\oplus\gamma\begin{pmatrix}1&2\\0&1\end{pmatrix},\qquad 0<\varepsilon\leq\frac{\gamma}{1+\sqrt2} ,
\end{equation}
is accretive and not normal, and has $\tau_\star=1/\varepsilon=\max_n1/|\Omega_n|$.

\proofitem{(iii)} This is Lemma~\ref{lem:inverse_bound}(ii) with $X=H_{nh}$ and $\mu=\lambda_{\min}(\Re H_{nh})$.

\end{proof}

\noindent Together with the definition, these give four equivalent or complementary readings of $\tau_\star$, none of which is privileged:
\begin{itemize}
\item \emph{Static and time-integrated response.} Add a time-independent and spatially homogeneous source $\xi=(\xi_h,\xi_{nh})$ to the right-hand side of \eqref{eq:master}. At zero frequency and momentum, the first equation forces $\xi_h=0$ for a stationary solution to exist and leaves $\psi_h$ free, while the second gives $H_{nh}\psi_{nh}=\xi_{nh}$. Hence
\begin{equation}
\sup_{\xi_{nh}\neq0} \frac{\norm{\psi_{nh}}}{\norm{\xi_{nh}}} = \sup_{\xi_{nh}\neq0} \frac{\norm{H_{nh}^{-1}\xi_{nh}}}{\norm{\xi_{nh}}} = \tau_\star ,
\end{equation}
so $\tau_\star$ is, by definition, the maximal static response of the nonhydrodynamic sector to homogeneous forcing. When all $\gamma_n>0$, Lemma~\ref{lem:inverse_bound}(ii) gives $H_{nh}^{-1}=\int_0^\infty e^{-tH_{nh}}\,\d t$, so $\tau_\star$ is also the maximal time-integrated response of the nonhydrodynamic sector to a unit initial perturbation at zero momentum.
\item \emph{Pseudospectral gap.} By (i), $\tau_\star^{-1}$ is the size of the smallest perturbation of $H_{nh}$ that creates a zero mode. Equivalently, $0$ belongs to the $\varepsilon$-pseudospectrum~\cite[Eqs.~(2.1)--(2.2)]{Trefethen:2005}
\begin{equation}
\sigma_\varepsilon(H_{nh})=\left\{z\in\mathbb{C}:\ \norm{(z\Id-H_{nh})^{-1}}>\varepsilon^{-1}\right\} ,
\end{equation}
where the norm of the resolvent is set to $+\infty$ on the spectrum of $H_{nh}$, precisely when $\varepsilon>\tau_\star^{-1}$.
\item \emph{Zero-momentum time scales.} By (ii), $\tau_\star$ is at least $\max_n1/|\Omega_n|$, the largest inverse modulus of the nonhydrodynamic frequencies at zero momentum, and equals it when $H_{nh}$ is normal. For non-normal $H_{nh}$ it can be larger, and this is how non-normality enters our bounds.
\item \emph{Dissipation rate.} By (iii), if $\lambda_{\min}(\Re H_{nh})>0$, then $\tau_\star$ is at most $1/\lambda_{\min}(\Re H_{nh})$, the inverse of the guaranteed decay rate of $\norm{\psi_{nh}}$. Indeed, by Corollary~\ref{cor:current}, homogeneous nonhydrodynamic configurations obey
\begin{equation}
\partial_tJ^t\leq-2\lambda_{\min}(\Re H_{nh})\,J^t ,
\end{equation}
so $J^t=\norm{\psi_{nh}}^2$ decays at least at twice that rate.
\end{itemize}

It should be emphasized once more that all of these readings refer to the norm of the realization. As such, turning any of them into a statement about the original model requires identifying the physical variables and their norm and, for the response reading, the map from physical sources or initial data to the nonhydrodynamic sector.

Note also that a realization presupposes a fully specified model: it is either read off equations of motion that already have the form \eqref{eq:aux_system}, in which case $\tau_\star$ is the inverse of the smallest singular value of $H_{nh}$, or constructed from the full spectral curve, which also determines $R$. The usefulness of $\tau_\star$ is therefore not primarily that it is easier to compute than $R$, but rather that it identifies the physical mechanism that controls both transport and the convergence of the gradient expansion: the front speed together with the response of the nonhydrodynamic sector. These are quantities that may be accessible in settings where the full gradient expansion is not.

\subsection{Realization dependence of \texorpdfstring{$\tau_\star$}{tau*}}
\label{sec:realization_dependence}

While $\nu$ is intrinsic (Corollary~\ref{cor:principal}), $\tau_\star$ is not. To give an example, consider $n=3$ with orthonormal basis $(\mathbf e_0;\mathbf e_1,\mathbf e_2)$, hydrodynamic sector spanned by $\mathbf e_0$, and
\begin{equation}
V=v\,(\mathbf e_0\mathbf e_1^\dagger+\mathbf e_1\mathbf e_0^\dagger),\qquad H=0\oplus\frac{1}{\sqrt2\,\tau_0}\begin{pmatrix}1&1\\-1&1\end{pmatrix},\qquad 0<v\leq1,\qquad \tau_0>0 ,
\end{equation}
so that $H_{nh}$ is normal, with eigenvalues $(1\pm i)/(\sqrt2\,\tau_0)$ of modulus $1/\tau_0$. For $\vartheta>0$, the matrix $S_\vartheta=\mathrm{diag}(1,1,\vartheta)$ commutes with $V$ and preserves the hydrodynamic sector. Therefore $(V,S_\vartheta HS_\vartheta^{-1})$ has the same spectral curve, with
\begin{equation}
H_{nh}(\vartheta)=\frac{1}{\sqrt2\,\tau_0}\begin{pmatrix}1&1/\vartheta\\-\vartheta&1\end{pmatrix},
\end{equation}
which is accretive if and only if $|\vartheta-1/\vartheta|\leq2$, i.e., $\sqrt2-1\leq\vartheta\leq\sqrt2+1$. The diffusivity and the front speed do not depend on $\vartheta$, but $\tau_\star$ does:
\begin{equation}
D=\frac{v^2\tau_0}{\sqrt2},\qquad \nu=v,\qquad \tau_\star(\vartheta)=\frac{\tau_0}{2\sqrt2}\left(\sqrt{8+u^2}+|u|\right),\qquad u=\vartheta-\frac1\vartheta .
\end{equation}
It grows from $\tau_0$ at $\vartheta=1$, where $H_{nh}$ is normal, to $(1+\sqrt3)\,\tau_0/\sqrt2$ at the ends of the admissible range. 

The realization dependence of $\tau_\star$ is, however, bracketed by two time scales that depend on $P$ alone. The first is the smallest value of $\tau_\star$ over the admissible realizations of $P$, with which our bounds on intrinsic quantities are sharpest, except for the improved sound bound of Proposition~\ref{prop:sound}(c), which involves the minimum over a restricted set of realizations (Section~\ref{sec:realization_bounds}). It exists because accretivity confines the admissible realizations to a compact set. To show this, and for the upper bound on $\tau_\star$ below, we use the following elementary facts.

\begin{lemma}[Schur forms]\label{lem:schur}
\begin{enumerate}
\item[(i)] The Frobenius norm of a matrix $Y$,
\begin{equation}\label{eq:frobenius}
\norm{Y}_F\equiv\Big(\sum_{m,n}|Y_{mn}|^2\Big)^{1/2}=\big(\tr Y^\dagger Y\big)^{1/2},
\end{equation}
bounds its operator norm, $\norm{Y}\leq\norm{Y}_F$, and both norms are invariant under unitary conjugation.
\item[(ii)] Let $Y$ be upper triangular, with diagonal entries $y_n$ and $\Re Y\succeq0$. Then
\begin{equation}\label{eq:schur_general}
|Y_{mn}|^2\leq4\,\Re y_m\,\Re y_n,\qquad m<n .
\end{equation}
\item[(iii)] Every square matrix $A$ has a Schur form $Y=U^\dagger AU$, with $U$ unitary and $Y$ upper triangular, with the eigenvalues of $A$ on its diagonal in any prescribed order~\cite{Horn:2013}. If $\Re A\succeq0$, then $\Re Y=U^\dagger(\Re A)\,U\succeq0$, so (ii) applies to $Y$.
\item[(iv)] Let $\Re A\succeq0$, with eigenvalues $a_n$ counted with algebraic multiplicity, and let $\Delta_A\equiv\big(4\sum_{m<n}\Re a_m\,\Re a_n\big)^{1/2}$. Then
\begin{equation}\label{eq:schur_norms}
\norm{A}_F^2\leq\sum_n|a_n|^2+\Delta_A^2,\qquad \norm{A}\leq\min\Bigg\{\bigg(\sum_n|a_n|^2+\Delta_A^2\bigg)^{1/2},\ \max_n|a_n|+\Delta_A\Bigg\} .
\end{equation}
\end{enumerate}
\end{lemma}
\begin{proof}
\proofitem{(i)} The two expressions in \eqref{eq:frobenius} agree because $(Y^\dagger Y)_{nn}=\sum_m|Y_{mn}|^2$. The second one, $\norm{Y}_F^2=\tr Y^\dagger Y$, does not refer to a basis. By the Cauchy--Schwarz inequality applied to each row of $Y$,
\begin{equation}
\norm{Y\mathbf x}^2=\sum_m\Big|\sum_nY_{mn}x_n\Big|^2\leq\sum_m\Big(\sum_n|Y_{mn}|^2\Big)\norm{\mathbf x}^2=\norm{Y}_F^2\,\norm{\mathbf x}^2 .
\end{equation}
Hence $\norm{Y}\leq\norm{Y}_F$. For unitary $U$, $\norm{U^\dagger YU\mathbf x}=\norm{Y(U\mathbf x)}$ with $\norm{U\mathbf x}=\norm{\mathbf x}$, so the operator norm is invariant under unitary conjugation. So is the Frobenius norm, by its expression as a trace and the cyclicity of the trace,
\begin{equation}
\norm{U^\dagger YU}_F^2=\tr\big[(U^\dagger YU)^\dagger(U^\dagger YU)\big]=\tr\big[U^\dagger Y^\dagger YU\big]=\tr Y^\dagger Y=\norm{Y}_F^2 .
\end{equation}

\proofitem{(ii)} The entries of $\Re Y=(Y+Y^\dagger)/2$ are
\begin{equation}\label{eq:ReT_entries}
(\Re Y)_{nn}=\Re y_n,\qquad (\Re Y)_{mn}=\frac{Y_{mn}}{2},\qquad (\Re Y)_{nm}=\frac{\overline{Y_{mn}}}{2}\qquad(m<n) .
\end{equation}
For $m<n$, the quadratic form of $\Re Y$ is nonnegative in particular on the vectors whose only nonzero components are the $m$th and the $n$th. The $2\times2$ matrix formed by the entries \eqref{eq:ReT_entries} in rows and columns $m$ and $n$ is therefore positive semidefinite, and its determinant is nonnegative,
\begin{equation}
\Re y_m\,\Re y_n-\frac{|Y_{mn}|^2}{4}\geq0 .
\end{equation}

\proofitem{(iii)} Unitary conjugation commutes with taking the real part and preserves positive semidefiniteness.

\proofitem{(iv)} Let $Y$ be a Schur form of $A$, and write $Y=Y_{\rm d}+N$, where $Y_{\rm d}$ is its diagonal part, with entries $a_n$, and $N$ is its strictly upper triangular part. By (ii) and (iii),
\begin{equation}
\norm{N}_F^2=\sum_{m<n}|Y_{mn}|^2\leq4\sum_{m<n}\Re a_m\,\Re a_n=\Delta_A^2 .
\end{equation}
By (i), the Frobenius norm is invariant under unitary conjugation, so that
\begin{equation}
\norm{A}_F^2=\norm{Y}_F^2=\sum_n|a_n|^2+\norm{N}_F^2\leq\sum_n|a_n|^2+\Delta_A^2 .
\end{equation}
This is the first bound in \eqref{eq:schur_norms} and, with $\norm{A}\leq\norm{A}_F$, the first entry of the minimum. For the second entry, the norm of a diagonal matrix is the largest modulus of its entries, so that
\begin{equation}
\norm{A}=\norm{Y}\leq\norm{Y_{\rm d}}+\norm{N}\leq\max_n|a_n|+\norm{N}_F\leq\max_n|a_n|+\Delta_A .
\end{equation}
\end{proof}

\noindent The off-diagonal entries of a Schur form, which measure the non-normality of $A$, are thus limited by the real parts of the eigenvalues they connect. The two estimates of the norm in (iv) treat the diagonal part differently: the first pays for all diagonal entries but adds the off-diagonal part in quadrature, and the second pays only for the largest diagonal entry but adds the off-diagonal part linearly.

\begin{proposition}[Intrinsic time scale]\label{prop:tauP}
Let $P$ be covariantly stable, with $n_h<\deg P$. Its admissible realizations form a nonempty compact set, on which $\tau_\star$ is continuous. Hence the minimum
\begin{equation}\label{eq:tau_check}
\check\tau_\star\equiv\min\left\{\tau_\star(V,H):\ (V,H)\ \text{admissible realization of }P\right\}
\end{equation}
exists and is attained at some admissible realization. Moreover,
\begin{equation}\label{eq:tau_check_lower}
\check\tau_\star\geq\frac{1}{\min_n|\Omega_n|}>0 ,
\end{equation}
with equality if some admissible realization of $P$ has a normal $H_{nh}$ and, when $\deg P-n_h=2$, only then.
\end{proposition}
\begin{proof}
\proofitem{The set of admissible realizations.} By Theorem~\ref{thm:main}, $P$ has an admissible realization. By Corollary~\ref{cor:principal}, every admissible realization has dimension $n=\deg P$, and $c$ is the coefficient of $\omega^n$ in $P$ divided by $(-i)^n$. The admissible realizations of $P$ are therefore the pairs $(V,H)$ of $n\times n$ matrices with
\begin{equation}
V=V^\dagger,\qquad\norm{V}\leq1,\qquad\Re H\succeq0,\qquad\det(-i\omega\Id+ikV+H)=\frac{P(\omega,k)}{c} .
\end{equation}

\proofitem{This set is compact.} The conditions above are closed, the last one being a finite set of polynomial equations in the entries of $V$ and $H$. They also define a bounded set. Indeed, $\norm{V}\leq1$, and at $k=0$ the last condition fixes the eigenvalues $h_i$ of $H$: $0$ with multiplicity $n_h$, and the $i\Omega_n$ (Lemma~\ref{lem:kernel}). Their real parts are $0$ and the $\gamma_n$, so the first bound in \eqref{eq:schur_norms} gives
\begin{equation}
\norm{H}_F^2\leq\sum_i|h_i|^2+4\sum_{i<j}\Re h_i\,\Re h_j\leq\sum_n|\Omega_n|^2+2\Big(\sum_n\gamma_n\Big)^2 .
\end{equation}
A closed and bounded set of matrices is compact~\cite{Horn:2013}. Accretivity is essential here: the similarity $S_\vartheta$ of the example above leaves $P$ unchanged for every $\vartheta>0$, and only accretivity confines $\vartheta$ to a compact interval.

\proofitem{The time scale is continuous.} Let $\sigma_1(A)\geq\sigma_2(A)\geq\cdots\geq\sigma_n(A)\geq0$ be the singular values of an $n\times n$ matrix $A$, in decreasing order and counted with multiplicity. By Lemma~\ref{lem:kernel}, $H=0\oplus H_{nh}$ in an orthonormal basis, with $H_{nh}$ invertible. The singular values of $H$ are therefore the $n-n_h$ singular values of $H_{nh}$, which are positive, followed by $n_h$ zeros. The smallest singular value of $H_{nh}$ is thus the $(n-n_h)$-th of $H$ and, by Lemma~\ref{lem:tau_star}(i),
\begin{equation}
\tau_\star^{-1}=\sigma_{\min}(H_{nh})=\sigma_{n-n_h}(H)>0 .
\end{equation}
The last expression refers to $H$ alone, and not to the adapted basis, which varies with the realization. For each $i$, $\sigma_i$ is continuous, $|\sigma_i(A)-\sigma_i(B)|\leq\norm{A-B}$~\cite{Horn:2013}, and the index $n-n_h$ is the same for all admissible realizations of $P$, because $n=\deg P$ and $n_h$ is intrinsic. Hence $\tau_\star^{-1}$ is a positive continuous function on a nonempty compact set. By Weierstrass's theorem~\cite{Horn:2013}, it attains its maximum, and $\tau_\star$ its minimum $\check\tau_\star$.

\proofitem{The lower bound.} By Lemma~\ref{lem:tau_star}(ii), every admissible realization has
\begin{equation}
\tau_\star\geq\max_n\frac{1}{|\Omega_n|}=\frac{1}{\min_n|\Omega_n|} ,
\end{equation}
with equality if its $H_{nh}$ is normal. This gives \eqref{eq:tau_check_lower}, with equality if some admissible realization has a normal $H_{nh}$. Conversely, let equality hold in \eqref{eq:tau_check_lower}, with $n-n_h=2$. The minimum is attained at some admissible realization, whose $2\times2$ matrix $H_{nh}$ then has $\tau_\star=\max_n1/|\Omega_n|$. By Lemma~\ref{lem:tau_star}(ii), it is normal.
\end{proof}

\noindent The second time scale retains, of the realization, only the fact that $H_{nh}$ is an accretive matrix with eigenvalues $i\Omega_n$ (Lemma~\ref{lem:kernel}),
\begin{equation}\label{eq:tau_hat}
\hat\tau_\star\equiv\max\left\{\norm{X^{-1}}:\ X\ \text{accretive, with eigenvalues }i\Omega_n\right\} ,
\end{equation}
where the eigenvalues are counted with algebraic multiplicity. It is fixed by the roots of $P(\omega,0)$, and by construction it is the sharpest upper bound on $\tau_\star$ that follows from accretivity and the zero-momentum spectrum alone. The following proposition shows that the maximum exists, computes it as the norm of an explicit matrix and bounds it in closed form, so that the realization dependence of $\tau_\star$ is confined to an intrinsic window.

When all the $\Omega_n$ are damped, neither the matrix $T_\Omega$ of part (ii) nor its extremal property is new. The matrix $i\,T_\Omega$ is the triangular model of Liv\v{s}ic for a dissipative operator with imaginary part of rank one~\cite{Livsic:1954,Brodskii:1971}. A Cayley transform makes part (ii) a case of the theorem that, among the contractions annihilated by a given polynomial with roots in the open unit disk, the model operator maximizes the norm of every rational function of them that is regular at those roots~\cite{SzNagy:1969}, \cite[Lemma~3.6(2)]{Szehr:2014}. For accretive $\ell\times\ell$ matrices, Davies and Simon proved the sharp bound $\norm{X^{-1}}\leq\cot[\pi/(4\ell)]/\min_n|\Omega_n|$, which uses the spectrum only through its distance to the origin~\cite[Eq.~(6.11)]{Davies:2006}; it is attained at $X=T_\Omega^{-1}$ when all the $\Omega_n$ coincide and are purely damped. Our proof of part (ii) is direct and also covers undamped frequencies.

\begin{proposition}[Intrinsic bounds on $\tau_\star$]\label{prop:tauOmega}
Let $P$ be covariantly stable, with $n_h<\deg P$ and nonhydrodynamic frequencies $\Omega_n$ at zero momentum, $\gamma_n=-\Im\Omega_n\geq0$, and let
\begin{equation}\label{eq:tauOmega}
\begin{gathered}
g_n\equiv\frac{\gamma_n}{|\Omega_n|^2},\qquad \Delta_\Omega\equiv\bigg(4\sum_{m<n}g_mg_n\bigg)^{1/2},\\
\tau_\Omega\equiv\min\Bigg\{\bigg(\sum_n\frac{1}{|\Omega_n|^2}+\Delta_\Omega^2\bigg)^{1/2},\ \frac{1}{\min_n|\Omega_n|}+\Delta_\Omega\Bigg\} .
\end{gathered}
\end{equation}
Then the maximum in \eqref{eq:tau_hat} exists, and every admissible realization of $P$ obeys
\begin{equation}\label{eq:tau_window}
\frac{1}{\min_n|\Omega_n|}\leq\check\tau_\star\leq\tau_\star\leq\hat\tau_\star\leq\tau_\Omega\leq\sqrt2\,\sum_n\frac{1}{|\Omega_n|} .
\end{equation}
Moreover:
\begin{enumerate}
\item[(i)] If at most one of the $\Omega_n$ is damped, $\gamma_n>0$, then $H_{nh}$ is normal in every admissible realization, and $\check\tau_\star=\tau_\star=\hat\tau_\star=\tau_\Omega=1/\min_n|\Omega_n|$.
\item[(ii)] For any ordering of the $\Omega_n$, let $T_\Omega$ be the upper triangular matrix with entries
\begin{equation}\label{eq:T_Omega}
(T_\Omega)_{nn}=\frac{1}{i\Omega_n},\qquad (T_\Omega)_{mn}=2\sqrt{g_mg_n}\quad(m<n),\qquad (T_\Omega)_{mn}=0\quad(m>n) .
\end{equation}
Then $\hat\tau_\star=\norm{T_\Omega}$, the largest singular value of $T_\Omega$, and the maximum in \eqref{eq:tau_hat} is attained at $X=T_\Omega^{-1}$. In particular, if $\deg P-n_h=2$, then
\begin{equation}\label{eq:tau_2x2}
\hat\tau_\star=\norm{\begin{pmatrix}1/(i\Omega_1)&2\sqrt{g_1g_2}\\0&1/(i\Omega_2)\end{pmatrix}}=\bigg[\frac f2+\frac12\Big(f^2-\frac{4}{|\Omega_1\Omega_2|^2}\Big)^{1/2}\bigg]^{1/2} ,
\end{equation}
with $f=|\Omega_1|^{-2}+|\Omega_2|^{-2}+4g_1g_2$.
\item[(iii)] The sum $\sum_ng_n$ enters the bounds of Section~\ref{sec:diffusivity} that involve only intrinsic data, which we call trace bounds. It obeys $\sum_ng_n\leq\hat\tau_\star$.
\end{enumerate}
\end{proposition}
\begin{proof}
Throughout, $X$ is an accretive matrix with eigenvalues $i\Omega_n$. It is invertible, because the $\Omega_n$ are nonzero, and $\Re(X^{-1})\succeq0$ by Lemma~\ref{lem:inverse_bound}(iii). The eigenvalues of $X^{-1}$ are the $1/(i\Omega_n)$, with moduli $1/|\Omega_n|$ and real parts $\gamma_n/|\Omega_n|^2=g_n$. By Lemma~\ref{lem:schur}(iii), $X^{-1}$ has a Schur form $T=U^\dagger X^{-1}U$, with $U$ unitary, with the $1/(i\Omega_n)$ on its diagonal in any prescribed order, and with $\Re T\succeq0$. We begin with (ii), which also shows that the maximum exists.

\proofitem{(ii) The Schur form in terms of $T_\Omega$.} Let the diagonal of $T$ be in the order chosen for $T_\Omega$, and let $B\equiv\Re T$. Since $T$ is upper triangular, \eqref{eq:ReT_entries} gives
\begin{equation}\label{eq:B_entries}
B_{nn}=\Re T_{nn}=g_n,\qquad T_{mn}=2B_{mn}\quad(m<n) .
\end{equation}
Let $\mathbf e_n$ be the standard basis vectors. Since $B\succeq0$, it has a positive semidefinite square root $B^{1/2}$, and its columns $\mathbf b_n\equiv B^{1/2}\mathbf e_n$ obey $\mathbf b_m^\dagger\mathbf b_n=\mathbf e_m^\dagger B\,\mathbf e_n=B_{mn}$. In particular, $\norm{\mathbf b_n}^2=g_n$. Let $\mathbf c_n\equiv\mathbf b_n/\sqrt{g_n}$ if $g_n>0$, and let $\mathbf c_n$ be any unit vector if $g_n=0$, in which case $\mathbf b_n=0$. The $\mathbf c_n$ are unit vectors with $\mathbf b_n=\sqrt{g_n}\,\mathbf c_n$, and they relate $T$ to $T_\Omega$ entry by entry,
\begin{equation}\label{eq:entrywise}
T_{mn}=(T_\Omega)_{mn}\,\mathbf c_m^\dagger\mathbf c_n\qquad\text{for all }m,n .
\end{equation}
On the diagonal, $\mathbf c_n^\dagger\mathbf c_n=1$ and $T_{nn}=1/(i\Omega_n)=(T_\Omega)_{nn}$. For $m<n$, \eqref{eq:B_entries} gives $T_{mn}=2\,\mathbf b_m^\dagger\mathbf b_n=2\sqrt{g_mg_n}\,\mathbf c_m^\dagger\mathbf c_n$, and $2\sqrt{g_mg_n}=(T_\Omega)_{mn}$ by \eqref{eq:T_Omega}. For $m>n$, both $T_{mn}$ and $(T_\Omega)_{mn}$ vanish, because both matrices are upper triangular.

\proofitem{An isometry.} By \eqref{eq:entrywise}, $T$ is the entrywise product of $T_\Omega$ with a matrix of inner products of unit vectors. Such a product does not increase the norm, a fact that goes back to Schur~\cite{Schur:1911} (see also~\cite[Theorem~8.7]{Paulsen:2002}) and that we derive as follows. Let $Z$ be the linear map with $Z\mathbf e_n=\mathbf e_n\otimes\mathbf c_n$. It is an isometry, $Z^\dagger Z=\Id$, because
\begin{equation}
(Z^\dagger Z)_{mn}=(\mathbf e_m\otimes\mathbf c_m)^\dagger(\mathbf e_n\otimes\mathbf c_n)=(\mathbf e_m^\dagger\mathbf e_n)\,(\mathbf c_m^\dagger\mathbf c_n)=\delta_{mn}\norm{\mathbf c_n}^2=\delta_{mn} ,
\end{equation}
so that $\norm{Z\mathbf x}^2=\mathbf x^\dagger Z^\dagger Z\mathbf x=\norm{\mathbf x}^2$ for every $\mathbf x$, and $\norm{Z}=1$. It need not be unitary, however, since for more than one nonhydrodynamic mode it maps into a larger space. Moreover,
\begin{equation}
\big(Z^\dagger(T_\Omega\otimes\Id)Z\big)_{mn}=(\mathbf e_m\otimes \mathbf c_m)^\dagger(T_\Omega\otimes\Id)(\mathbf e_n\otimes \mathbf c_n)=(T_\Omega)_{mn}\,\mathbf c_m^\dagger \mathbf c_n=T_{mn} ,
\end{equation}
where the last step is \eqref{eq:entrywise}. Hence $T=Z^\dagger(T_\Omega\otimes\Id)Z$, a compression of $T_\Omega\otimes\Id$ to the range of $Z$, and
\begin{equation}\label{eq:norm_chain}
\norm{X^{-1}}=\norm{T}=\norm{Z^\dagger(T_\Omega\otimes\Id)Z}\leq\norm{Z^\dagger}\,\norm{T_\Omega\otimes\Id}\,\norm{Z}=\norm{T_\Omega\otimes\Id}=\norm{T_\Omega} .
\end{equation}
The first equality is the invariance of the norm under unitary conjugation (Lemma~\ref{lem:schur}(i)). The inequality is the submultiplicativity of the norm. The next equality holds because $\norm{Z}=1$ and a matrix and its adjoint have the same norm. The last one holds because $T_\Omega\otimes\Id$ is a direct sum of copies of $T_\Omega$, and the norm of a direct sum is the largest of the norms of its summands.

\proofitem{The maximum exists.} As in \eqref{eq:ReT_entries}, $(\Re T_\Omega)_{mn}=\sqrt{g_mg_n}$ for all $m$ and $n$, i.e.,
\begin{equation}
\Re T_\Omega=\mathbf w\mathbf w^\dagger\succeq0,\qquad \mathbf w\equiv\big(\sqrt{g_1},\sqrt{g_2},\ldots\big)^\top .
\end{equation}
The triangular matrix $T_\Omega$ has the eigenvalues $1/(i\Omega_n)$, so it is invertible. By Lemma~\ref{lem:inverse_bound}(iii), its inverse is accretive, with eigenvalues $i\Omega_n$. Thus $X=T_\Omega^{-1}$ is one of the matrices in \eqref{eq:tau_hat}, and it attains the bound \eqref{eq:norm_chain}. The maximum in \eqref{eq:tau_hat} therefore exists, and $\hat\tau_\star=\norm{T_\Omega}$ for the chosen ordering, and hence for any.

\proofitem{Two modes.} For $\deg P-n_h=2$, $T_\Omega$ is the triangular $2\times2$ matrix in \eqref{eq:tau_2x2}. The squares of its two singular values are the eigenvalues of $T_\Omega^\dagger T_\Omega$, whose trace is $\norm{T_\Omega}_F^2=|\Omega_1|^{-2}+|\Omega_2|^{-2}+4g_1g_2=f$ and whose determinant is $|\det T_\Omega|^2=1/|\Omega_1\Omega_2|^2$. The larger of them is
\begin{equation}
\norm{T_\Omega}^2=\frac f2+\frac12\Big(f^2-\frac{4}{|\Omega_1\Omega_2|^2}\Big)^{1/2} ,
\end{equation}
which gives \eqref{eq:tau_2x2}.

\proofitem{The chain of inequalities.} In every admissible realization, $H_{nh}$ is one of the matrices $X$ (Lemma~\ref{lem:kernel}), so $\tau_\star\leq\hat\tau_\star$. The second inequality in \eqref{eq:tau_window} is the definition of $\check\tau_\star$, and the first is \eqref{eq:tau_check_lower}. For $\hat\tau_\star\leq\tau_\Omega$, Lemma~\ref{lem:schur}(iv) applies to $A=X^{-1}$, with $\Delta_{X^{-1}}=\Delta_\Omega$, which is how $\Delta_\Omega$ arises. Its second bound reads
\begin{equation}
\norm{X^{-1}}\leq\min\Bigg\{\bigg(\sum_n\frac{1}{|\Omega_n|^2}+\Delta_\Omega^2\bigg)^{1/2},\ \frac{1}{\min_n|\Omega_n|}+\Delta_\Omega\Bigg\}=\tau_\Omega
\end{equation}
for every $X$, and in particular for the one that attains the maximum. For the last one, $\tau_\Omega$ is defined as a minimum, so it is enough to bound its first entry. Since $g_n\leq1/|\Omega_n|$,
\begin{equation}
\sum_n\frac{1}{|\Omega_n|^2}+\Delta_\Omega^2\leq\sum_n\frac{1}{|\Omega_n|^2}+4\sum_{m<n}\frac{1}{|\Omega_m||\Omega_n|}=2\Big(\sum_n\frac{1}{|\Omega_n|}\Big)^2-\sum_n\frac{1}{|\Omega_n|^2} ,
\end{equation}
which is smaller than $2\big(\sum_n1/|\Omega_n|\big)^2$.

\proofitem{(i)} If at most one of the $\gamma_n$ is positive, every product $g_mg_n$ with $m\neq n$ vanishes. Then $\Delta_\Omega=0$ and $\tau_\Omega=1/\min_n|\Omega_n|$, which turns \eqref{eq:tau_window} into a chain of equalities up to $\tau_\Omega$. Moreover, for $X=H_{nh}$, Lemma~\ref{lem:schur}(ii) gives $|T_{mn}|^2\leq4\,g_mg_n=0$ for $m<n$. The Schur form $T$ of $H_{nh}^{-1}$ is therefore diagonal, so $H_{nh}^{-1}$ and $H_{nh}$ are normal.

\proofitem{(iii)} The norm of a matrix is at least that of its real part: $\norm{\Re T_\Omega}\leq(\norm{T_\Omega}+\norm{T_\Omega^\dagger})/2=\norm{T_\Omega}$. By (ii),
\begin{equation}
\hat\tau_\star=\norm{T_\Omega}\geq\norm{\Re T_\Omega}=\norm{\mathbf w\mathbf w^\dagger}=\norm{\mathbf w}^2=\sum_ng_n .
\end{equation}
\end{proof}

\noindent Proposition~\ref{prop:tauOmega} confines the realization dependence of $\tau_\star$ to the window $[\check\tau_\star,\hat\tau_\star]$. In the example above, $\check\tau_\star=\tau_0$ and, by \eqref{eq:tau_2x2}, $\hat\tau_\star=(1+\sqrt3)\,\tau_0/\sqrt2$, the value reached at the ends of the admissible range of $\vartheta$. The realizations $H_{nh}(\vartheta)$ therefore exhaust the window, and the explicit bound, $\tau_\Omega=2\tau_0$, lies less than $4\%$ above it. Every bound of Section~\ref{sec:bounds} that contains $\tau_\star$ is monotonic in it, and therefore implies a bound with $\tau_\star$ replaced by $\hat\tau_\star$ or $\tau_\Omega$, expressed through the front speed, the hydrodynamic speeds and the zero-momentum spectrum. Section~\ref{sec:realization_bounds} collects these versions and compares the roles of $\check\tau_\star$, $\hat\tau_\star$ and $\tau_\Omega$. The most important one concerns the convergence radius (Corollary~\ref{cor:R_intrinsic}): through it, $\tau_\Omega$ makes the hydrohedron bounds expressible in a simple closed-form way in terms of familiar intrinsic quantities.

Neither entry of the minimum in \eqref{eq:tauOmega} is always the smaller one. With $\Omega_{n_0}$ a frequency of smallest modulus, the first entry is the smaller one if and only if $\sum_{n\neq n_0}|\Omega_n|^{-2}\leq2\Delta_\Omega/|\Omega_{n_0}|$, as for conformal BDNK sound (Section~\ref{sec:BDNK}). The second is the smaller one for weak damping, as in the Goldstone model of Section~\ref{sec:goldstones} for $\varpi^2>15\gamma^2$, and it reduces to the exact value $1/\min_n|\Omega_n|$ when $\Delta_\Omega=0$.

The realizations $(V,S_\vartheta HS_\vartheta^{-1})$ above are related by a similarity. We return to this freedom in Section~\ref{sec:outlook}.

\section{Bounds}
\label{sec:bounds}

We now derive our bounds. Section~\ref{sec:diffusivity} bounds the diffusivities and Section~\ref{sec:R} the convergence radius of the hydrodynamic gradient expansion. Section~\ref{sec:saturation} characterizes the models that saturate these bounds. The bounds are stated for a given admissible realization, with its time scale $\tau_\star$, and Section~\ref{sec:realization_bounds} collects the versions that depend on $P$ alone.

\subsection{Diffusivity bounds}
\label{sec:diffusivity}

\subsubsection{General bounds}

The upper bounds of this subsection rest on the following estimate of the coupling between the hydrodynamic and the nonhydrodynamic sectors.

\begin{lemma}[Coupling bound]\label{lem:coupling}
For every $\psi_h\in\Nh$,
\begin{equation}\label{Phi_bound}
\norm{\Phi \psi_h}^2+\norm{V_h \psi_h}^2 = \norm{V \begin{pmatrix}
\psi_h \\
0
\end{pmatrix}}^2 \leq \nu^2\norm{\psi_h}^2 .
\end{equation}
Consequently $\norm{\Phi}\leq\nu$, the eigenvalues of $V_h$ lie in $[-\nu,\nu]$, and
\begin{equation}\label{eq:coupling_matrix}
\Phi^\dagger\Phi\preceq\nu^2\Id-V_h^2 .
\end{equation}
In particular, if $n_h\geq1$ and $V_h^2=v_h^2\Id$, then $|v_h|\leq\nu$ and $\norm{\Phi}^2\leq\nu^2-v_h^2$.
\end{lemma}
\begin{proof}
\proofitem{The identity and the bound.} The two components of
\begin{equation}
V\begin{pmatrix}\psi_h\\0\end{pmatrix}=\begin{pmatrix}V_h\psi_h\\ \Phi\psi_h\end{pmatrix}
\end{equation}
are orthogonal, which gives the equality in \eqref{Phi_bound}, and the inequality is the definition of $\nu=\norm{V}$.

\proofitem{The consequences.} Dropping either term on the left-hand side of \eqref{Phi_bound} gives $\norm{\Phi\psi_h}\leq\nu\norm{\psi_h}$ and $\norm{V_h\psi_h}\leq\nu\norm{\psi_h}$, i.e., $\norm{\Phi}\leq\nu$ and $\norm{V_h}\leq\nu$. Since $V_h$ is a compression of the Hermitian matrix $V$, it is Hermitian. Its eigenvalues are therefore real and lie in $[-\nu,\nu]$, and $\norm{V_h\psi_h}^2=\psi_h^\dagger V_h^2\,\psi_h$. Thus \eqref{Phi_bound} reads
\begin{equation}
\psi_h^\dagger\big(\Phi^\dagger\Phi+V_h^2\big)\,\psi_h\leq\nu^2\,\psi_h^\dagger\psi_h\qquad\text{for every }\psi_h\in\Nh ,
\end{equation}
which is \eqref{eq:coupling_matrix}. If $n_h\geq1$ and $V_h^2=v_h^2\Id$, then $|v_h|=\norm{V_h}\leq\nu$ and \eqref{eq:coupling_matrix} becomes $\Phi^\dagger\Phi\preceq(\nu^2-v_h^2)\,\Id$, i.e., $\norm{\Phi}^2\leq\nu^2-v_h^2$.
\end{proof}

\begin{proposition}\label{prop:general}
For every admissible realization with $n_h\geq1$,
\begin{equation}\label{D0_bound_general}
\Re\mathcal D\succeq0,\qquad \norm{\mathcal{D}} \leq \norm{\Phi}^2 \tau_\star\leq\nu^2\tau_\star .
\end{equation}
If $V_h^2 = v_h^2 \Id$, then
\begin{equation}\label{D0_bound_relational}
\norm{\mathcal{D}} \leq (\nu^2 - v_h^2) \tau_\star .
\end{equation}
Moreover,
\begin{equation}\label{eq:trace_bound_general}
\begin{aligned}
\Re\mathcal D&\preceq\norm{\Re(H_{nh}^{-1})}\,\big(\nu^2\Id-V_h^2\big)
\preceq\,\big(\nu^2\Id-V_h^2\big)\, \min\Bigg\{\tau_\star,\ \sum_n\frac{\gamma_n}{|\Omega_n|^2}\Bigg\},
\end{aligned}
\end{equation}
and
\begin{equation}\label{eq:trace_of_D}
\tr\Re\mathcal D\leq\norm{\Phi}^2\sum_n\frac{\gamma_n}{|\Omega_n|^2} ,
\end{equation}
with $\norm{\Phi}^2\leq\nu^2-v_h^2$ if $V_h^2=v_h^2\Id$.
\end{proposition}
\begin{proof}
Throughout, $B\equiv\Re(H_{nh}^{-1})$, which is positive semidefinite by Lemma~\ref{lem:inverse_bound}(iii), so that $\Re\mathcal D=\Phi^\dagger B\,\Phi$.

\proofitem{The bounds with $\tau_\star$.} The first statement, $\Re\mathcal D\succeq0$, is Corollary~\ref{cor:posreal}. Since the operator norm is submultiplicative and $\norm{\Phi^\dagger}=\norm{\Phi}$, \eqref{eq:D0} gives
\begin{equation}
\norm{\mathcal D}=\norm{\Phi^\dagger H_{nh}^{-1}\Phi}\leq\norm{\Phi}^2\,\norm{H_{nh}^{-1}}=\norm{\Phi}^2\tau_\star .
\end{equation}
By Lemma~\ref{lem:coupling}, $\norm{\Phi}^2\leq\nu^2$, and $\norm{\Phi}^2\leq\nu^2-v_h^2$ if $V_h^2=v_h^2\Id$. This gives \eqref{D0_bound_general} and \eqref{D0_bound_relational}.

\proofitem{The matrix bound.} Since $0\preceq B\preceq\norm{B}\,\Id$, and by \eqref{eq:coupling_matrix},
\begin{equation}
\Re\mathcal D=\Phi^\dagger B\,\Phi\preceq\norm{B}\,\Phi^\dagger\Phi\preceq\norm{B}\,\big(\nu^2\Id-V_h^2\big) ,
\end{equation}
which is the first inequality in \eqref{eq:trace_bound_general}.

\proofitem{Two estimates of $\norm{B}$.} First, $\norm{B}\leq\big(\norm{H_{nh}^{-1}}+\norm{(H_{nh}^{-1})^\dagger}\big)/2=\tau_\star$. Second, the norm of a positive semidefinite matrix is its largest eigenvalue, which is at most its trace, so that
\begin{equation}\label{eq:trace_estimate}
\norm{\Re(H_{nh}^{-1})}\leq\tr\Re(H_{nh}^{-1})=\Re\tr H_{nh}^{-1}=\sum_n\Re\frac{1}{i\Omega_n}=\sum_n\frac{\gamma_n}{|\Omega_n|^2} .
\end{equation}
Together, the two estimates give the second inequality in \eqref{eq:trace_bound_general}.

\proofitem{The trace of $\Re\mathcal D$.} By the cyclicity of the trace, and since $\Phi\Phi^\dagger\preceq\norm{\Phi}^2\Id$,
\begin{equation}
\tr\Re\mathcal D=\tr\big(\Phi^\dagger B\,\Phi\big)=\tr\big(B^{1/2}\Phi\Phi^\dagger B^{1/2}\big)\leq\norm{\Phi}^2\tr B ,
\end{equation}
and $\tr B$ is given by \eqref{eq:trace_estimate}. This is \eqref{eq:trace_of_D}. The bound on $\norm{\Phi}^2$ for $V_h^2=v_h^2\Id$ is Lemma~\ref{lem:coupling}.
\end{proof}

\noindent Proposition~\ref{prop:general} is the rigorous analog of the bound of~\cite{Hartman:2017hhp} for the full diffusivity matrix (row~1 of Table~\ref{tab:bounds}). It contains three bounds, which play different roles below.
\begin{itemize}
\item \emph{The bounds with $\tau_\star$}, \eqref{D0_bound_general} and \eqref{D0_bound_relational}, limit the norm of $\mathcal D$. Their speed-only forms, $\norm{\mathcal D}\leq\nu^2\tau_\star$ and \eqref{D0_bound_relational}, are contained in $\norm{\mathcal D}\leq(\nu^2-\min_jv_j^2)\,\tau_\star$, with $v_j$ the hydrodynamic speeds, which follows from $\norm{\mathcal D}\leq\norm{\Phi}^2\tau_\star$ because \eqref{eq:coupling_matrix} gives $\norm{\Phi}^2\leq\nu^2-\min_jv_j^2$. They become the bound \eqref{eq:1d_tau} on $|D|$ for a single mode, and the bound with $2\tau_\star$ on $\Gamma_s$ in \eqref{eq:sound_general} for sound. The Goldstone model saturates them, with $\norm{\mathcal D}=\norm{\Phi}^2\tau_\star=\nu^2\tau_\star$ for all values of its parameters (Section~\ref{sec:goldstones}).
\item \emph{The matrix bound} \eqref{eq:trace_bound_general} limits $\Re\mathcal D$. With the second entry of its minimum, its upper bound involves only intrinsic data, namely the front speed, the hydrodynamic speeds and the zero-momentum spectrum, although $\Re\mathcal D$ itself can vary between realizations, and this bound is the counterpart of the bounds with $\tau_\star$ in these terms. Its expectation values give the bound on $\Re D_v$ for each mode in \eqref{eq:mode_bounds}, which for $n_h=1$ is the trace bound \eqref{eq:trace_bound} of a diffusive or drifting mode. In the Goldstone model, where $\Re\mathcal D=\nu^2\norm{\Re(H_{nh}^{-1})}\,\Id$, its first inequality is saturated, and so is the second for $\varpi=0$, where $\Re\mathcal D=\nu^2\tau_\star\,\Id$.
\item \emph{The bound on the trace}, \eqref{eq:trace_of_D}, limits $\tr\Re\mathcal D$, which by Proposition~\ref{prop:mode} is the sum of the real parts of the diffusivities of all hydrodynamic modes. For sound this sum is $\Gamma_s$, and \eqref{eq:trace_of_D} gives the trace bound of Proposition~\ref{prop:sound}. For $V_h^2=v_h^2\Id$, and with $\norm{\Phi}^2$ replaced by $\nu^2-v_h^2$, it allows the whole sum only what \eqref{eq:trace_bound_general}, with the second entry of its minimum, allows each single mode, whereas the trace of that bound is larger by a factor of $n_h$. The Goldstone model saturates it as well, for all values of its parameters.
\end{itemize}
The rest of this subsection turns these bounds on $\mathcal D$ into bounds on the hydrodynamic modes. Corollary~\ref{cor:trivial} treats the modes that propagate at the front speed, Proposition~\ref{prop:mode} gives the bounds for every mode, and Propositions~\ref{prop:1d} and~\ref{prop:sound} specialize them to a single mode and to a pair of sound modes, where reality and parity make the coefficients real. The models that saturate each bound are named after the corresponding statement and worked out in Section~\ref{sec:examples}.

\begin{corollary}[Trivial transport at the front speed]\label{cor:trivial}
Let $\mathbf u\in\Nh$ be an eigenvector of $V_h$ with eigenvalue $\lambda$, $|\lambda|=\nu$. Then $\Phi\mathbf u=0$, and
\begin{equation}
\omega=\lambda k\qquad\text{for all }k\in\mathbb{C}
\end{equation}
is an exact mode, with no dissipative corrections. Every hydrodynamic mode with speed $\lambda$ is of this form. If $V_h^2=\nu^2\Id$, then $\Phi=0$, the hydrodynamic sector decouples, and all hydrodynamic modes are of this form. In particular, since $\nu\leq1$, every hydrodynamic mode with speed $\pm1$ is exactly linear, consistently with~\cite{Gavassino:2023myj,Heller:2023jtd}.
\end{corollary}
\begin{proof}
\proofitem{Step 1: the exact modes.} Let $E_\lambda\subseteq\Nh$ be the $\lambda$-eigenspace of $V_h$. Since $V_h$ is Hermitian, $\lambda$ is real, and $\norm{V_h\mathbf u}^2=\lambda^2\norm{\mathbf u}^2=\nu^2\norm{\mathbf u}^2$ for $\mathbf u\in E_\lambda$. By Lemma~\ref{lem:coupling},
\begin{equation}
\norm{\Phi\mathbf u}^2\leq\nu^2\norm{\mathbf u}^2-\norm{V_h\mathbf u}^2=0 :
\end{equation}
hydrodynamic directions that already propagate at the front speed leave no room for a coupling to the nonhydrodynamic sector. Hence $\Phi$ annihilates $E_\lambda$, and by \eqref{eq:master}
\begin{equation}
\mathcal L(\omega,k)\begin{pmatrix}\mathbf u\\0\end{pmatrix}=\begin{pmatrix}(-i\omega+i\lambda k)\,\mathbf u\\ ik\Phi\mathbf u\end{pmatrix}=(-i\omega+i\lambda k)\begin{pmatrix}\mathbf u\\0\end{pmatrix},
\end{equation}
which vanishes at $\omega=\lambda k$ for every $k\in\mathbb C$, with an eigenvector independent of $k$.

\proofitem{Step 2: the splitting.} By Step~1, the subspace $W\equiv E_\lambda\oplus0$ is invariant under $V$, and it is contained in $\Nh$. By Lemma~\ref{lem:reducing}, in an orthonormal basis adapted to
\begin{equation}
\mathbb C^n=W\oplus W_\perp,\qquad W_\perp=\mathcal N_h'\oplus\Nnh,\qquad \mathcal N_h'\equiv E_\lambda^\perp\cap\Nh ,
\end{equation}
one has $V=\lambda\Id\oplus V_{W_\perp}$, $H=0\oplus H_{W_\perp}$ and
\begin{equation}
\mathcal L(\omega,k)=(-i\omega+i\lambda k)\Id\oplus\mathcal L_{W_\perp}(\omega,k),\qquad P(\omega,k)=c\,(-i\omega+i\lambda k)^{\dim E_\lambda}\det\mathcal L_{W_\perp}(\omega,k) ,
\end{equation}
where $\mathcal L_{W_\perp}=-i\omega\Id+ikV_{W_\perp}+H_{W_\perp}$, and the restriction $(V_{W_\perp},H_{W_\perp})$ of $(V,H)$ to $W_\perp$ is an admissible realization with $\ker H_{W_\perp}=\mathcal N_h'$.

\proofitem{Step 3: the remaining factor.} The hydrodynamic subspace of $(V_{W_\perp},H_{W_\perp})$ is $\mathcal N_h'$, and its nonhydrodynamic subspace is $\Nnh$. In the decomposition $W_\perp=\mathcal N_h'\oplus\Nnh$, $\mathcal L_{W_\perp}$ therefore has the form \eqref{eq:master}, with $V_h$ and $\Phi$ replaced by their restrictions to $\mathcal N_h'$, which is invariant under $V_h$, and with the same $V_{nh}$ and $H_{nh}$. The restriction of $V_h$ to $\mathcal N_h'$ has no eigenvalue $\lambda$, because all eigenvectors of $V_h$ with eigenvalue $\lambda$ lie in $E_\lambda$. By the argument following \eqref{eq:modes}, the speed of every hydrodynamic mode of $\mathcal L_{W_\perp}$ is an eigenvalue of this restriction, and is therefore different from $\lambda$.

\proofitem{Step 4: conclusions.} The $n_h=\dim E_\lambda+\dim\mathcal N_h'$ hydrodynamic modes of $P$ are the $\dim E_\lambda$ roots $\omega=\lambda k$ of the first factor and the hydrodynamic modes of $\mathcal L_{W_\perp}$. By Step~3, all those with speed $\lambda$ are the exact modes of Step~1. If $V_h^2=\nu^2\Id$, Lemma~\ref{lem:coupling} with $v_h=\nu$ gives $\norm{\Phi}^2\leq0$, so $\Phi=0$ and $\mathcal L=(-i\omega\Id+ikV_h)\oplus L_{nh}$: the hydrodynamic sector decouples. Every eigenvalue of $V_h$ then squares to $\nu^2$, so $\Nh=E_\nu\oplus E_{-\nu}$ (or $\Nh=E_0$ if $\nu=0$), and every hydrodynamic mode has speed $\pm\nu$ and is exactly linear by the first part. Finally, a speed $\pm1$ is an eigenvalue of $V_h$, and $\norm{V_h}\leq\nu\leq1$, so $\nu=1$ and the first part applies.
\end{proof}

\begin{proposition}[Hydrodynamic modes]\label{prop:mode}
Let $v$ be an eigenvalue of $V_h$, and let $\Pi_v$ be the orthogonal projector onto its eigenspace.
\begin{enumerate}
\item[(i)] If $v$ is simple, with unit eigenvector $\mathbf u$, the hydrodynamic mode with speed $v$ is analytic at $k=0$,
\begin{equation}\label{eq:mode_expansion}
\omega(k)=vk-iD_vk^2+O(k^3),\qquad D_v=\mathbf u^\dagger\mathcal D\,\mathbf u .
\end{equation}
\item[(ii)] In general, the hydrodynamic modes with speed $v$ are $\omega(k)=vk-iD_vk^2+o(k^2)$, where $D_v$ runs over the eigenvalues of the compression $\Pi_v\mathcal D\,\Pi_v$ of $\mathcal D$ to the eigenspace, counted with multiplicity.
\item[(iii)] In both cases, each of these coefficients $D_v$ obeys
\begin{equation}\label{eq:mode_bounds}
\begin{gathered}
\Re D_v\geq0,\qquad |D_v|\leq(\nu^2-v^2)\,\tau_\star,\\
\Re D_v\leq(\nu^2-v^2)\,\norm{\Re(H_{nh}^{-1})}\leq(\nu^2-v^2)\,\min\Bigg\{\tau_\star,\ \sum_n\frac{\gamma_n}{|\Omega_n|^2}\Bigg\} .
\end{gathered}
\end{equation}
\end{enumerate}
\end{proposition}
\begin{proof}
\proofitem{(i) and (ii).} The modes are the eigenvalues of $T(k)=-iH+kV$ (Section~\ref{sec:poles}), a linear perturbation of $T(0)=-iH$. By Lemma~\ref{lem:kernel}, $0$ is a semisimple eigenvalue of $T(0)$, of multiplicity $n_h$. Its eigenprojection is the orthogonal projector $\Pi_h$ onto $\Nh$, and its reduced resolvent, i.e., the inverse of $T(0)$ on $\Nnh$ extended by zero to $\Nh$, is $S=0\oplus(-iH_{nh})^{-1}$. The hydrodynamic modes are the eigenvalues of $T(k)$ that tend to $0$ as $k\to0$, and their expansion follows from the reduction process of Kato's analytic perturbation theory~\cite[\S II-2.3]{Kato:1995}. Its first-order operator is $\Pi_hV\Pi_h$, which acts on $\Nh$ as $V_h$, and the compression to $\Nh$ of its second-order operator is
\begin{equation}
-\Pi_hVSV\Pi_h=-\Phi^\dagger\big(-iH_{nh}\big)^{-1}\Phi=-i\,\mathcal D .
\end{equation}
Since $V_h$ is Hermitian, each of its eigenvalues $v$ is semisimple, with eigenprojection $\Pi_v$. By~\cite[Theorem~II-2.3 and Eq.~(II-2.41)]{Kato:1995}, the hydrodynamic modes with speed $v$ are then
\begin{equation}
\omega(k)=vk+\lambda^{(2)}k^2+o(k^2) ,
\end{equation}
where $\lambda^{(2)}$ runs over the eigenvalues of $-i\,\Pi_v\mathcal D\,\Pi_v$ on the eigenspace of $v$, counted with multiplicity, i.e., $\lambda^{(2)}=-iD_v$. This is (ii). If $v$ is simple, there is a single such mode. It coincides with the weighted mean of its group, which is analytic at $k=0$ by the same theorem, and $D_v=\mathbf u^\dagger\mathcal D\,\mathbf u$. This is (i).

\proofitem{(iii)} Let $D_v$ be one of these coefficients, i.e., an eigenvalue of $\Pi_v\mathcal D\,\Pi_v$ on the eigenspace of $v$, and let $\mathbf x$ be a unit eigenvector in this eigenspace, $\Pi_v\mathcal D\,\mathbf x=D_v\mathbf x$; in (i), $\mathbf x=\mathbf u$. Since $\Pi_v\mathbf x=\mathbf x$ and $\mathcal D=\Phi^\dagger H_{nh}^{-1}\Phi$,
\begin{equation}
D_v=\mathbf x^\dagger\Pi_v\mathcal D\,\mathbf x=\mathbf x^\dagger\mathcal D\,\mathbf x=(\Phi\mathbf x)^\dagger H_{nh}^{-1}(\Phi\mathbf x),\qquad \norm{\Phi\mathbf x}^2\leq\nu^2-v^2 ,
\end{equation}
where the inequality is Lemma~\ref{lem:coupling} with $\norm{V_h\mathbf x}=|v|$ and $\norm{\mathbf x}=1$. Hence
\begin{equation}
\Re D_v=\mathbf x^\dagger(\Re\mathcal D)\,\mathbf x\geq0,\qquad |D_v|\leq\norm{H_{nh}^{-1}}\,\norm{\Phi\mathbf x}^2\leq(\nu^2-v^2)\,\tau_\star ,
\end{equation}
the first by Corollary~\ref{cor:posreal}, and the second by the Cauchy--Schwarz inequality and the definition of the operator norm. Finally, taking the expectation value of \eqref{eq:trace_bound_general} in $\mathbf x$, and using $\mathbf x^\dagger(\nu^2\Id-V_h^2)\,\mathbf x=\nu^2-v^2$, gives the second line of \eqref{eq:mode_bounds}.
\end{proof}

\subsubsection{A one-dimensional hydrodynamic sector}

\begin{proposition}\label{prop:1d}
Let $n_h=1$, so that $V_h=v_h$ is a real number in $[-\nu,\nu]$. Then the hydrodynamic mode is analytic at $k=0$,
\begin{equation}
\omega(k)=v_hk-iDk^2+O(k^3),\qquad D=\mathcal D=\Phi^\dagger H_{nh}^{-1}\Phi,
\end{equation}
and
\begin{align}
&\Re D\geq0,\qquad |D|\leq(\nu^2-v_h^2)\,\tau_\star, \label{eq:1d_tau}\\
&\Re D\leq(\nu^2-v_h^2)\,\norm{\Re(H_{nh}^{-1})}\leq(\nu^2-v_h^2)\,\min\Bigg\{\tau_\star,\ \sum_n\frac{\gamma_n}{|\Omega_n|^2}\Bigg\}. \label{eq:trace_bound}
\end{align}
If the linearized equations of motion are real, then $D$ is real, and these bounds become
\begin{equation}
0\leq D\leq(\nu^2-v_h^2)\,\min\Bigg\{\tau_\star,\ \sum_n\frac{\gamma_n}{|\Omega_n|^2}\Bigg\}.
\end{equation}
\end{proposition}
\begin{proof}
\proofitem{The expansion and the bounds.} For $n_h=1$, $V_h=v_h$ is a simple eigenvalue, with eigenvector $\mathbf u=1$. Proposition~\ref{prop:mode} then gives the expansion, with $D=D_{v_h}=\mathcal D$, and the bounds \eqref{eq:1d_tau} and \eqref{eq:trace_bound}.

\proofitem{Real equations of motion.} The linearized equations of motion are real if their coefficients are real. Since $\partial_t$ and $\partial_x$ act on plane waves $e^{-i\omega t+ikx}$ as $-i\omega$ and $ik$, this means that
\begin{equation}
P(\omega,k)=c\,Q(-i\omega,ik) ,
\end{equation}
with $c\neq0$ a constant and $Q$ a polynomial with real coefficients. Because $-i(-\bar\omega)$ and $i(-\bar k)$ are the complex conjugates of $-i\omega$ and $ik$, it follows that
\begin{equation}\label{eq:reality}
\overline{P(-\bar\omega,-\bar k)}=\bar c\,Q(-i\omega,ik)=\frac{\bar c}{c}\,P(\omega,k) .
\end{equation}
The spectral curve is therefore invariant under the reflection $(\omega,k)\mapsto(-\bar\omega,-\bar k)$, which maps a plane wave to its complex conjugate: the complex conjugate of a solution is again a solution.

\proofitem{The diffusivity is real.} At real $k$, the reflection maps the hydrodynamic mode to the point $(-\overline{\omega(k)},-k)$ of the spectral curve, which tends to the origin as $k\to0$. Since the hydrodynamic mode is the only root of $P(\cdot,-k)$ that vanishes as $k\to0$, this gives
\begin{equation}
\omega(-k)=-\overline{\omega(k)} .
\end{equation}
The terms of order $k^2$ of the two sides are $-iDk^2$ and $-i\bar Dk^2$, so $D$ is real. With $D=\Re D=|D|$, the bounds \eqref{eq:1d_tau} and \eqref{eq:trace_bound} combine into the stated one.
\end{proof}
\noindent Maxwell--Cattaneo theory saturates both bounds in \eqref{eq:trace_bound} (Section~\ref{sec:MC}), and the linearized Jin--Xin system saturates \eqref{eq:1d_tau} with $v_h\neq0$ (Section~\ref{sec:JinXin}).

\subsubsection{A pair of sound modes}

Consider now a two-dimensional hydrodynamic sector, in which $V_h$ has orthonormal eigenvectors $\mathbf u_\pm$,
\begin{equation}
V_h\mathbf u_\pm=\pm c_s\,\mathbf u_\pm,\qquad 0<c_s\leq\nu .
\end{equation}

\begin{proposition}\label{prop:sound}
\begin{enumerate}
\item[(a)] The two hydrodynamic modes are analytic at $k=0$, with
\begin{equation}\label{eq:sound_expansion}
\omega_\pm=\pm c_sk+\alpha_\pm k^2+O(k^3),\qquad \alpha_\pm=-i\,\mathbf u_\pm^\dagger\mathcal D\mathbf u_\pm .
\end{equation}
\item[(b)] Suppose that the linearized equations of motion are real (see the proof of Proposition~\ref{prop:1d}) and parity invariant, $P(\omega,-k)=P(\omega,k)$. Then $\alpha_+=\alpha_-$ is purely imaginary, and with $\alpha_\pm=-\tfrac{i}{2}\Gamma_s$,
\begin{equation}\label{eq:sound_general}
\Gamma_s=2\mathbf u_\pm^\dagger\mathcal D\mathbf u_\pm=\tr\mathcal D,\qquad 0\leq\Gamma_s\leq(\nu^2-c_s^2)\,\min\Bigg\{2\tau_\star,\ \sum_n\frac{\gamma_n}{|\Omega_n|^2}\Bigg\} .
\end{equation}
\item[(c)] Suppose, in addition, that some unit vector $\mathbf e_1\in\Nh$ obeys
\begin{equation}\label{eq:sound_structure}
\Phi\mathbf e_1=0 .
\end{equation}
Then
\begin{equation}\label{eq:sound_special}
0\leq\Gamma_s\leq(\nu^2-c_s^2)\,\min\Bigg\{\tau_\star,\ \sum_n\frac{\gamma_n}{|\Omega_n|^2}\Bigg\} .
\end{equation}
\end{enumerate}
\end{proposition}
\begin{proof}
\proofitem{(a)} This is Proposition~\ref{prop:mode}(i) for the simple eigenvalues $\pm c_s$ of $V_h$, with $\alpha_\pm=-iD_{\pm c_s}$.

\proofitem{(b) Parity exchanges the two modes.} The two hydrodynamic modes are distinguished by their speeds, $\pm c_s$, which differ since $c_s>0$. Parity invariance, $P(\omega,-k)=P(\omega,k)$, states that $\omega$ is a root of $P(\cdot,k)$ if and only if it is a root of $P(\cdot,-k)$: the mirror image, $x\to-x$, of a plane wave $e^{-i\omega t+ikx}$ is the plane wave with the same frequency and momentum $-k$. Hence $\omega_+(-k)$ is a root of $P(\cdot,k)$ that vanishes as $k\to0$, i.e., a hydrodynamic mode at momentum $k$. Since $\omega_+(-k)=-c_sk+O(k^2)$, its speed is $-c_s$, so it is $\omega_-(k)$. Parity thus exchanges the two sound modes, just as the mirror image of a wave moving to the right moves to the left.

\proofitem{Reality.} At real $k$, the reflection of the spectral curve in \eqref{eq:reality} maps the point $(\omega_+(k),k)$ to $(-\overline{\omega_+(k)},-k)$, and $-\overline{\omega_+(k)}=c_s(-k)+O(k^2)$ is the hydrodynamic mode with speed $+c_s$ at momentum $-k$. Together with the previous step, for real $k$,
\begin{equation}
\omega_-(k)=\omega_+(-k),\qquad \omega_+(-k)=-\overline{\omega_+(k)} .
\end{equation}
Comparing the terms of order $k^2$, the first relation gives $\alpha_-=\alpha_+$, and the second gives $\alpha_+=-\overline{\alpha_+}$, i.e., $\alpha_+$ is purely imaginary.

\proofitem{The attenuation.} With $\alpha_\pm=-\tfrac i2\Gamma_s$, where $\Gamma_s$ is real, \eqref{eq:sound_expansion} gives
\begin{equation}
\mathbf u_+^\dagger\mathcal D\mathbf u_+=\mathbf u_-^\dagger\mathcal D\mathbf u_-=\frac{\Gamma_s}{2},
\end{equation}
and summing over the orthonormal basis $\mathbf u_\pm$ of $\Nh$ gives $\Gamma_s=\tr\mathcal D$.

\proofitem{The bounds.} By Corollary~\ref{cor:posreal},
\begin{equation}
\Gamma_s=2\Re\left(\mathbf u_\pm^\dagger\mathcal D\mathbf u_\pm\right)\geq0 .
\end{equation}
Since $V_h^2=c_s^2\Id$, Proposition~\ref{prop:general} gives
\begin{equation}
\frac{\Gamma_s}{2}=|\mathbf u_\pm^\dagger\mathcal D\mathbf u_\pm|\leq\norm{\mathcal D}\leq(\nu^2-c_s^2)\,\tau_\star .
\end{equation}
For the trace bound, $\Gamma_s=\tr\mathcal D$ is real, so that $\Gamma_s=\tr\Re\mathcal D$, and \eqref{eq:trace_of_D} gives
\begin{equation}
\Gamma_s\leq\norm{\Phi}^2\sum_n\frac{\gamma_n}{|\Omega_n|^2}\leq(\nu^2-c_s^2)\sum_n\frac{\gamma_n}{|\Omega_n|^2} .
\end{equation}

\proofitem{(c)} Let $\mathbf e_2\in\Nh$ be a unit vector orthogonal to $\mathbf e_1$. Since $\mathcal D=\Phi^\dagger H_{nh}^{-1}\Phi$, the condition $\Phi\mathbf e_1=0$ implies
\begin{equation}
\mathcal D\mathbf e_1=0,\qquad \mathbf e_1^\dagger\mathcal D=0 .
\end{equation}
In the basis $\mathbf e_1$, $\mathbf e_2$ of $\Nh$, the trace of $\mathcal D$ therefore reduces to the single matrix element $\mathbf e_2^\dagger\mathcal D\mathbf e_2$, which is real by (b). We bound it with Lemma~\ref{lem:coupling}, using $\norm{V_h\mathbf e_2}=c_s$, which follows from $V_h^2=c_s^2\Id$,
\begin{equation}
\Gamma_s=\tr\mathcal D=(\Phi\mathbf e_2)^\dagger H_{nh}^{-1}(\Phi\mathbf e_2)\leq\tau_\star\norm{\Phi\mathbf e_2}^2\leq\tau_\star\left(\nu^2-\norm{V_h\mathbf e_2}^2\right)=(\nu^2-c_s^2)\,\tau_\star .
\end{equation}
The trace bound is that of (b).
\end{proof}

\noindent The condition in (c) has a transparent meaning. With $\psi_1=\mathbf e_1^\dagger\psi_h$, the component of the hydrodynamic equations along $\mathbf e_1$ reads
\begin{equation}
-i\omega\,\psi_1+ik\,(V_h\mathbf e_1)^\dagger\psi_h=0,
\end{equation}
a conservation law whose flux is purely hydrodynamic. This is the case in the realizations of MIS and BDNK sound below; in MIS theory the density is the energy density.

Both bounds in \eqref{eq:sound_general} are saturated by a pair of Jin--Xin systems (Section~\ref{sec:sound_sharp}), for which $\sum_n\gamma_n/|\Omega_n|^2=2\tau_\star$, and both bounds in \eqref{eq:sound_special} by conformal MIS theory (Section~\ref{sec:MIS}). The factor of two between the two bounds with $\tau_\star$ is therefore genuine. Gavassino observed it for MIS theory~\cite{Gavassino:2026seq}; Proposition~\ref{prop:sound}(c) traces it to a conserved density with purely hydrodynamic flux. The trace bound has no such factor, and it is the same in (b) and (c), because it bounds $\Gamma_s=\tr\mathcal D$, the sum over the two sound modes, at once, whereas the bound with $\tau_\star$ estimates each of the two terms $\mathbf u_\pm^\dagger\mathcal D\mathbf u_\pm$ by $\norm{\mathcal D}$. Section~\ref{sec:realization_bounds} compares the two kinds of bounds.

\begin{corollary}[Spectral-gap form]\label{cor:gap}
Let $n_\gamma$ be the number of nonhydrodynamic frequencies with $\gamma_n>0$, counted with algebraic multiplicity, and, if $n_\gamma>0$, let $\gamma_{\min}$ be the smallest positive $\gamma_n$.
\begin{enumerate}
\item[(i)] In the setting of Proposition~\ref{prop:1d}, if $n_\gamma>0$, then
\begin{equation}
\Re D\leq n_\gamma\,\frac{\nu^2-v_h^2}{\gamma_{\min}} .
\end{equation}
\item[(ii)] In the setting of Proposition~\ref{prop:sound}(b), if $n_\gamma>0$, then
\begin{equation}
\Gamma_s\leq n_\gamma\,\frac{\nu^2-c_s^2}{\gamma_{\min}} .
\end{equation}
\end{enumerate}
If $n_\gamma=0$, then $\Re D=0$ in (i) and $\Gamma_s=0$ in (ii).
\end{corollary}
\begin{proof}
For every $n$ with $\gamma_n>0$, $|\Omega_n|\geq\gamma_n\geq\gamma_{\min}$, and the terms with $\gamma_n=0$ do not contribute to the sum, so that
\begin{equation}
\frac{\gamma_n}{|\Omega_n|^2}\leq\frac{1}{\gamma_n}\leq\frac{1}{\gamma_{\min}},\qquad \sum_n\frac{\gamma_n}{|\Omega_n|^2}\leq\frac{n_\gamma}{\gamma_{\min}} .
\end{equation}
Inserting this in the trace bounds \eqref{eq:trace_bound} and \eqref{eq:sound_general} gives (i) and (ii). If $n_\gamma=0$, the sums in the trace bounds vanish, so that $\Re D\leq0$ and $\Gamma_s\leq0$, while $\Re D\geq0$ and $\Gamma_s\geq0$ by \eqref{eq:1d_tau} and \eqref{eq:sound_general}.
\end{proof}
\noindent This form shows that $\Re D$ and the sound attenuation $\Gamma_s$ are controlled by the zero-momentum gap: it needs only $\gamma_{\min}$ and the number $n_\gamma$ of damped frequencies.

\subsection{Convergence radius bounds}
\label{sec:R}

We now show that the hydrodynamic modes are confined to a frequency disk of radius $1/(2\tau_\star)$ for all momenta in a disk of radius $R_\star$, and draw the consequences for the convergence radius of a single hydrodynamic mode (Proposition~\ref{prop:R}) and of a pair of sound modes (Proposition~\ref{prop:R_sound}). Corollary~\ref{cor:R_intrinsic} then states both sets of bounds in terms of $P$ alone.

Like the expansion of Proposition~\ref{prop:mode}, these results are instances of Kato's analytic perturbation theory~\cite[Chapter~II]{Kato:1995}. Since $-i\omega\Id+ikV+H=-i\left[\omega\Id-T(k)\right]$ with
\begin{equation}\label{eq:Tk}
T(k)=-iH+kV,
\end{equation}
the modes at momentum $k$ are the eigenvalues of $T(k)$, a linear perturbation of $T(0)=-iH$. By Lemma~\ref{lem:kernel}, the hydrodynamic modes start from the eigenvalue $0$ of $T(0)$, of multiplicity $n_h$. As long as a circle around $\omega=0$ separates $n_h$ eigenvalues of $T(k)$ from the others, the symmetric functions of these eigenvalues are analytic in $k$, and for $n_h=1$ the eigenvalue itself is analytic, with Cauchy estimates on its Taylor coefficients~\cite[\S\S II-1.4 and II-3.1]{Kato:1995}. The only input specific to our setting is the following bound on the resolvent of $H$, which shows that the circle of radius $\omega_\star=1/(2\tau_\star)$ does so for $|k|<R_\star$.

\begin{lemma}\label{lem:resolvent}
Let
\begin{equation}
\omega_\star=\frac{1}{2\tau_\star},\qquad R_\star=\frac{1}{2\nu\tau_\star},
\end{equation}
with $R_\star=\infty$ if $\nu=0$. For every complex $\omega$ and every vector $\mathbf x$,
\begin{equation}\label{eq:sigma_min_block}
\norm{(-i\omega\Id+H)\,\mathbf x}\geq\min\big\{|\omega|,\ \tau_\star^{-1}-|\omega|\big\}\,\norm{\mathbf x} .
\end{equation}
Consequently, every zero $\omega$ of $P(\cdot,k)$ obeys
\begin{equation}\label{eq:gap}
\min\big\{|\omega|,\ \tau_\star^{-1}-|\omega|\big\}\leq\nu|k| ,
\end{equation}
so that, for $|k|<R_\star$, either $|\omega|\leq\nu|k|<\omega_\star$ or $|\omega|\geq\tau_\star^{-1}-\nu|k|>\omega_\star$.
\end{lemma}
\begin{proof}
In the basis of Lemma~\ref{lem:kernel}, $\mathbf x=(\mathbf u,\mathbf w)$ and $(-i\omega\Id+H)\,\mathbf x=\big(-i\omega\,\mathbf u,(H_{nh}-i\omega\Id)\,\mathbf w\big)$. By Lemma~\ref{lem:tau_star}(i), $\norm{H_{nh}\mathbf w}\geq\norm{\mathbf w}/\tau_\star$, so that $\norm{(H_{nh}-i\omega\Id)\,\mathbf w}\geq(\tau_\star^{-1}-|\omega|)\norm{\mathbf w}$. For $|\omega|\leq1/\tau_\star$, therefore,
\begin{equation}
\norm{(-i\omega\Id+H)\,\mathbf x}^2\geq|\omega|^2\norm{\mathbf u}^2+\big(\tau_\star^{-1}-|\omega|\big)^2\norm{\mathbf w}^2 ,
\end{equation}
which gives \eqref{eq:sigma_min_block}, and for $|\omega|>1/\tau_\star$ the right-hand side of \eqref{eq:sigma_min_block} is not positive. If $P(\omega,k)=0$, a null vector $\mathbf x\neq0$ of $\mathcal L(\omega,k)$ obeys
\begin{equation}\label{eq:mode_null}
(-i\omega\Id+H)\,\mathbf x=-ik\,V\mathbf x ,
\end{equation}
and the norm of the right-hand side is at most $\nu|k|\norm{\mathbf x}$, which gives \eqref{eq:gap}. For $|k|<R_\star$ we have $\nu|k|<\omega_\star$, and the two entries of the minimum give the two alternatives.
\end{proof}

\noindent The frequencies that \eqref{eq:gap} allows form a disk around the origin and the exterior of a larger disk. The two regions are disjoint precisely for $|k|<R_\star$, and the circle $|\omega|=\omega_\star$ then lies between them.

\begin{proposition}\label{prop:R}
Let $(V,H)$ be an admissible realization with a nontrivial nonhydrodynamic sector and $\nu>0$.\footnote{If $\nu=0$, then $V=0$, $P$ does not depend on $k$, and the hydrodynamic modes vanish identically.} For every $k$ with $|k|<R_\star$:
\begin{enumerate}
\item[(i)] $P(\cdot,k)$ has no zeros on the circle $|\omega|=\omega_\star$, and exactly $n_h$ zeros, counted with multiplicity, inside it. These are the continuations of the hydrodynamic modes, and each of them obeys
\begin{equation}\label{eq:mode_cone}
|\omega|\leq\nu|k| .
\end{equation}
\item[(ii)] The power sums $s_j$, $j\geq1$, and the elementary symmetric functions $e_j$, $1\leq j\leq n_h$, of these zeros, labeled $\omega_1(k),\dots,\omega_{n_h}(k)$,
\begin{equation}
s_j(k)=\sum_{l=1}^{n_h}\omega_l(k)^j ,\qquad e_j(k)=\sum_{1\leq l_1<\dots<l_j\leq n_h}\omega_{l_1}(k)\cdots\omega_{l_j}(k) ,
\end{equation}
are analytic in $|k|<R_\star$. The $e_j$ are, up to signs, the coefficients of the polynomial $\prod_{l=1}^{n_h}[\omega-\omega_l(k)]$.
\item[(iii)] If $n_h=1$, the hydrodynamic mode $\omega(k)$ is analytic in $|k|<R_\star$. Consequently, its small-momentum expansion
\begin{equation}
\omega(k)=\sum_{j\geq1}\omega^{(j)}k^j
\end{equation}
has convergence radius
\begin{equation}\label{R_bound}
R \geq R_\star=\frac{1}{2\nu\tau_\star} ,
\end{equation}
and its coefficients obey
\begin{equation}\label{eq:cauchy}
|\omega^{(j)}|\leq\omega_\star R_\star^{-j}=2^{j-1}\nu^j\tau_\star^{j-1}.
\end{equation}
\end{enumerate}
\end{proposition}

\begin{proof}
Throughout, $\mathcal C$ is the circle $|\omega|=\omega_\star$, and $|k|<R_\star$.

\proofitem{(i) The zeros of $P(\cdot,k)$.} On $\mathcal C$ both entries of the minimum in \eqref{eq:gap} are equal to $\omega_\star$, which is larger than $\nu|k|$, so $P(\cdot,k)$ has no zeros on $\mathcal C$. Inside $\mathcal C$ the minimum is $|\omega|$, so the zeros there obey \eqref{eq:mode_cone}.

\proofitem{The number of zeros inside.} By the argument principle, the number of zeros of $P(\cdot,k)$ inside $\mathcal C$, counted with multiplicity, is
\begin{equation}
N_0(k)=\frac{1}{2\pi i}\oint_{\mathcal C}\d\omega\,\frac{\partial_\omega P(\omega,k)}{P(\omega,k)} .
\end{equation}
It is an integer that depends continuously on $k$, and is therefore constant on the connected disk $|k|<R_\star$. At $k=0$, Lemma~\ref{lem:kernel} gives
\begin{equation}
P(\omega,0)=c(-i\omega)^{n_h}\det(-i\omega\Id+H_{nh}),
\end{equation}
and the nonhydrodynamic zeros $\Omega_n$ lie outside $\mathcal C$ by Lemma~\ref{lem:tau_star}(ii):
\begin{equation}
|\Omega_n|\geq\frac{1}{\tau_\star}=2\omega_\star .
\end{equation}
Hence $N_0=n_h$. Since the zeros depend continuously on $k$, the $n_h$ zeros inside $\mathcal C$ are the continuations of the hydrodynamic modes.

\proofitem{(ii)} By the residue theorem, the power sums of the zeros inside $\mathcal C$ are
\begin{equation}
s_j(k)=\frac{1}{2\pi i}\oint_{\mathcal C}\d\omega\,\omega^j\,\frac{\partial_\omega P(\omega,k)}{P(\omega,k)} .
\end{equation}
For each $\omega\in\mathcal C$ the integrand is analytic in $k$, and it is jointly continuous in $(\omega,k)$, so $s_j$ is analytic in $|k|<R_\star$. Newton's identities express the elementary symmetric functions as polynomials in the power sums, so they are analytic as well.

\proofitem{(iii)} For $n_h=1$, the single zero inside $\mathcal C$ is $\omega(k)=s_1(k)$. It is therefore analytic in $|k|<R_\star$, where $|\omega(k)|<\omega_\star$ by (i), and its Taylor series around $k=0$ converges in this disk, which gives \eqref{R_bound}. By the Cauchy estimates on a circle $|k|=r<R_\star$,
\begin{equation}
|\omega^{(j)}|\leq\frac{1}{r^j}\max_{|k|=r}|\omega(k)|\leq\frac{\omega_\star}{r^j} ,
\end{equation}
and letting $r\to R_\star$ gives \eqref{eq:cauchy}, where $\omega_\star R_\star^{-j}=(2\tau_\star)^{-1}(2\nu\tau_\star)^j$.
\end{proof}

\noindent The proof above is an elementary version of Kato's arguments for $T(k)$ and the circle $|\omega|=\omega_\star$, included for completeness. The proposition applies to a drifting mode as well as to a diffusive one, and it does not require $H_{nh}$ to be normal. A bound of the form $R\geq R_\star$ was obtained by Gavassino for shear waves in relativistic kinetic theory~\cite[Theorem~1]{Gavassino:2024conv} and, for purely relaxational spectra, for the mode of a single conserved charge~\cite[Eq.~(23)]{Gavassino:2026boosts} and, along imaginary momenta, in~\cite[Eq.~(16)]{Gavassino:2026seq}. Maxwell--Cattaneo theory saturates $R\geq R_\star$, and there \eqref{eq:cauchy} is accurate up to a binomial factor at every even order (Section~\ref{sec:MC}).

For a pair of sound modes, Proposition~\ref{prop:R}(iii) does not apply: the two modes lie in the same frequency disk, and they can collide at a momentum below $R_\star$, where each of them can have a branch point. Their first collision, however, cannot be closer to the origin than $\min\{1,2c_s/\nu\}\,R_\star$.

\begin{proposition}[Convergence radius of sound modes]\label{prop:R_sound}
Let $(V,H)$ be as in Proposition~\ref{prop:R}, with a two-dimensional hydrodynamic sector as in Proposition~\ref{prop:sound}, $V_h\mathbf u_\pm=\pm c_s\mathbf u_\pm$ with $0<c_s\leq\nu$. Then the two sound modes do not collide for $0<|k|<\min\{1,2c_s/\nu\}\,R_\star$, and each of them is analytic in this disk. Consequently, the convergence radii $R_\pm$ of their small-momentum expansions, $\omega_\pm(k)=\sum_{j\geq1}\omega_\pm^{(j)}k^j$, obey
\begin{equation}\label{eq:R_sound}
R_\pm\geq\min\Big\{1,\frac{2c_s}{\nu}\Big\}\,R_\star=\min\Big\{\frac{1}{2\nu\tau_\star},\ \frac{c_s}{\nu^2\tau_\star}\Big\} ,
\end{equation}
and their coefficients obey
\begin{equation}\label{eq:cauchy_sound}
|\omega_\pm^{(j)}|\leq2^{j-1}\nu^j\tau_\star^{j-1}\,\max\Big\{1,\frac{\nu}{2c_s}\Big\}^{j-1} .
\end{equation}
\end{proposition}
\begin{proof}
Throughout, $r\equiv\min\{1,2c_s/\nu\}\,R_\star$. For $k\neq0$, we call $z\equiv\omega/k$ the phase velocity of a mode $\omega$.

\proofitem{The equation for the two modes.} By Proposition~\ref{prop:R}(i), for $|k|<R_\star$ the polynomial $P(\cdot,k)$ has exactly two zeros in the disk $|\omega|<\omega_\star$, counted with multiplicity, and they are the continuations of the two hydrodynamic modes. We call them $\omega_1(k)$ and $\omega_2(k)$, in any order. By Proposition~\ref{prop:R}(ii), their power sums
\begin{equation}
s_1(k)=\omega_1(k)+\omega_2(k),\qquad s_2(k)=\omega_1(k)^2+\omega_2(k)^2
\end{equation}
are analytic in $|k|<R_\star$, although $\omega_1$ and $\omega_2$ themselves need not be. Since $\omega_1\omega_2=\frac12(s_1^2-s_2)$, the two modes are the roots of the quadratic equation
\begin{equation}\label{eq:sound_quadratic}
\omega^2-s_1(k)\,\omega+\tfrac12\big[s_1(k)^2-s_2(k)\big]=0 ,
\end{equation}
whose coefficients are analytic in $|k|<R_\star$. By \eqref{eq:mode_cone}, the phase velocities of the two modes obey $|z|\leq\nu$ for $0<|k|<R_\star$.

\proofitem{A mode with an imaginary phase velocity.} Let $0<|k|<R_\star$, and suppose that one of the two modes, $\omega$, has $z=iy$ with $y$ real, so that $|y|\leq\nu$. Let $\mathbf x\neq0$ be a null vector of $\mathcal L(\omega,k)$, and let $\mathbf x=(\mathbf u,\mathbf w)$ be its splitting into hydrodynamic and nonhydrodynamic components. Dividing $\mathcal L(\omega,k)\,\mathbf x=0$ by $ik$ gives
\begin{equation}\label{eq:sound_null}
(V-iy\Id)\,\mathbf x=-\frac{1}{ik}\begin{pmatrix}0\\ H_{nh}\mathbf w\end{pmatrix} ,
\end{equation}
and the hydrodynamic component of this equation is
\begin{equation}\label{eq:sound_null_h}
(V_h-iy\Id)\,\mathbf u=-\Phi^\dagger\mathbf w .
\end{equation}

\proofitem{The hydrodynamic component.} Since $V_h$ is Hermitian with $V_h^2=c_s^2\Id$,
\begin{equation}
\norm{(V_h-iy\Id)\,\mathbf u}^2=\mathbf u^\dagger\big(V_h^2+y^2\Id\big)\,\mathbf u=(c_s^2+y^2)\,\norm{\mathbf u}^2 ,
\end{equation}
and $\norm{\Phi^\dagger}^2=\norm{\Phi}^2\leq\nu^2-c_s^2$ by Lemma~\ref{lem:coupling}. Equation \eqref{eq:sound_null_h} therefore gives
\begin{equation}
(c_s^2+y^2)\,\norm{\mathbf u}^2\leq(\nu^2-c_s^2)\,\norm{\mathbf w}^2 .
\end{equation}
Hence $\mathbf w\neq0$, since otherwise $\mathbf x$ would vanish, and
\begin{equation}\label{eq:sound_x_w}
\norm{\mathbf x}^2=\norm{\mathbf u}^2+\norm{\mathbf w}^2\leq\frac{\nu^2+y^2}{c_s^2+y^2}\,\norm{\mathbf w}^2 .
\end{equation}

\proofitem{The full equation.} Since $V$ is Hermitian with $\norm{V}=\nu$,
\begin{equation}
\norm{(V-iy\Id)\,\mathbf x}^2=\mathbf x^\dagger\big(V^2+y^2\Id\big)\,\mathbf x\leq(\nu^2+y^2)\,\norm{\mathbf x}^2 ,
\end{equation}
and $\norm{H_{nh}\mathbf w}\geq\sigma_{\min}(H_{nh})\,\norm{\mathbf w}=\norm{\mathbf w}/\tau_\star$ by Lemma~\ref{lem:tau_star}(i). Taking the norm of \eqref{eq:sound_null} and using \eqref{eq:sound_x_w},
\begin{equation}
\frac{\norm{\mathbf w}}{|k|\,\tau_\star}\leq\sqrt{\nu^2+y^2}\,\norm{\mathbf x}\leq\frac{\nu^2+y^2}{\sqrt{c_s^2+y^2}}\,\norm{\mathbf w} .
\end{equation}
Dividing by $\norm{\mathbf w}$,
\begin{equation}\label{eq:sound_f}
|k|\,\tau_\star\geq f(y^2),\qquad f(t)\equiv\frac{\sqrt{c_s^2+t}}{\nu^2+t} .
\end{equation}

\proofitem{The minimum of $f$.} For $0\leq t\leq\nu^2$, the derivative $f'(t)$ has the sign of $\nu^2-2c_s^2-t$, which decreases with $t$. Thus $f$ either decreases throughout this interval, or first increases and then decreases. In both cases its minimum is attained at an end of the interval, and
\begin{equation}
f(t)\geq\min\big\{f(0),f(\nu^2)\big\}=\min\bigg\{\frac{c_s}{\nu^2},\,\frac{\sqrt{c_s^2+\nu^2}}{2\nu^2}\bigg\} .
\end{equation}
The second entry is larger than $1/(2\nu)=R_\star\tau_\star$, and \eqref{eq:sound_f} holds for $|k|<R_\star$. A mode with an imaginary phase velocity therefore has $|k|\geq\min\{1,2c_s/\nu\}\,R_\star=r$.

\proofitem{The two modes are analytic.} For small $k\neq0$, \eqref{eq:sound_expansion} gives the phase velocities of the two modes,
\begin{equation}
\frac{\omega_\pm(k)}{k}=\pm c_s+O(k) ,
\end{equation}
one in each of the open half-planes $\Re z>0$ and $\Re z<0$. The coefficients of \eqref{eq:sound_quadratic} are continuous in $k$, so its two roots depend continuously on $k$ as an unordered pair. For $0<|k|<r$ neither phase velocity is on the imaginary axis, and this set is connected, so there is exactly one phase velocity in each half-plane throughout it. Hence the two roots of \eqref{eq:sound_quadratic} are distinct for $0<|k|<r$. A simple root of a polynomial with analytic coefficients is an analytic function of $k$, by the implicit function theorem, so the root with $\Re(\omega/k)>0$ is analytic in $0<|k|<r$. For small $k$ it is the mode $\omega_+(k)$ of \eqref{eq:sound_expansion}, which is analytic at $k=0$ by Proposition~\ref{prop:sound}(a), so that $\omega_+(k)$ is analytic in the whole disk $|k|<r$. The same holds for $\omega_-(k)$, the root with $\Re(\omega/k)<0$, which gives \eqref{eq:R_sound}.

\proofitem{The coefficients.} By the Cauchy estimates on a circle $|k|=\rho<r$ and \eqref{eq:mode_cone},
\begin{equation}
|\omega_\pm^{(j)}|\leq\frac{1}{\rho^j}\max_{|k|=\rho}|\omega_\pm(k)|\leq\nu\,\rho^{1-j} ,
\end{equation}
and letting $\rho\to r$ gives \eqref{eq:cauchy_sound}, where $\nu\,r^{1-j}=\nu\,(2\nu\tau_\star)^{j-1}\max\{1,\nu/2c_s\}^{j-1}$.
\end{proof}

\noindent Proposition~\ref{prop:R_sound} assumes neither real equations of motion nor parity invariance, but it does assume that the two sound modes are the only hydrodynamic modes. With further hydrodynamic modes in the same channel, a sound mode can collide with one of them at an arbitrarily small momentum, and \eqref{eq:R_sound} does not hold.\footnote{For example, let $H_0=\mathrm{diag}(0,0,1)$ and $V_0=c\,\Id+B$, where $B$ is the real symmetric matrix with $B_{11}=-\delta$, $B_{22}=\delta$, $B_{13}=B_{23}=b$ and all other entries on and above the diagonal equal to zero, and take the direct sum of $(V_0,H_0)$ with its parity image $(-V_0,H_0)$. The hydrodynamic speeds are $\pm(c-\delta)$ and $\pm(c+\delta)$. The two hydrodynamic modes of each block collide at $k=\pm k_c$ with $k_c=\delta/b^2+O(\delta^3)$, which is arbitrarily small. For $c=1/2$, $b=1/4$ and $\delta=10^{-3}$, this is $|k|\simeq0.016$, whereas $R_\star\simeq0.59$ and $2(c-\delta)/\nu>1$.} For $c_s\geq\nu/2$, the bounds \eqref{eq:R_sound} and \eqref{eq:cauchy_sound} are those of a single mode, \eqref{R_bound} and \eqref{eq:cauchy}.

The bound \eqref{eq:R_sound} is saturated for every value of $c_s/\nu<1$. For $c_s\geq\nu/2$ it reads $R_\pm\geq R_\star$, and the two modes of the pair of Jin--Xin systems of Section~\ref{sec:sound_sharp} have $R_\pm=R_\star$ for every $c_s<\nu$ (Proposition~\ref{prop:rigidity}(ii)). For $c_s<\nu/2$, take the matrix $V$ of that pair, with the hydrodynamic components first, and a relaxation matrix that rotates the two nonhydrodynamic fields into each other,
\begin{equation}\label{eq:R_sound_example}
V=\begin{pmatrix}C&\phi\,\Id_2\\ \phi\,\Id_2&-C\end{pmatrix},\qquad C=\mathrm{diag}(c_s,-c_s),\qquad H=0\oplus\gamma\begin{pmatrix}0&1\\ -1&0\end{pmatrix},
\end{equation}
with $\phi=\sqrt{\nu^2-c_s^2}$ and $\gamma>0$. This realization is admissible for $\nu\leq1$, with $V^2=\nu^2\Id_4$, $\Re H=0$, nonhydrodynamic frequencies $\pm\gamma$ and $\tau_\star=1/\gamma$, and its spectral curve is
\begin{equation}\label{eq:R_sound_example_P}
P=(\omega^2-\nu^2k^2)^2-\gamma^2\omega^2+\gamma^2c_s^2k^2 .
\end{equation}
At $k_c=\pm i\gamma c_s/\nu^2$, $\omega=0$ is a double root of $P(\cdot,k_c)$, with $\partial_\omega^2P=-2\gamma^2(1-2c_s^2/\nu^2)\neq0$ and $\partial_kP=-2\gamma^2c_s^2k_c\neq0$ there, so the two roots that meet at this point have a square-root branch point. Since $|k_c|=(2c_s/\nu)R_\star<R_\star$, they are the two sound modes, and $R_\pm=(2c_s/\nu)R_\star$. In this example the nonhydrodynamic frequencies are undamped. Adding $\varepsilon\,\Id_2$ to $H_{nh}$ damps them, and by continuity the ratio of $R_\pm$ to the bound tends to one as $\varepsilon\to0$.

A collision of the two sound modes can therefore limit the convergence of the dispersion relations $\omega_\pm(k)$,\footnote{By \eqref{eq:sound_quadratic}, $\omega_\pm=\frac12\big[s_1\pm\Delta^{1/2}\big]$, where $\Delta\equiv(\omega_+-\omega_-)^2=2s_2-s_1^2$ is analytic for $|k|<R_\star$. Each sound mode is therefore analytic for $|k|<\min\{R_\star,|k_c|\}$, where $k_c$ is the zero of $\Delta(k)/k^2$ of smallest modulus in $|k|<R_\star$, with $|k_c|=\infty$ if there is none, i.e., the first collision of the two sound modes at nonzero momentum in that disk, and the proposition states that $|k_c|\geq\min\{1,2c_s/\nu\}\,R_\star$. If the order of this zero is odd, it is a branch point of $\omega_\pm$; if it is even, the two modes cross and remain analytic, as they do when they belong to two decoupled systems.} but not that of the gradient expansion formulated off-shell, at the level of the constitutive relations, as in the work of Gavassino~\cite{Gavassino:2026diamond}. Here the off-shell statement is Corollary~\ref{cor:diamond}: the gradient expansion of the memory matrix converges throughout the causal diamond \eqref{eq:diamond}.

The radii $R_\star$ and $\min\{1,2c_s/\nu\}\,R_\star$ of Propositions~\ref{prop:R} and~\ref{prop:R_sound} refer to a realization, whereas the hydrodynamic modes do not. Optimizing over the admissible realizations of $P$ and using Proposition~\ref{prop:tauOmega} removes this reference, and gives bounds that are explicit in the front speed, the speed of sound and the zero-momentum spectrum.

\begin{corollary}[Intrinsic bounds on the convergence radii]\label{cor:R_intrinsic}
Let $P$ be covariantly stable, with $\nu>0$, and let $\omega(k)=\sum_{j\geq1}\omega^{(j)}k^j$ be a hydrodynamic mode of one of the following two kinds, with convergence radius $R$:
\begin{enumerate}
\item[(a)] the single hydrodynamic mode of $P$, when $n_h=1<\deg P$, in which case we set $\varkappa\equiv1$;
\item[(b)] either of two sound modes, when $n_h=2<\deg P$ and the hydrodynamic modes have speeds $\pm c_s$ with $c_s>0$, in which case we set $\varkappa\equiv\min\{1,2c_s/\nu\}$.
\end{enumerate}
Then $\omega(k)$ is analytic and obeys $|\omega(k)|\leq\nu|k|$ for $|k|<\varkappa/(2\nu\check\tau_\star)$, its convergence radius obeys
\begin{equation}\label{eq:R_intrinsic}
R\geq\frac{\varkappa}{2\nu\check\tau_\star}\geq\frac{\varkappa}{2\nu\hat\tau_\star}\geq\varkappa\,R_\Omega,\qquad R_\Omega\equiv\frac{1}{2\nu\tau_\Omega} ,
\end{equation}
with $\tau_\Omega$ as in \eqref{eq:tauOmega}, and its coefficients obey
\begin{equation}\label{eq:cauchy_intrinsic}
|\omega^{(j)}|\leq\nu\,\bigg(\frac{2\nu\check\tau_\star}{\varkappa}\bigg)^{j-1}\leq\nu\,\bigg(\frac{2\nu\tau_\Omega}{\varkappa}\bigg)^{j-1} .
\end{equation}
\end{corollary}
\begin{proof}
By Proposition~\ref{prop:tauP}, $P$ has an admissible realization with $\tau_\star=\check\tau_\star$, and therefore with $R_\star=1/(2\nu\check\tau_\star)$. Its nonhydrodynamic sector is nontrivial, because $n_h<\deg P$.

\proofitem{(a)} Proposition~\ref{prop:R}(i) and (iii) give the analyticity of the mode and the bound on $|\omega(k)|$ for $|k|<R_\star$, together with $R\geq R_\star$ and \eqref{eq:cauchy}.

\proofitem{(b)} The speed of every hydrodynamic mode is an eigenvalue of $V_h$ (Section~\ref{sec:memory}). The eigenvalues of the $2\times2$ matrix $V_h$ are therefore $\pm c_s$, with $c_s\leq\norm{V_h}\leq\nu$, so the realization is as in Proposition~\ref{prop:R_sound}. That proposition and \eqref{eq:mode_cone} give the analyticity of each mode and the bound on $|\omega(k)|$ for $|k|<\varkappa R_\star$, together with $R\geq\varkappa R_\star$ and \eqref{eq:cauchy_sound}, in which $\max\{1,\nu/2c_s\}=1/\varkappa$.

\proofitem{Conclusion.} The front speed, the hydrodynamic modes, their convergence radii and their coefficients are determined by $P$, and not by the realization. In both cases this gives the first statement and the first inequalities in \eqref{eq:R_intrinsic} and \eqref{eq:cauchy_intrinsic}. The remaining inequalities follow from $\check\tau_\star\leq\hat\tau_\star\leq\tau_\Omega$ (Proposition~\ref{prop:tauOmega}).
\end{proof}

\noindent The lower bound $\varkappa R_\Omega$ involves only the front speed, which the principal part of $P$ fixes, the speed of sound, and the nonhydrodynamic frequencies at zero momentum, so no realization needs to be constructed to evaluate it. With a single nonhydrodynamic mode, $\tau_\Omega=1/|\Omega_1|$ and $R_\Omega=|\Omega_1|/(2\nu)$. With several, $R_\Omega$ is no larger than $\min_n|\Omega_n|/(2\nu)$, the bound for a normal $H_{nh}$, by the factor $\tau_\Omega\min_n|\Omega_n|$, which lies between $1$ and $1+\Delta_\Omega\min_n|\Omega_n|$ and is the price of allowing for a non-normal relaxation operator. By Proposition~\ref{prop:tauOmega}(i), there is no such price when at most one nonhydrodynamic frequency is damped.

At second order, the bounds on the coefficients are weaker than those of Section~\ref{sec:diffusivity}. For $j=2$, \eqref{eq:cauchy} gives $|D|\leq2\nu^2\tau_\star$, and \eqref{eq:cauchy_sound} gives $|\alpha_\pm|\leq2\nu^2\tau_\star/\varkappa$ for each sound mode, i.e., $\Gamma_s\leq4\nu^2\tau_\star/\varkappa$ under the assumptions of Proposition~\ref{prop:sound}(b), where the two modes share the attenuation $\Gamma_s$. Both are at least a factor of two weaker than Propositions~\ref{prop:1d} and~\ref{prop:sound}. Their virtue is that they control all orders.

\begin{remark}[Hydrohedron]
The hydrohedron bounds of~\cite{Heller:2022ejw,Heller:2023jtd} constrain the transport coefficients of a mode in units of the convergence radius $R$ of its gradient expansion, a scale that is a priori unknown. They follow from analyticity of $\omega(k)$ and the causality inequality \eqref{eq:causality} in a disk $|k|<r$, and therefore hold for any $r\leq R$, each under the assumptions on the Taylor coefficients of the mode made in its derivation: imaginary even coefficients and no odd ones for the diffusion hierarchy, real odd and imaginary even coefficients for the sound hierarchy~\cite{Heller:2023jtd}. Corollary~\ref{cor:R_intrinsic} provides such a disk. A single hydrodynamic mode, and each mode of a pair of sound modes, is analytic for $|k|<\varkappa/(2\nu\check\tau_\star)$ and, being a root of a covariantly stable polynomial, obeys \eqref{eq:causality} there. The full hydrohedron hierarchy thus applies with $R$ replaced by $\varkappa R_\star$, for any admissible realization, or by $\varkappa R_\Omega$. In the second form it constrains the transport coefficients, at all orders, through the front speed, the speed of sound and the zero-momentum spectrum of the nonhydrodynamic modes alone. Since the modes also obey $\Im\omega\leq\nu\lvert\Im k\rvert$ by Corollary~\ref{cor:principal}(iv), the hydrohedron bounds generalize trivially to a front speed $\nu<1$, with $\nu$ in place of the speed of light~\cite[Eq.~(21)]{Heller:2023jtd}. For example, with $R\geq R_\star$, the bound on $D$ becomes, for a diffusive mode and real equations of motion, $D\leq\frac{32}{3\pi}\nu^2\tau_\star$, as in~\cite[Eq.~(24)]{Gavassino:2026seq}, a factor $32/(3\pi)$ above Proposition~\ref{prop:1d}. The value of the hydrohedron in this context therefore lies in the higher-order coefficients.
\end{remark}

\subsection{Saturation of the bounds}
\label{sec:saturation}

For speeds strictly below the front speed, the upper bounds on the diffusivity of a mode and on the sound attenuation that contain $\tau_\star$ are saturated only in one way, and a mode that saturates the bound on its own diffusivity has convergence radius exactly $R_\star$. The trace bounds are saturated in a different way, in which nothing need decouple (Proposition~\ref{prop:trace_saturation} and Appendix~\ref{sec:trace_examples}).

\begin{proposition}[Saturation of the bounds with $\tau_\star$]\label{prop:rigidity}
Let $(V,H)$ be an admissible realization.
\begin{enumerate}
\item[(i)] Let $\mathbf u\in\Nh$ be a unit eigenvector of $V_h$, with eigenvalue $v$, $|v|<\nu$, that saturates the bound with $\tau_\star$,
\begin{equation}\label{eq:saturation}
|\mathbf u^\dagger\mathcal D\,\mathbf u|=(\nu^2-v^2)\,\tau_\star .
\end{equation}
Then, in a suitable orthonormal basis, $(V,H)=(V_{\rm JX}\oplus V',H_{\rm JX}\oplus H')$, with
\begin{equation}\label{eq:JX_block}
V_{\rm JX}=\begin{pmatrix}v&\phi\\ \phi&-v\end{pmatrix},\qquad H_{\rm JX}=\begin{pmatrix}0&0\\0&i\Omega_1\end{pmatrix},\qquad \phi=\sqrt{\nu^2-v^2},\qquad |\Omega_1|=\frac{1}{\tau_\star} ,
\end{equation}
and $(V',H')$ an admissible realization with front speed at most $\nu$ and, if its nonhydrodynamic sector is nontrivial, time scale at most $\tau_\star$. The spectral curve factorizes accordingly,
\begin{equation}
P=c\,P_{\rm JX}\,\det\mathcal L',\qquad P_{\rm JX}(\omega,k)=(-i\omega+ikv)(-i\omega-ikv+i\Omega_1)+\phi^2k^2 .
\end{equation}
\item[(ii)] In (i), the hydrodynamic mode with eigenvector $\mathbf u$ is the root of $P_{\rm JX}$ that vanishes at $k=0$. Together with the other root of $P_{\rm JX}$, its gapped partner, it is decoupled from all the other modes, and the small-momentum expansion of the hydrodynamic mode has convergence radius exactly $R_\star=1/(2\nu\tau_\star)$, which is set by its collisions with this partner. If $\mathbf u^\dagger\mathcal D\mathbf u$ is real and positive, as for the real equations of motion of Propositions~\ref{prop:1d} and~\ref{prop:sound}(b), then $i\Omega_1=1/\tau_\star$, and the first block is the Jin--Xin system of Section~\ref{sec:JinXin} with $a=\nu^2$, $v_h=v$ and $\tau=\tau_\star$, i.e., Maxwell--Cattaneo theory for $v=0$.
\item[(iii)] In the setting of Proposition~\ref{prop:sound}(b) with $c_s<\nu$, suppose that $\Gamma_s/2=(\nu^2-c_s^2)\,\tau_\star$. Then $(V,H)$ is the direct sum of two blocks \eqref{eq:JX_block}, with $v=\pm c_s$ and $i\Omega_1=1/\tau_\star$, and of an admissible realization without hydrodynamic modes. The two blocks form the model of Section~\ref{sec:sound_sharp}.
\item[(iv)] In the setting of Proposition~\ref{prop:sound}(c) with $c_s<\nu$, suppose that $\Gamma_s=(\nu^2-c_s^2)\,\tau_\star$. Then, in a suitable orthonormal basis, $(V,H)=(V_{\rm s}\oplus V',H_{\rm s}\oplus H')$, with $(V',H')$ as in (i) and
\begin{equation}\label{eq:MIS_block}
V_{\rm s}=\begin{pmatrix}0&c_s&0\\ c_s&0&\phi_s\\ 0&\phi_s&0\end{pmatrix},\qquad H_{\rm s}=\mathrm{diag}\big(0,0,\tau_\star^{-1}\big),\qquad \phi_s=\sqrt{\nu^2-c_s^2} .
\end{equation}
The first block is the realization of MIS sound in Section~\ref{sec:MIS}, with $\tau_\pi=\tau_\star$, $\phi=\phi_s$ and a general $c_s$.
\end{enumerate}
Conversely, every realization of one of these forms saturates the corresponding bound.
\end{proposition}
\begin{proof}
Throughout, $A\equiv H_{nh}^{-1}$, so that $\mathcal D=\Phi^\dagger A\,\Phi$ and $\norm{A}=\tau_\star$.

\proofitem{(i) Three inequalities.} The bound that \eqref{eq:saturation} saturates is a chain of three inequalities,
\begin{equation}\label{eq:saturation_chain}
|\mathbf u^\dagger\mathcal D\,\mathbf u|=|(\Phi\mathbf u)^\dagger A\,(\Phi\mathbf u)|\leq\norm{\Phi\mathbf u}\,\norm{A\Phi\mathbf u}\leq\tau_\star\norm{\Phi\mathbf u}^2\leq(\nu^2-v^2)\,\tau_\star .
\end{equation}
The first is the Cauchy--Schwarz inequality, the second is the definition of the norm $\norm{A}=\tau_\star$, and the third is Lemma~\ref{lem:coupling} for $\psi_h=\mathbf u$, with $V_h\mathbf u=v\mathbf u$. By \eqref{eq:saturation} the two ends of the chain coincide, so each of the three inequalities is an equality. The third one determines how $V$ acts, and the first two how $H$ acts.

\proofitem{The action of $V$.} The third equality reads $\norm{\Phi\mathbf u}=\phi$, with $\phi\equiv\sqrt{\nu^2-v^2}>0$ as in \eqref{eq:JX_block}. By the identity in \eqref{Phi_bound},
\begin{equation}
\norm{V\begin{pmatrix}\mathbf u\\0\end{pmatrix}}^2=\norm{V_h\mathbf u}^2+\norm{\Phi\mathbf u}^2=v^2+\phi^2=\nu^2 ,
\end{equation}
so $V$ attains its norm on the unit vector $(\mathbf u,0)$. The matrix $\nu^2\Id-V^2$ is positive semidefinite, and its expectation value in $(\mathbf u,0)$ is $\nu^2-\norm{V(\mathbf u,0)}^2=0$. A positive semidefinite matrix annihilates every vector in which its expectation value vanishes, so
\begin{equation}\label{eq:saturation_V2}
V^2\begin{pmatrix}\mathbf u\\0\end{pmatrix}=\nu^2\begin{pmatrix}\mathbf u\\0\end{pmatrix} .
\end{equation}
Let $\mathbf f\equiv\Phi\mathbf u/\phi$, which is a unit vector of $\Nnh$. By the block form of $V$,
\begin{equation}\label{eq:JX_action}
V\begin{pmatrix}\mathbf u\\0\end{pmatrix}=\begin{pmatrix}V_h\mathbf u\\ \Phi\mathbf u\end{pmatrix}=v\begin{pmatrix}\mathbf u\\0\end{pmatrix}+\phi\begin{pmatrix}0\\ \mathbf f\end{pmatrix} .
\end{equation}
We apply $V$ to this equation, and use \eqref{eq:saturation_V2} on its left-hand side and \eqref{eq:JX_action} itself in the first term of its right-hand side,
\begin{equation}
\nu^2\begin{pmatrix}\mathbf u\\0\end{pmatrix}=v^2\begin{pmatrix}\mathbf u\\0\end{pmatrix}+v\phi\begin{pmatrix}0\\ \mathbf f\end{pmatrix}+\phi\,V\begin{pmatrix}0\\ \mathbf f\end{pmatrix} .
\end{equation}
Since $\nu^2-v^2=\phi^2$, this gives
\begin{equation}\label{eq:JX_action_f}
V\begin{pmatrix}0\\ \mathbf f\end{pmatrix}=\phi\begin{pmatrix}\mathbf u\\0\end{pmatrix}-v\begin{pmatrix}0\\ \mathbf f\end{pmatrix} .
\end{equation}
Let $W$ be the two-dimensional subspace spanned by the orthonormal vectors $(\mathbf u,0)$ and $(0,\mathbf f)$. By \eqref{eq:JX_action} and \eqref{eq:JX_action_f} it is invariant under $V$, which acts on it as the matrix $V_{\rm JX}$ of \eqref{eq:JX_block}.

\proofitem{The action of $H$.} Equality in the Cauchy--Schwarz inequality requires the two vectors $\Phi\mathbf u$ and $A\Phi\mathbf u$ to be proportional, i.e.,
\begin{equation}
A\,\mathbf f=\mu\,\mathbf f
\end{equation}
for some complex number $\mu$. The second equality, $\norm{A\mathbf f}=\norm{A}$, then gives $|\mu|=\norm{A}=\tau_\star$. An eigenvector whose eigenvalue has the modulus of the norm is also an eigenvector of the adjoint. Indeed, $A/\mu$ has norm one, so $\Re(A/\mu)\preceq\Id$ and the matrix $\Id-A/\mu$ is accretive. It annihilates $\mathbf f$, and by Lemma~\ref{lem:kernel} so does its adjoint,
\begin{equation}
\Big(\Id-\frac{A}{\mu}\Big)\mathbf f=0\qquad\Longrightarrow\qquad\Big(\Id-\frac{A^\dagger}{\bar\mu}\Big)\mathbf f=0 .
\end{equation}
This is the argument of the proof of Lemma~\ref{lem:tau_star}(ii). Since $A=H_{nh}^{-1}$, the two equations mean
\begin{equation}
H_{nh}\,\mathbf f=\frac1\mu\,\mathbf f,\qquad H_{nh}^\dagger\,\mathbf f=\frac{1}{\bar\mu}\,\mathbf f .
\end{equation}
By Lemma~\ref{lem:kernel}, $H$ and $H^\dagger$ vanish on $\Nh$ and act as $H_{nh}$ and $H_{nh}^\dagger$ on $\Nnh$. Both therefore annihilate $(\mathbf u,0)$, and they multiply $(0,\mathbf f)$ by $1/\mu$ and $1/\bar\mu$, respectively. Hence $W$ is also invariant under $H$ and $H^\dagger$.

\proofitem{The direct sum.} Since $W$ is invariant under $V$, $H$ and $H^\dagger$, Lemma~\ref{lem:reducing} gives $(V,H)=(V_W\oplus V',H_W\oplus H')$, where $(V',H')\equiv(V_{W_\perp},H_{W_\perp})$ is an admissible realization with front speed at most $\nu$ and time scale at most $\tau_\star$, and $P=c\,\det\mathcal L_W\,\det\mathcal L'$, with $\mathcal L'\equiv\mathcal L_{W_\perp}$. In the basis $(\mathbf u,0)$, $(0,\mathbf f)$ of $W$, the equations above give
\begin{equation}
V_W=\begin{pmatrix}v&\phi\\ \phi&-v\end{pmatrix},\qquad H_W=\begin{pmatrix}0&0\\0&1/\mu\end{pmatrix} .
\end{equation}
This is \eqref{eq:JX_block} with $i\Omega_1\equiv1/\mu$, which is an eigenvalue of $H_{nh}$ with $|\Omega_1|=1/|\mu|=1/\tau_\star$. Finally,
\begin{equation}
\det\mathcal L_W=\det\begin{pmatrix}-i\omega+ikv&ik\phi\\ ik\phi&-i\omega-ikv+i\Omega_1\end{pmatrix}=P_{\rm JX}(\omega,k) .
\end{equation}

\proofitem{(ii)} The vector $(\mathbf u,0)$ spans the kernel of $H_W$, so the hydrodynamic mode with eigenvector $\mathbf u$ is the hydrodynamic mode of the block $(V_W,H_W)$, i.e., the root of $P_{\rm JX}$ that vanishes at $k=0$. All the other modes are roots of $P_{\rm JX}$ or of $\det\mathcal L'$, and the fields of the block do not couple to those of $(V',H')$. The block is the realization of the Jin--Xin system in Section~\ref{sec:JinXin}, with $v_h=v$, $a=v^2+\phi^2=\nu^2$ and $1/\tau$ replaced by $i\Omega_1$. Explicitly,
\begin{equation}
P_{\rm JX}(\omega,k)=-\omega^2+\Omega_1\omega+\nu^2k^2-v\,\Omega_1k ,
\end{equation}
and its root that vanishes at $k=0$ is
\begin{equation}
\omega(k)=\frac{\Omega_1}{2}\left[1-\sqrt{1-\frac{4vk}{\Omega_1}+\frac{4\nu^2k^2}{\Omega_1^2}}\,\right]=vk-i\,\frac{\phi^2}{i\Omega_1}\,k^2+O(k^3) .
\end{equation}
The radicand has two simple zeros,
\begin{equation}
k=\frac{\Omega_1\,(v\pm i\phi)}{2\nu^2},\qquad |k|=\frac{|\Omega_1|}{2\nu}=\frac{1}{2\nu\tau_\star}=R_\star ,
\end{equation}
which are branch points of $\omega(k)$, so the convergence radius of its small-momentum expansion is exactly $R_\star$. Finally,
\begin{equation}
\mathbf u^\dagger\mathcal D\,\mathbf u=(\Phi\mathbf u)^\dagger A\,(\Phi\mathbf u)=\phi^2\,\mathbf f^\dagger A\,\mathbf f=\phi^2\mu .
\end{equation}
If it is real and positive, then $\mu=|\mu|=\tau_\star$ and $i\Omega_1=1/\tau_\star$, and the block is the Jin--Xin realization itself, with $\tau=\tau_\star$.

\proofitem{(iii) Two sound modes.} In the setting of Proposition~\ref{prop:sound}(b), $\mathbf u_+^\dagger\mathcal D\mathbf u_+=\mathbf u_-^\dagger\mathcal D\mathbf u_-=\Gamma_s/2$. The hypothesis $\Gamma_s/2=(\nu^2-c_s^2)\,\tau_\star$ therefore says that both $\mathbf u_+$ and $\mathbf u_-$ obey \eqref{eq:saturation}, with $v=\pm c_s$ and the same $\phi=\sqrt{\nu^2-c_s^2}$. Since $\Gamma_s/2$ is real and positive, (ii) gives $\mu=\tau_\star$ for both. Let
\begin{equation}
W_\pm\equiv\mathrm{span}\left\{\begin{pmatrix}\mathbf u_\pm\\0\end{pmatrix},\ \begin{pmatrix}0\\ \mathbf f_\pm\end{pmatrix}\right\},\qquad \mathbf f_\pm\equiv\frac{\Phi\mathbf u_\pm}{\phi},
\end{equation}
be the two subspaces constructed in (i). Each of them is invariant under $V$, $H$ and $H^\dagger$, and it remains to show that they are orthogonal. The vector $(\mathbf u_-,0)$ is orthogonal to $(\mathbf u_+,0)$, because $\mathbf u_\pm$ are eigenvectors of the Hermitian matrix $V_h$ with different eigenvalues, and to $(0,\mathbf f_+)$, which lies in the other sector. Hence $(\mathbf u_-,0)\in (W_+)_\perp$. By Lemma~\ref{lem:reducing}, $(W_+)_\perp$ is invariant under $V$, so
\begin{equation}
\begin{pmatrix}0\\ \Phi\mathbf u_-\end{pmatrix}=(V+c_s\Id)\begin{pmatrix}\mathbf u_-\\0\end{pmatrix}\in (W_+)_\perp .
\end{equation}
Thus $(0,\mathbf f_-)$ also lies in $(W_+)_\perp$, and $W_-\perp W_+$. Lemma~\ref{lem:reducing}, applied to $W_+$ and then to $W_-\subseteq (W_+)_\perp$, gives
\begin{equation}
(V,H)=\big(V_{W_+}\oplus V_{W_-}\oplus V',\ H_{W_+}\oplus H_{W_-}\oplus H'\big) .
\end{equation}
The first two blocks are \eqref{eq:JX_block} with $v=\pm c_s$ and $i\Omega_1=1/\tau_\star$. They contain $\Nh$, which is spanned by $\mathbf u_\pm$, so $(V',H')$ has no hydrodynamic modes.

\proofitem{(iv) A density with purely hydrodynamic flux.} In the setting of Proposition~\ref{prop:sound}(c), let $\mathbf e_2\in\Nh$ be a unit vector orthogonal to $\mathbf e_1$. It need not be an eigenvector of $V_h$, but $\norm{V_h\mathbf e_2}=c_s$, because $V_h^2=c_s^2\Id$. The proof of that proposition gives
\begin{equation}\label{eq:saturation_chain_c}
\Gamma_s=(\Phi\mathbf e_2)^\dagger A\,(\Phi\mathbf e_2)\leq\norm{\Phi\mathbf e_2}\,\norm{A\Phi\mathbf e_2}\leq\tau_\star\norm{\Phi\mathbf e_2}^2\leq(\nu^2-c_s^2)\,\tau_\star ,
\end{equation}
where the last inequality is Lemma~\ref{lem:coupling} for $\psi_h=\mathbf e_2$. This is the chain \eqref{eq:saturation_chain} with $\mathbf e_2$ in place of $\mathbf u$ and $c_s^2=\norm{V_h\mathbf e_2}^2$ in place of $v^2$. If $\Gamma_s=(\nu^2-c_s^2)\,\tau_\star$, its three inequalities are equalities. The third one reads $\norm{\Phi\mathbf e_2}=\phi_s$, with $\phi_s\equiv\sqrt{\nu^2-c_s^2}>0$ as in \eqref{eq:MIS_block}, and the identity in \eqref{Phi_bound} gives
\begin{equation}
\norm{V\begin{pmatrix}\mathbf e_2\\0\end{pmatrix}}^2=\norm{V_h\mathbf e_2}^2+\norm{\Phi\mathbf e_2}^2=c_s^2+\phi_s^2=\nu^2 .
\end{equation}
The argument of (i) that leads from here to \eqref{eq:saturation_V2}, and the one that determines the action of $H$, use neither $v$ nor the eigenvalue equation $V_h\mathbf u=v\mathbf u$. With $\mathbf e_2$ in place of $\mathbf u$ and $\phi_s$ in place of $\phi$, they give
\begin{equation}\label{eq:saturation_c}
V^2\begin{pmatrix}\mathbf e_2\\0\end{pmatrix}=\nu^2\begin{pmatrix}\mathbf e_2\\0\end{pmatrix},\qquad H_{nh}\,\mathbf f=H_{nh}^\dagger\,\mathbf f=\frac{1}{\tau_\star}\,\mathbf f,\qquad \mathbf f\equiv\frac{\Phi\mathbf e_2}{\phi_s},
\end{equation}
where $\mu=\tau_\star$ because $\Gamma_s=\phi_s^2\,\mathbf f^\dagger A\,\mathbf f=\phi_s^2\mu$ is real and positive.

It remains to determine how $V_h$ acts on $\mathbf e_1$ and $\mathbf e_2$. Since $\Phi\mathbf e_1=0$, the matrix $\mathcal D=\Phi^\dagger A\,\Phi$ has a single nonvanishing element in the basis $(\mathbf e_1,\mathbf e_2)$,
\begin{equation}
\mathcal D=\phi_s^2\tau_\star\,\mathbf e_2\mathbf e_2^\dagger ,\qquad\text{so that}\qquad \mathbf u_\pm^\dagger\mathcal D\,\mathbf u_\pm=\phi_s^2\tau_\star\,|\mathbf e_2^\dagger\mathbf u_\pm|^2 .
\end{equation}
By Proposition~\ref{prop:sound}(b), $\mathbf u_+^\dagger\mathcal D\mathbf u_+=\mathbf u_-^\dagger\mathcal D\mathbf u_-$, and therefore $|\mathbf e_2^\dagger\mathbf u_+|=|\mathbf e_2^\dagger\mathbf u_-|$. With $V_h=c_s\big(\mathbf u_+\mathbf u_+^\dagger-\mathbf u_-\mathbf u_-^\dagger\big)$, this gives
\begin{equation}
\mathbf e_2^\dagger V_h\mathbf e_2=c_s\big(|\mathbf e_2^\dagger\mathbf u_+|^2-|\mathbf e_2^\dagger\mathbf u_-|^2\big)=0 .
\end{equation}
The vector $V_h\mathbf e_2$ is thus orthogonal to $\mathbf e_2$, and it has norm $c_s$. In the two-dimensional space $\Nh$ it is then $c_s\mathbf e_1$ up to a phase, which we absorb in $\mathbf e_1$, and $V_h^2=c_s^2\Id$ gives $V_h\mathbf e_1=V_h^2\mathbf e_2/c_s=c_s\mathbf e_2$. With $\Phi\mathbf e_1=0$ and $\Phi\mathbf e_2=\phi_s\,\mathbf f$, the block form of $V$ reads
\begin{equation}
V\begin{pmatrix}\mathbf e_1\\0\end{pmatrix}=c_s\begin{pmatrix}\mathbf e_2\\0\end{pmatrix},\qquad
V\begin{pmatrix}\mathbf e_2\\0\end{pmatrix}=c_s\begin{pmatrix}\mathbf e_1\\0\end{pmatrix}+\phi_s\begin{pmatrix}0\\ \mathbf f\end{pmatrix} .
\end{equation}
Applying $V$ to the second equation and using the first one and \eqref{eq:saturation_c},
\begin{equation}
\nu^2\begin{pmatrix}\mathbf e_2\\0\end{pmatrix}=c_s^2\begin{pmatrix}\mathbf e_2\\0\end{pmatrix}+\phi_s\,V\begin{pmatrix}0\\ \mathbf f\end{pmatrix},\qquad\text{i.e.,}\qquad V\begin{pmatrix}0\\ \mathbf f\end{pmatrix}=\phi_s\begin{pmatrix}\mathbf e_2\\0\end{pmatrix} .
\end{equation}
The three orthonormal vectors $(\mathbf e_1,0)$, $(\mathbf e_2,0)$ and $(0,\mathbf f)$ therefore span a subspace that is invariant under $V$. It is also invariant under $H$ and $H^\dagger$, which annihilate the first two vectors and multiply the third by $1/\tau_\star$. Lemma~\ref{lem:reducing} gives the direct sum, and in this basis the restriction of $(V,H)$ is \eqref{eq:MIS_block}.

\proofitem{The converse.} In a direct sum, $\mathcal D$ is the direct sum of the matrices $\mathcal D$ of the blocks, so the quantities in question can be computed in the blocks alone. The block \eqref{eq:JX_block} has front speed $\sqrt{v^2+\phi^2}=\nu$, time scale $1/|\Omega_1|=\tau_\star$, $\Phi=\phi$ and $H_{nh}=i\Omega_1$, hence
\begin{equation}
|\mathbf u^\dagger\mathcal D\,\mathbf u|=\frac{\phi^2}{|\Omega_1|}=(\nu^2-v^2)\,\tau_\star .
\end{equation}
For two such blocks with $v=\pm c_s$ and $i\Omega_1=1/\tau_\star$, $\mathbf u_\pm^\dagger\mathcal D\mathbf u_\pm=\phi^2\tau_\star$, so $\Gamma_s/2=(\nu^2-c_s^2)\,\tau_\star$. The block \eqref{eq:MIS_block} has front speed $\sqrt{c_s^2+\phi_s^2}=\nu$, time scale $\tau_\star$ and $\mathcal D=\mathrm{diag}(0,\phi_s^2\tau_\star)$, so $\Gamma_s=(\nu^2-c_s^2)\,\tau_\star$. A remainder $(V',H')$ with front speed at most $\nu$ and time scale at most $\tau_\star$ changes neither $\nu$ nor $\tau_\star$, nor these matrix elements, so the bounds remain saturated.
\end{proof}

\noindent Parts (i) and (ii) have a version with $\check\tau_\star$: if $|v_h|<\nu$ and $|D|=(\nu^2-v_h^2)\,\check\tau_\star$, then $P$ has the factor $P_{\rm JX}$ with $|\Omega_1|=1/\check\tau_\star=\min_n|\Omega_n|$, by (i) applied to a realization that attains $\check\tau_\star$, and the mode has convergence radius $1/(2\nu\check\tau_\star)$. In (iv), unlike in (ii), saturation does not fix the convergence radius at $R_\star$: in conformal MIS theory with $\nu=1$, for instance, the roots of the spectral curve first collide, away from $k=0$, at $|k|=3^{-1/4}/\tau_\pi\simeq1.52\,R_\star$, so that the sound modes are analytic beyond $R_\star$. Saturation also constrains the relaxation operator. By (i), $\tau_\star=1/|\Omega_1|$ for one of the nonhydrodynamic frequencies, so that \eqref{eq:tau_lower} is an equality, and $H_{nh}=i\Omega_1\oplus H_{nh}'$ in an orthonormal basis: the nonhydrodynamic field of the saturating block is orthogonal to the rest of the nonhydrodynamic sector, and it relaxes on its own. A non-normal $H_{nh}$ is thus compatible with saturation only outside the saturating block, and with two nonhydrodynamic modes not at all (Lemma~\ref{lem:tau_star}(ii)).

The trace bounds are sharp as well, but they are saturated in a different way. We characterize it in the three settings of Section~\ref{sec:diffusivity}: a single hydrodynamic mode (Proposition~\ref{prop:1d}), a pair of sound modes (Proposition~\ref{prop:sound}(b)), and sound with a conserved density whose flux is purely hydrodynamic (Proposition~\ref{prop:sound}(c)).

\begin{proposition}[Saturation of the trace bounds]\label{prop:trace_saturation}
Let $(V,H)$ be an admissible realization.
\begin{enumerate}
\item[(i)] \emph{A single mode.} Let $n_h=1$ and $\Re D>0$. The trace bound in \eqref{eq:trace_bound} is saturated,
\begin{equation}\label{eq:trace_saturation}
\Re D=(\nu^2-v_h^2)\sum_n\frac{\gamma_n}{|\Omega_n|^2} ,
\end{equation}
if and only if
\begin{equation}\label{eq:trace_criterion_one}
\norm{\Phi}^2=\nu^2-v_h^2,\qquad \Re(H_{nh}^{-1})=\mathbf w\mathbf w^\dagger ,
\end{equation}
with $\mathbf w$ proportional to $\Phi$. In that case, $H_{nh}^{-1}$ is unitarily equivalent to the matrix $T_\Omega$ of \eqref{eq:T_Omega}, and $\tau_\star=\hat\tau_\star$.
\item[(ii)] \emph{Sound.} In the setting of Proposition~\ref{prop:sound}(b), let $\Gamma_s>0$. The trace bound in \eqref{eq:sound_general} is saturated,
\begin{equation}\label{eq:trace_saturation_sound}
\Gamma_s=(\nu^2-c_s^2)\sum_n\frac{\gamma_n}{|\Omega_n|^2} ,
\end{equation}
if and only if
\begin{equation}\label{eq:trace_criterion}
\Phi\Phi^\dagger\,\Re(H_{nh}^{-1})=(\nu^2-c_s^2)\,\Re(H_{nh}^{-1}) ,
\end{equation}
i.e., if and only if every vector in the range of $\Re(H_{nh}^{-1})$ is an eigenvector of $\Phi\Phi^\dagger$ with eigenvalue $\nu^2-c_s^2$. The rank of $\Re(H_{nh}^{-1})$ is then one or two.
\item[(iii)] \emph{Sound with a purely hydrodynamic flux.} In the setting of Proposition~\ref{prop:sound}(c), let $\Gamma_s>0$, and let $\mathbf e_2\in\Nh$ be a unit vector orthogonal to $\mathbf e_1$. Then \eqref{eq:trace_saturation_sound} holds if and only if
\begin{equation}\label{eq:trace_criterion_flux}
\norm{\Phi\mathbf e_2}^2=\nu^2-c_s^2,\qquad \Re(H_{nh}^{-1})=\mathbf w\mathbf w^\dagger ,
\end{equation}
with $\mathbf w$ proportional to $\Phi\mathbf e_2$. In that case, $H_{nh}^{-1}$ is unitarily equivalent to $T_\Omega$ and $\tau_\star=\hat\tau_\star$, as in (i).
\end{enumerate}
\end{proposition}
\begin{proof}
Throughout, $B\equiv\Re(H_{nh}^{-1})$, which is positive semidefinite by Lemma~\ref{lem:inverse_bound}(iii), so that $\Re\mathcal D=\Phi^\dagger B\,\Phi$. For sound we write $v_h=c_s$. Then $V_h^2=v_h^2\Id$ in the three cases, and $\tr\Re\mathcal D$, which is $\Re D$ in (i) and $\Gamma_s$ in (ii) and (iii), is positive.

\proofitem{Two inequalities.} In the proof of Proposition~\ref{prop:general}, the trace bound arises as a chain of two inequalities,
\begin{equation}\label{eq:trace_chain}
\tr\Re\mathcal D=\tr\big(B^{1/2}\Phi\Phi^\dagger B^{1/2}\big)\leq\norm{\Phi}^2\,\tr B\leq(\nu^2-v_h^2)\,\tr B ,
\end{equation}
with $\tr B=\sum_n\gamma_n/|\Omega_n|^2$ by \eqref{eq:trace_estimate}. The second one is Lemma~\ref{lem:coupling}. For the first one, let $M\equiv\norm{\Phi}^2\Id-\Phi\Phi^\dagger$, which is positive semidefinite. The difference between its two sides is $\tr(B^{1/2}MB^{1/2})=\norm{M^{1/2}B^{1/2}}_F^2$, which vanishes if and only if $M^{1/2}B^{1/2}=0$, i.e., if and only if $MB=0$.

\proofitem{Saturation.} Since $\tr\Re\mathcal D>0$, the chain \eqref{eq:trace_chain} gives $B\neq0$ and $|v_h|<\nu$.\footnote{For $\tr\Re\mathcal D=0$, the bound is saturated if and only if $|v_h|=\nu$ or $\tr B=0$, and $\tr B=0$ means that no nonhydrodynamic frequency is damped.} If the trace bound is saturated, the two ends of the chain coincide, so both inequalities are equalities, $MB=0$ and $\norm{\Phi}^2=\nu^2-v_h^2$. Together they give
\begin{equation}\label{eq:trace_criterion_general}
\Phi\Phi^\dagger B=(\nu^2-v_h^2)\,B .
\end{equation}
Conversely, \eqref{eq:trace_criterion_general} and the cyclicity of the trace give $\tr\Re\mathcal D=\tr(\Phi\Phi^\dagger B)=(\nu^2-v_h^2)\,\tr B$. In the three cases, the trace bound is thus saturated if and only if \eqref{eq:trace_criterion_general} holds.

\proofitem{(ii)} For sound, \eqref{eq:trace_criterion_general} is \eqref{eq:trace_criterion}. It states that every vector in the range of $B$ is an eigenvector of $\Phi\Phi^\dagger$ with the eigenvalue $\nu^2-c_s^2$, which is positive. Such a vector lies in the range of $\Phi$, whose dimension is at most $n_h=2$, so the rank of $B$ is at most two, and it is at least one because $B\neq0$.

\proofitem{(i) and (iii) A coupling of rank one.} In (i), $\Phi$ is a vector of $\Nnh$, which is nonzero because $\Re D>0$. In (iii), $\Phi\mathbf e_1=0$ gives $\Phi=(\Phi\mathbf e_2)\,\mathbf e_2^\dagger$, so that $\norm{\Phi}=\norm{\Phi\mathbf e_2}$, and $\Phi\mathbf e_2\neq0$ because $\Gamma_s>0$. In both cases $\Phi\Phi^\dagger=\norm{\Phi}^2\,\mathbf f\mathbf f^\dagger$, with $\mathbf f$ the unit vector along $\Phi$ in (i) and along $\Phi\mathbf e_2$ in (iii). Its only nonzero eigenvalue is $\norm{\Phi}^2$, with eigenvector $\mathbf f$. Since $B\neq0$ and $|v_h|<\nu$, \eqref{eq:trace_criterion_general} therefore holds if and only if $\norm{\Phi}^2=\nu^2-v_h^2$ and the range of $B$ is spanned by $\mathbf f$, i.e., $B=\mathbf w\mathbf w^\dagger$ with $\mathbf w$ proportional to $\mathbf f$. These are the conditions \eqref{eq:trace_criterion_one} and \eqref{eq:trace_criterion_flux}.

\proofitem{The Schur form.} Let $B=\mathbf w\mathbf w^\dagger$, and let $T=U^\dagger H_{nh}^{-1}U$ be a Schur form of $H_{nh}^{-1}$, with the $1/(i\Omega_n)$ on its diagonal (Lemma~\ref{lem:schur}(iii)), so that $\Re T=U^\dagger B\,U=\mathbf z\mathbf z^\dagger$ with $\mathbf z\equiv U^\dagger\mathbf w$. As in \eqref{eq:B_entries}, the diagonal entries of $\Re T$ are the $g_n=\gamma_n/|\Omega_n|^2$, and $T_{mn}=2(\Re T)_{mn}$ above the diagonal, so that
\begin{equation}
|z_n|^2=g_n,\qquad T_{mn}=2\,z_m\bar z_n\quad(m<n) .
\end{equation}
We write $z_n=\sqrt{g_n}\,e^{i\theta_n}$ and $S\equiv\mathrm{diag}(e^{i\theta_n})$, which is a unitary matrix. The entries of $S^\dagger TS$ are $e^{-i\theta_m}T_{mn}\,e^{i\theta_n}$, i.e., $1/(i\Omega_n)$ on the diagonal and $2\sqrt{g_mg_n}$ above it, so $S^\dagger TS$ is the matrix $T_\Omega$ of \eqref{eq:T_Omega} for this ordering of the $\Omega_n$. Hence $H_{nh}^{-1}=(US)\,T_\Omega\,(US)^\dagger$ with $US$ unitary, and $\tau_\star=\norm{H_{nh}^{-1}}=\norm{T_\Omega}=\hat\tau_\star$ by Proposition~\ref{prop:tauOmega}(ii). For damped frequencies, this is the finite-dimensional case of Liv\v{s}ic's theorem, by which a dissipative operator with imaginary part of rank one is unitarily equivalent to its triangular model~\cite{Livsic:1954,Brodskii:1971}, applied to $i\,H_{nh}^{-1}$.
\end{proof}

\noindent A trace bound is thus saturated when the Hermitian part of $H_{nh}^{-1}$ involves only nonhydrodynamic fields that couple to the hydrodynamic sector with the maximal strength allowed by Lemma~\ref{lem:coupling}. In (i) and (iii) there is only one such field, and saturation fixes the relaxation operator in terms of the $\Omega_n$: it is $T_\Omega^{-1}$, up to a unitary change of basis in the nonhydrodynamic sector. If more than one of the $\Omega_n$ is damped, this operator is not normal, since for a normal $H_{nh}$ the eigenvalues of $\Re(H_{nh}^{-1})$ are the $\gamma_n/|\Omega_n|^2$, and its rank is the number of damped frequencies. Moreover, $\tau_\star$ is at the upper end of its window \eqref{eq:tau_window}. Saturation is a property of $P$, so this is the case in every admissible realization of $P$ in (i), i.e., $\check\tau_\star=\hat\tau_\star$, and in every one that satisfies \eqref{eq:sound_structure} in (iii).

These conditions involve only the Hermitian part of $H_{nh}^{-1}$. In Proposition~\ref{prop:rigidity}, by contrast, $\Phi\mathbf u$ or $\Phi\mathbf e_2$ must be an eigenvector of $H_{nh}^{-1}$ and of its adjoint, and this is what makes a block decouple. The models of Section~\ref{sec:examples} that saturate the bounds with $\tau_\star$ saturate the trace bounds as well: Maxwell--Cattaneo theory and the linearized Jin--Xin system in (i), a pair of Jin--Xin systems in (ii), and MIS sound in (iii). A trace bound can also be saturated alone, however, and then nothing need decouple. Appendix~\ref{sec:trace_examples} collects three examples, one for each case of Proposition~\ref{prop:trace_saturation}, which are obtained by deforming the relaxation operators of these models and have irreducible spectral curves.

\subsection{Realization dependence of the bounds}
\label{sec:realization_bounds}

All the bounds of Sections~\ref{sec:diffusivity} and~\ref{sec:R} hold for every admissible realization, except Proposition~\ref{prop:sound}(c), which requires \eqref{eq:sound_structure}. Those that contain $\tau_\star$ refer to a realization. There are two ways of removing this reference, which should be distinguished: finding intrinsic bounds, and finding the sharpest intrinsic bounds. We then compare both with the trace bounds, which do not refer to a realization in the first place once $\norm{\Phi}^2$ has been eliminated from them.

\emph{Intrinsic bounds.} By Proposition~\ref{prop:tauOmega}, every admissible realization, whether or not it satisfies \eqref{eq:sound_structure}, has $\tau_\star\leq\hat\tau_\star\leq\tau_\Omega$. All the bounds above therefore hold with $\tau_\star$ replaced by $\hat\tau_\star$, which is fixed by the zero-momentum spectrum, and a fortiori by $\tau_\Omega$, which is explicit in it. For Proposition~\ref{prop:sound}(c) this requires a realization that satisfies \eqref{eq:sound_structure}; without one, the same bound follows from the trace bound (see below). This requires neither a realization nor an optimization, and it is how the lower bound $\varkappa R_\Omega$ on the convergence radius is obtained (Corollary~\ref{cor:R_intrinsic}). The same replacement bounds the realization dependence of the diffusivity matrix: $\norm{\mathcal D}\leq\nu^2\hat\tau_\star$ in every admissible realization. Likewise, the causal diamond \eqref{eq:diamond} of every admissible realization contains the region $|\omega|+\nu|k|<\hat\tau_\star^{-1}$, and a realization that attains $\check\tau_\star$ has a memory matrix analytic in $|\omega|+\nu|k|<\check\tau_\star^{-1}$.

\emph{Sharpest intrinsic bounds.} The quantities $D$ and $\Gamma_s$, the convergence radii and the Taylor coefficients of the hydrodynamic modes do not depend on the realization, so the bounds on them hold with $\tau_\star$ replaced by its infimum over the realizations to which they apply. This is the minimum $\check\tau_\star$ of \eqref{eq:tau_check} and, in Proposition~\ref{prop:sound}(c), the infimum $\check\tau_\star^{\rm s}$ of $\tau_\star$ over the realizations satisfying \eqref{eq:sound_structure}, defined whenever such realizations exist. It is then a minimum, since \eqref{eq:sound_structure} is a closed condition on the compact set of Proposition~\ref{prop:tauP}. For the convergence radii and the Taylor coefficients, this is Corollary~\ref{cor:R_intrinsic}. As far as $\tau_\star$ is concerned, these are the sharpest versions of our bounds in terms of $P$ alone, but computing $\check\tau_\star$ or $\check\tau_\star^{\rm s}$ is an optimization over the admissible realizations of $P$ (Section~\ref{sec:outlook}). We know the result only in special cases: $\check\tau_\star=1/\min_n|\Omega_n|$ whenever some admissible realization attains this value, as it does if it has a normal $H_{nh}$, in particular when at most one $\Omega_n$ is damped. At the other extreme, $\check\tau_\star=\hat\tau_\star$ when the trace bound is saturated by a single hydrodynamic mode with $\Re D>0$, and $\check\tau_\star^{\rm s}=\hat\tau_\star$ when sound with $\Gamma_s>0$ saturates it in the setting of Proposition~\ref{prop:sound}(c) (Section~\ref{sec:saturation}). The admissible realizations of a single curve can also attain both $1/\min_n|\Omega_n|$ and $\hat\tau_\star$, as in the Goldstone model at the end of this subsection. The time scales of the two kinds of bounds are ordered,
\begin{equation}
\frac{1}{\min_n|\Omega_n|}\leq\check\tau_\star\leq\check\tau_\star^{\rm s}\leq\hat\tau_\star\leq\tau_\Omega ,
\end{equation}
so the first kind is always available, and the second improves on it by at most the width of this window.

\emph{Trace bounds.} The bounds with $\sum_n\gamma_n/|\Omega_n|^2$ contain no $\tau_\star$, and they are intrinsic as they stand once $\norm{\Phi}^2$ has been eliminated from them, as in \eqref{eq:mode_bounds}, \eqref{eq:trace_bound}, \eqref{eq:sound_general} and \eqref{eq:sound_special}: the factor $\norm{\Phi}^2$ in \eqref{eq:trace_of_D} can vary between the admissible realizations of the same spectral curve.\footnote{For instance, let $H=0\oplus H_{nh}$ with $H_{nh}=\left(\begin{smallmatrix}0&-\varpi\\ \varpi&2\gamma\end{smallmatrix}\right)$ and $\varpi,\gamma>0$, as in Appendix~\ref{sec:trace_MC}, and let the only nonzero entries of $V$ be $V_{13}=V_{31}=\phi$ or, instead, $V_{23}=V_{32}=\phi$, with $0<\phi\leq1$. Both pairs are admissible, and both have the spectral curve $s\,(s^2+2\gamma s+\varpi^2+\phi^2k^2)$ with $s=-i\omega$, but $\norm{\Phi}^2=\phi^2$ in the first and $\Phi=0$ in the second.} For the real parts of the diffusivities they are stronger than the intrinsic bounds of the first kind, since $\sum_n\gamma_n/|\Omega_n|^2\leq\hat\tau_\star$ (Proposition~\ref{prop:tauOmega}(iii)), so that the versions with $\hat\tau_\star$ or $\tau_\Omega$ are needed only for $|D|$, for $\norm{\mathcal D}$ and for the bounds of Section~\ref{sec:R}. In particular, $\Gamma_s\leq(\nu^2-c_s^2)\,\hat\tau_\star$ holds in the setting of Proposition~\ref{prop:sound}(b) whether or not some realization satisfies \eqref{eq:sound_structure}. Compared with the bound with $\tau_\star$ of a given realization, or with its sharpest version, a trace bound can be stronger or weaker, which is why both entries of the minima are kept. Against the entry $\tau_\star$ of Proposition~\ref{prop:sound}(c), it is stronger for a pair of nonhydrodynamic frequencies $\Omega_1$ and $-\bar\Omega_1$ with $2\gamma_1<|\Omega_1|$ and a normal $H_{nh}$, where $2\gamma_1/|\Omega_1|^2<1/|\Omega_1|=\tau_\star$, and weaker for several purely damped frequencies with a normal $H_{nh}$, where it sums the $1/\gamma_n$ while $\tau_\star=\max_n1/\gamma_n$. Against the entry $2\tau_\star$ of Proposition~\ref{prop:sound}(b), it is the stronger one whenever there are at most two nonhydrodynamic modes, since $\sum_n\gamma_n/|\Omega_n|^2=\tr\Re(H_{nh}^{-1})\leq(n-n_h)\,\tau_\star$.

The bound on $\norm{\mathcal D}$ in Proposition~\ref{prop:general} does not admit the replacement of $\tau_\star$ by $\check\tau_\star$, because $\mathcal D$ itself depends on the realization. In the Goldstone model of Section~\ref{sec:goldstones} with $\varpi=0$, for instance, $H_{nh}=\gamma\left(\begin{smallmatrix}1&\beta\\0&1\end{smallmatrix}\right)$ with $|\beta|\leq2$ gives admissible realizations of the same $P$, for which $\check\tau_\star=1/\gamma$ while $\norm{\mathcal D}=\nu^2\tau_\star$ reaches $(1+\sqrt2)\,\nu^2/\gamma$ at $|\beta|=2$. By \eqref{eq:tau_2x2}, this is $\nu^2\hat\tau_\star$: the intrinsic bound $\norm{\mathcal D}\leq\nu^2\hat\tau_\star$ is saturated, and these realizations exhaust the window $[\check\tau_\star,\hat\tau_\star]$, while $\tau_\Omega=\sqrt6/\gamma$.

\section{Examples}
\label{sec:examples}

We collect our examples here. For each model we give a realization, the conditions under which it is admissible, its hydrodynamic and nonhydrodynamic sectors and its transport coefficients, which we compare with our bounds and with the saturating models of Proposition~\ref{prop:rigidity}. In each case, the realization is admissible if and only if the model obeys its known conditions of linear stability and causality, the latter stating that the front speed $\nu$ does not exceed the speed of light, and $P$ is then covariantly stable by Theorem~\ref{thm:main}. The linearized equations of motion of all our models are real, so $P$ has real coefficients as a polynomial in $-i\omega$ and $ik$, and we group the models according to their relaxation operator, which controls the relation between $\check\tau_\star$ and the zero-momentum spectrum.

Following~\cite{Gavassino:2026seq}, we call $P$ purely relaxational if every root of $P(\omega,-ip)$ is imaginary for real $p$. If all $\Omega_n$ are imaginary, a covariantly stable $P$ has an admissible realization with a normal $H_{nh}$ if and only if it is purely relaxational. Indeed, a normal $H_{nh}$ with real eigenvalues $i\Omega_n$ is Hermitian, so $pV+H$ is Hermitian for real $p$, and every root $-i\omega$ of $\det(-i\omega\Id+pV+H)$ is real. Conversely, for a covariantly stable, purely relaxational $P$ the Lax conjecture~\cite{Lewis:2005,Helton:2007} gives real symmetric $V$ and $H$ with $P\propto\det(-i\omega\Id+ikV+H)$, as used in~\cite[Theorem~8]{Gavassino:2026seq}, and this realization is admissible, since the eigenvalues of $V$ are the characteristic speeds, which covariant stability bounds by one, and those of $H$ are $0$ and $i\Omega_n\geq0$.

This criterion sorts our examples into three classes, which are properties of $P$ rather than of a particular realization: purely relaxational spectra (Section~\ref{sec:ex_relax}), spectra that are not purely relaxational but have an admissible realization with a normal $H_{nh}$, which requires some $\Omega_n$ that is not imaginary (Section~\ref{sec:ex_normal}), and spectra none of whose admissible realizations has a normal $H_{nh}$ (Section~\ref{sec:ex_nonnormal}). A purely relaxational $P$ can also have admissible realizations with a non-normal $H_{nh}$, such as those of the Goldstone model at $\varpi=0$ in Section~\ref{sec:realization_bounds}, but it always has one with Hermitian $H$. The third class therefore contains no purely relaxational spectra, although its $\Omega_n$ may all be imaginary, as conformal BDNK sound shows.

Proposition~\ref{prop:rigidity} relates these classes to the saturation of our bounds. The realizations of the first class displayed below are the saturating blocks themselves: \eqref{eq:JX_block} and its direct sums for Maxwell--Cattaneo theory, the linearized Jin--Xin system and the model of Section~\ref{sec:sound_sharp}, and \eqref{eq:MIS_block} for conformal MIS sound. The Goldstone model, which belongs to the second class for $\varpi\neq0$, is the direct sum of two blocks \eqref{eq:JX_block} with a complex frequency $\Omega_1$. Conformal BDNK sound, in the third class, cannot saturate the bounds with $\tau_\star$ on the sound attenuation (Section~\ref{sec:BDNK}).

\subsection{Purely relaxational spectra}
\label{sec:ex_relax}

In the models of this subsection, $V$ and $H$ are real symmetric, so the spectra are purely relaxational, $H_{nh}$ is Hermitian and $\Omega_n=-i\gamma_n$. For any covariantly stable, purely relaxational $P$, the realization with Hermitian $H$ of Section~\ref{sec:examples} has $\tau_\star=1/\min_n\gamma_n$ by Lemma~\ref{lem:tau_star}(ii), which is the lower bound \eqref{eq:tau_check_lower}, so $\check\tau_\star=1/\min_n\gamma_n$ by Proposition~\ref{prop:tauP}. This is the smallest gap time $\tau_g$ allowed in~\cite{Gavassino:2026seq}, where the Hermitian relaxation operator has spectrum in $\{0\}\cup[1/\tau_g,\infty)$. With $w=\nu$, the $\check\tau_\star$ version of \eqref{eq:1d_tau} for $v_h=0$ is his bound $0\leq D\leq w^2\tau_g$, which he proved for systems invariant under spatial reflection~\cite[Theorem~3]{Gavassino:2026seq}, and a realization attaining $\check\tau_\star$ gives \eqref{eq:diamond} with $\tau_\star=\tau_g$, which is his causal diamond~\cite{Gavassino:2026diamond}. The realizations below attain $\tau_\star=\check\tau_\star$, so their saturation of our bounds also holds for the versions with $\check\tau_\star$.

\subsubsection{Maxwell--Cattaneo theory}
\label{sec:MC}

Maxwell--Cattaneo theory uses the classical flux-relaxation law introduced in heat conduction by Cattaneo and Vernotte~\cite{Cattaneo:1948,Vernotte:1958}, with a kinetic-theory antecedent in Maxwell's work~\cite{Maxwell:1867}. Applied here to a conserved charge density, it provides a causal completion of Fick's law.

Consider a conserved charge density $\rho(t,x)$ with an associated flux $q(t,x)$, subject to the conservation equation
\begin{equation}\label{rho_eq}
\partial_t \rho + \partial_x q = 0.
\end{equation}
Fick's law and the resulting diffusion equation,
\begin{equation}
q=-D\,\partial_x\rho,\qquad \partial_t\rho=D\,\partial_x^2\rho,
\end{equation}
define a parabolic and therefore acausal evolution. Maxwell--Cattaneo theory promotes $q$ to an independent degree of freedom with its own evolution equation,
\begin{equation}\label{q_eq}
\tau\,\partial_t q + q = - D\, \partial_x \rho,
\end{equation}
such that Fick's law is recovered for slow variations, $|\omega|\tau\ll1$. Combined with \eqref{rho_eq}, this gives the telegrapher's equation
\begin{equation}
(\tau \partial_t^2 + \partial_t - D \partial_x^2)\rho = 0,
\end{equation}
which encodes one hydrodynamic and one nonhydrodynamic mode.\footnote{As a scalar equation it also admits the homogeneous solution $\rho\propto e^{-t/\tau}$, which \eqref{rho_eq} excludes: in the system \eqref{rho_eq}, \eqref{q_eq} the homogeneous density is conserved, and the decaying homogeneous mode resides in $q$.}

Assuming $D\tau\neq0$ and defining
\begin{equation}
\psi = \left(\rho,\ \frac{q}{v}\right), \qquad v=\sqrt{\frac{D}{\tau}},
\end{equation}
equations \eqref{rho_eq} and \eqref{q_eq} take the form \eqref{eq:aux_system} with
\begin{equation}\label{eq:MC_VH}
V = \begin{pmatrix}
0 & v \\
v & 0
\end{pmatrix}, \qquad H = \begin{pmatrix}
0 & 0 \\
0 & \tau^{-1}
\end{pmatrix},
\end{equation}
and spectral curve
\begin{equation}
P(\omega,k)=-\omega^2-\frac{i\omega}{\tau}+v^2k^2 .
\end{equation}
Since $V$ is Hermitian exactly when $v$ is real, with $\norm{V}=|v|$, and $H$ is accretive exactly when $\tau>0$, this realization is admissible if and only if
\begin{equation}
\tau>0,\qquad v\in\mathbb{R},\qquad |v|\leq1,\qquad\text{i.e.,}\qquad 0<D\leq\tau .
\end{equation}
These are the standard linear stability and causality conditions of Maxwell--Cattaneo theory: the flux relaxes toward Fick's law with a positive diffusivity, and the front speed is $\nu=|v|=\sqrt{D/\tau}\leq1$. Note that every admissible realization of $P$ leads to the same conditions, because they are intrinsic: by Lemma~\ref{lem:kernel}(ii), the nonhydrodynamic root $\omega=-i/\tau$ at zero momentum must lie in the closed lower half-plane, so $\tau>0$, and by Corollary~\ref{cor:principal}, the characteristic speeds $\pm v$ must lie in $[-1,1]$. The same is true of the admissibility conditions in the examples below.

The hydrodynamic sector is one-dimensional, with
\begin{equation}
v_h=0,\qquad \Phi=v,\qquad H_{nh}=\tau^{-1},\qquad \Omega_1=-\frac{i}{\tau},\qquad \tau_\star=\tau,\qquad \mathcal D=v^2\tau=D .
\end{equation}
The hydrodynamic mode is
\begin{equation}\label{eq:MC_mode}
\omega(k)=\frac{i}{2\tau}\left(\sqrt{1-4D\tau k^2}-1\right)=-iDk^2+O(k^4),
\end{equation}
so its diffusivity is $D$, and its branch points at $k=\pm1/(2\sqrt{D\tau})$ set its convergence radius, $R=1/(2\nu\tau)$.

Since $D=\nu^2\tau_\star=\nu^2\gamma_1/|\Omega_1|^2$ and $R=R_\star$, Maxwell--Cattaneo theory saturates \eqref{eq:1d_tau}, both bounds in \eqref{eq:trace_bound} and $R\geq R_\star$ in Proposition~\ref{prop:R}. Its saturation of $D\leq\nu^2\tau_\star$ was noted for purely relaxational spectra in~\cite[Theorem~3 and Eq.~(23)]{Gavassino:2026seq}. The realization \eqref{eq:MC_VH} is the block \eqref{eq:JX_block} with $v=0$, $\phi=\nu$ and $i\Omega_1=1/\tau$. By Proposition~\ref{prop:rigidity}, saturating the bound on the diffusivity thus fixes the mode at all momenta, and not only at order $k^2$. Moreover, the Taylor coefficients of \eqref{eq:MC_mode} obey
\begin{equation}
|\omega^{(2j)}|=\omega_\star\left|\binom{1/2}{j}\right|R_\star^{-2j},\qquad \left|\binom{1/2}{j}\right|\leq\frac12 ,
\end{equation}
so \eqref{eq:cauchy} is accurate up to this binomial factor. The same spectral curve governs linearized shear perturbations in MIS and BDNK theory~\cite{Israel:1979,Baier:2008,Bemfica:2018,Kovtun:2019hdm}, whose shear channels therefore saturate the same bounds, with $\nu$ the front speed of the shear channel, which lies below that of the sound channel; for the diffusivity bound in MIS theory this was observed in~\cite[Eq.~(32)]{Gavassino:2026seq}.

The current of Corollary~\ref{cor:current} for this realization is
\begin{equation}\label{eq:MC_current}
J^t=\rho^2+\frac{\tau}{D}\,q^2,\qquad J^x=2\rho q,\qquad \partial_tJ^t+\partial_xJ^x=-\frac{2}{D}\,q^2 .
\end{equation}
With $\rho$ the perturbation of the energy density and $q$ the heat flux, this is, up to normalization, the information current of the linearized Cattaneo model of Gavassino, Antonelli and Haskell~\cite[Eq.~(23)]{Gavassino:2022}.

\subsubsection{Linearized Jin--Xin system}
\label{sec:JinXin}

A single drifting hydrodynamic mode, with $v_h\neq0$, is described by the scalar Jin--Xin relaxation system~\cite{Jin:1995}, linearized about an equilibrium with flux derivative $v_h$,
\begin{equation}\label{eq:JinXin}
\partial_t\rho+\partial_xf=0,\qquad \partial_tf+a\,\partial_x\rho=-\frac{f-v_h\rho}{\tau},\qquad a,\tau>0 .
\end{equation}
For $v_h=0$, it reduces to Maxwell--Cattaneo theory with $D=a\tau$.

For $a\neq v_h^2$, in the variables
\begin{equation}
\psi=\left(\rho,\ \frac{f-v_h\rho}{\phi}\right),\qquad \phi=\sqrt{a-v_h^2},
\end{equation}
the system \eqref{eq:JinXin} takes the form \eqref{eq:aux_system} with
\begin{equation}
V=\begin{pmatrix}v_h&\phi\\ \phi&-v_h\end{pmatrix},\qquad H=\begin{pmatrix}0&0\\0&\tau^{-1}\end{pmatrix},
\end{equation}
and spectral curve
\begin{equation}
P(\omega,k)=-\omega^2-\frac{i\omega}{\tau}+ak^2+\frac{iv_hk}{\tau} .
\end{equation}
Because $P$ depends on $\phi$ only through $\phi^2$, the same $(V,H)$ realizes it also at $a=v_h^2$, where this change of variables is singular. Since $V$ is Hermitian exactly when $\phi$ is real, with $\norm{V}=\sqrt a$, and $H$ is accretive, this realization is admissible if and only if $v_h^2\leq a\leq1$. These are the subcharacteristic condition of relaxation theory~\cite{Liu:1987,Chen:1994,Jin:1995} and the causality condition: the equilibrium speed $v_h$ lies between the frozen speeds $\pm\sqrt a$, and the front speed is $\nu=\sqrt a\leq1$.

The hydrodynamic sector is one-dimensional, with
\begin{equation}
V_h=v_h,\qquad \Phi=\phi,\qquad H_{nh}=\tau^{-1},\qquad \Omega_1=-\frac{i}{\tau},\qquad \tau_\star=\tau,\qquad \mathcal D=\phi^2\tau .
\end{equation}
The hydrodynamic mode is
\begin{equation}
\omega(k)=\frac{i}{2\tau}\left(\sqrt{1-4iv_h\tau k-4a\tau^2k^2}-1\right)=v_hk-iDk^2+O(k^3),
\end{equation}
and its $k^2$ coefficient defines the diffusivity, $D=\phi^2\tau=(a-v_h^2)\,\tau$, which equals $\mathcal D$, as in Proposition~\ref{prop:1d}. For $a>v_h^2$, its branch points at $k=(\pm\phi-iv_h)/(2a\tau)$, of modulus $1/(2\sqrt a\,\tau)$, set its convergence radius, $R=1/(2\nu\tau)$. At $a=v_h^2$, the radicand is $(1-2iv_h\tau k)^2$, so the mode $\omega=v_hk$ is exactly linear, as in Corollary~\ref{cor:trivial}.

Since $D=(\nu^2-v_h^2)\,\tau_\star=(\nu^2-v_h^2)\,\gamma_1/|\Omega_1|^2$ and, for $a>v_h^2$, $R=R_\star$, the system saturates \eqref{eq:1d_tau}, both bounds in \eqref{eq:trace_bound} and $R\geq R_\star$ in Proposition~\ref{prop:R}. For $a>v_h^2$, its realization is the block \eqref{eq:JX_block} of Proposition~\ref{prop:rigidity}(i), with $v=v_h$ and $i\Omega_1=1/\tau$, and its three parameters are fixed by the saturating mode: $v_h$ is its speed, $a=\nu^2$ and $\tau=\tau_\star$.

For $a>v_h^2$, the current of Corollary~\ref{cor:current} for this realization is
\begin{equation}\label{eq:JX_current}
\begin{aligned}
&J^t=\frac{a\rho^2-2v_h\rho f+f^2}{a-v_h^2},\qquad J^x=\frac{2a\rho f-v_h\left(a\rho^2+f^2\right)}{a-v_h^2},\\
&\partial_tJ^t+\partial_xJ^x=-\frac{2\,(f-v_h\rho)^2}{\tau\,(a-v_h^2)} .
\end{aligned}
\end{equation}
Up to the factor $\tau(a-v_h^2)/2$, this is the quadratic entropy pair of the linear Jin--Xin system~\cite{BessemoulinChatard:2025}, an instance of the convex entropies of relaxation systems~\cite{Chen:1994}.

\subsubsection{A model saturating the general sound bound}
\label{sec:sound_sharp}

The general sound bound \eqref{eq:sound_general} is saturated by a pair of decoupled drifting modes. Take two copies of the Jin--Xin system \eqref{eq:JinXin} with drift velocities $v_h=\pm c_s$ and common $a$ and $\tau$,
\begin{equation}\label{eq:sound_sharp_JX}
\partial_t\rho_\pm+\partial_xf_\pm=0,\qquad \partial_tf_\pm+a\,\partial_x\rho_\pm=-\frac{f_\pm\mp c_s\rho_\pm}{\tau},\qquad a=c_s^2+\frac D\tau,\qquad D,\tau>0 .
\end{equation}
This is the model of Gavassino~\cite[Eq.~(27)]{Gavassino:2026seq},\footnote{In the variables $\Psi_g=(\rho_+,\ j_+/\phi,\ \rho_-,\ -j_-/\phi)^{\top}$, with $j_\pm$ and $\phi$ as defined below, the two Jin--Xin systems take precisely the form of~\cite[Eq.~(27)]{Gavassino:2026seq}, with the identification $w=\sqrt a$ and $\tau_g=\tau$. The vector $\Psi_g$ differs from the vector $\psi$ used below only in the sign of its last component, so the second block of $V$ in \eqref{eq:sound_sharp_general} becomes $\left(\begin{smallmatrix}-c_s&-\phi\\ -\phi&c_s\end{smallmatrix}\right)$, while $H$ is unchanged.} where it was used to establish the sharpness of the sound diffusivity bound for purely relaxational theories. With $j_\pm=f_\pm\mp c_s\rho_\pm$, $\phi=\sqrt{D/\tau}$ and $\psi=(\rho_+,j_+/\phi,\rho_-,j_-/\phi)$, its realization is the direct sum of two realizations of Section~\ref{sec:JinXin},
\begin{equation}\label{eq:sound_sharp_general}
V=\begin{pmatrix}c_s&\phi\\ \phi&-c_s\end{pmatrix}\oplus\begin{pmatrix}-c_s&\phi\\ \phi&c_s\end{pmatrix},\qquad H=\mathrm{diag}(0,\tau^{-1},0,\tau^{-1}),
\end{equation}
and its spectral curve factorizes,
\begin{equation}
P(\omega,k)=P_+(\omega,k)\,P_-(\omega,k),\qquad P_\pm(\omega,k)=-\omega^2-\frac{i\omega}{\tau}+ak^2\pm\frac{ic_sk}{\tau} .
\end{equation}
By Section~\ref{sec:JinXin}, this realization is admissible if and only if $a\leq1$, i.e., $D\leq(1-c_s^2)\tau$, the causality condition for the front speed $\nu=\sqrt a$; the subcharacteristic condition $c_s^2<a$ holds because $D>0$. The model is real, and parity invariant because spatial reflection exchanges the two copies.

The hydrodynamic sector is two-dimensional, and each copy has $\tau_\star=\tau$, $\mathcal D=D$ and the hydrodynamic mode $\omega_\pm=\pm c_sk-iDk^2+O(k^3)$, which saturates \eqref{eq:1d_tau}, $D=(\nu^2-c_s^2)\,\tau_\star$. Hence
\begin{equation}
\Gamma_s=2D=2(\nu^2-c_s^2)\,\tau_\star ,
\end{equation}
and \eqref{eq:sound_general} is saturated, with both entries of its minimum: the two nonhydrodynamic frequencies are equal to $-i/\tau$, so that $\sum_n\gamma_n/|\Omega_n|^2=2\tau=2\tau_\star$. These are the two blocks of Proposition~\ref{prop:rigidity}(iii), with $a=\nu^2$ and $\tau=\tau_\star$: the two sound modes do not interact with each other, and each of them has convergence radius $R_\star$.

In terms of $e=(\rho_++\rho_-)/\sqrt2$, $m=(\rho_+-\rho_-)/\sqrt2$, $q=(j_++j_-)/\sqrt2$ and $\pi=(j_+-j_-)/\sqrt2$, the model reads
\begin{equation}
\begin{aligned}
&\partial_te+\partial_x(c_sm+q)=0,&\qquad &\tau\,\partial_tq+q=-D\,\partial_xe+c_s\tau\,\partial_x\pi,\\
&\partial_tm+\partial_x(c_se+\pi)=0,&\qquad &\tau\,\partial_t\pi+\pi=-D\,\partial_xm+c_s\tau\,\partial_xq.
\end{aligned}
\end{equation}
The conserved densities $e$ and $m$ thus have fluxes containing $q$ and $\pi$, which relax on the time scale $\tau$ according to equations of Maxwell--Cattaneo type. Both fluxes therefore couple directly to the nonhydrodynamic sector, unlike the energy flux of conformal MIS theory (Section~\ref{sec:MIS}), which is purely hydrodynamic, as in \eqref{eq:sound_structure}.

\subsubsection{Sound modes in conformal MIS theory}
\label{sec:MIS}

In conformal M\"uller--Israel--Stewart (MIS) theory~\cite{Muller:1967,Israel:1979}, the shear stress obeys a relaxation equation of the form
\begin{equation}
\tau_\pi\Delta^\mu_\alpha\Delta^\rho_\beta\,(U\!\cdot\!\partial)\,\pi^{\alpha\beta}+\pi^{\mu\rho}=-\eta\,\sigma^{\mu\rho}+\ldots,
\end{equation}
where $\tau_\pi$ is the shear relaxation time, $U^\mu$ the fluid velocity, $\Delta^{\mu\rho}$ the projector orthogonal to $U^\mu$, $\sigma^{\mu\rho}$ the shear tensor, $\eta$ the shear viscosity, and the dots denote nonlinear terms. The conformal completion of this equation was developed by Baier, Romatschke, Son, Starinets and Stephanov~\cite{Baier:2008}; the additional nonlinear terms do not affect the linearized equations considered here. We linearize around equilibrium at rest, with energy density $\E=\E_0+\delta\E$ and $U\!\cdot\!\partial=\partial_t+\delta u\,\partial_x$, where the subscript $0$ denotes equilibrium values, and write
\begin{equation}
w_0=\frac43\E_0,\qquad c_s^2=\frac13,\qquad \bar\eta=\frac{\eta_0}{w_0},\qquad \pi\equiv\frac{\pi^{xx}}{w_0}.
\end{equation}
The sound channel then obeys~\cite[Eqs.~(3.17)--(3.19)]{Baier:2008}
\begin{equation}
\partial_t\delta\E+w_0\partial_x\delta u=0,\qquad
w_0\partial_t\delta u+\partial_x(c_s^2\delta\E+w_0\pi)=0,\qquad
\tau_\pi\partial_t\pi+\pi=-\frac{4}{3}\bar\eta\,\partial_x\delta u .
\end{equation}
For $\tau_\pi\neq0$ and $\bar\eta\neq0$, with
\begin{equation}
\phi\equiv\sqrt{\frac{4\bar\eta}{3\tau_\pi}},\qquad \psi=\left(\frac{c_s\delta\E}{w_0},\ \delta u,\ \frac{\pi}{\phi}\right),
\end{equation}
these equations take the form \eqref{eq:aux_system} with
\begin{equation}
V=\begin{pmatrix}0&c_s&0\\ c_s&0&\phi\\ 0&\phi&0\end{pmatrix},\qquad H=\mathrm{diag}(0,0,\tau_\pi^{-1}),
\end{equation}
and spectral curve
\begin{equation}
P(\omega,k)=(-i\omega)^2(-i\omega+\tau_\pi^{-1})-i\omega(c_s^2+\phi^2)k^2+c_s^2\tau_\pi^{-1}k^2 .
\end{equation}
At $\bar\eta=0$, where $\phi=0$ and this change of variables is singular, the same $(V,H)$ still realizes $P$, which then factorizes into ideal sound and a relaxing mode. Since $V$ is Hermitian exactly when $\phi$ is real, with $\norm{V}=\sqrt{c_s^2+\phi^2}$, and $H$ is accretive exactly when $\tau_\pi>0$, this realization is admissible if and only if $\tau_\pi>0$, $\bar\eta\geq0$ and
\begin{equation}
\nu^2=c_s^2+\phi^2=\frac13+\frac{4\bar\eta}{3\tau_\pi}\leq1\iff\tau_\pi\geq2\bar\eta.
\end{equation}
These are the standard linear stability and causality conditions of conformal MIS theory: the shear stress relaxes with a nonnegative viscosity, and $\nu\leq1$ is the condition of~\cite[Eq.~(21)]{Pu:2010}.

The hydrodynamic sector is two-dimensional, with
\begin{equation}
H_{nh}=\tau_\pi^{-1},\qquad \Omega_1=-\frac{i}{\tau_\pi},\qquad \tau_\star=\tau_\pi .
\end{equation}
In the basis $(\mathbf e_1,\mathbf e_2)$ of the first two components, \eqref{eq:sound_structure} holds, and $\Phi\mathbf e_2=\phi$. Since the linearized equations are real and parity invariant, Proposition~\ref{prop:sound} gives the sound modes $\omega_\pm=\pm c_sk-\frac{i}{2}\Gamma_sk^2+O(k^3)$, with
\begin{equation}
\mathcal D=\begin{pmatrix}0&0\\0&\phi^2\tau_\pi\end{pmatrix},\qquad \Gamma_s=\tr\mathcal D=\phi^2\tau_\pi=\frac43\bar\eta=(\nu^2-c_s^2)\,\tau_\star ,
\end{equation}
so conformal MIS theory saturates \eqref{eq:sound_special}. The same equations with a general real $c_s\geq0$, and $w_0>0$ the equilibrium enthalpy density, describe MIS sound with shear viscosity alone for an uncharged fluid with a general equation of state. They are realized by the same $(V,H)$, also at $c_s=0$, where the change of variables is singular, and this realization is admissible if and only if $\tau_\pi>0$, $\bar\eta\geq0$ and $c_s^2+\phi^2\leq1$; for $c_s>0$, where the two sound modes are distinct, they again give $\Gamma_s=(\nu^2-c_s^2)\tau_\star$, so \eqref{eq:sound_special} is saturated for every such $c_s$. For $\bar\eta>0$, this realization is the block \eqref{eq:MIS_block} of Proposition~\ref{prop:rigidity}(iv), with $\tau_\star=\tau_\pi$ and $\phi_s=\phi$. In MIS theory itself, the saturated bound is the familiar relation $\nu^2=c_s^2+4\bar\eta/(3\tau_\pi)$ between the front speed, the viscosity and the relaxation time, read as an expression for $\Gamma_s$.

For this realization, with $\bar\eta>0$, we normalize the current of Corollary~\ref{cor:current} as $I^\mu=[w_0/(2T_0)]\,J^\mu$, with $T_0$ the equilibrium temperature. Using $\pi^{\mu\rho}\pi_{\mu\rho}=\frac32(\pi^{xx})^2$ in the sound channel,
\begin{equation}
I^t=\frac{w_0}{2T_0}\psi^\dagger\psi=\frac{1}{2T_0}\left(\frac{c_s^2\,\delta\E^2}{w_0}+w_0\,\delta u^2+\frac{\tau_\pi}{2\eta_0}\pi^{\mu\rho}\pi_{\mu\rho}\right),
\end{equation}
which is the quadratic form associated with the second-order Israel--Stewart entropy functional~\cite{Israel:1979}, i.e., the density of the established quadratic current of MIS theory, used in the stability analysis of~\cite{Hiscock:1983} and interpreted as an information current in~\cite{Gavassino:2021Gibbs,Gavassino:2022}.

\subsection{Non-relaxational spectra with normal \texorpdfstring{$H_{nh}$}{Hnh}}
\label{sec:ex_normal}

A spectrum need not be purely relaxational for some admissible realization to have a normal $H_{nh}$, but some $\Omega_n$ is then not imaginary, by the criterion at the beginning of Section~\ref{sec:examples}. By \eqref{eq:tau_check_lower}, such a realization attains $\check\tau_\star=1/\min_n|\Omega_n|$, which in general differs from the inverse damping rate $1/\min_n\gamma_n$. The following model is of this kind for $\varpi\neq0$, and reduces to two copies of Maxwell--Cattaneo theory, a purely relaxational spectrum, for $\varpi=0$.

\subsubsection{Goldstone modes}
\label{sec:goldstones}

As a minimal example with two gapless branches, consider a real doublet $\theta=(\theta_1,\theta_2)^{\top}$ obeying
\begin{equation}\label{eq:gold_model}
\partial_t^2\theta+K\,\partial_t\theta-v^2\,\partial_x^2\theta=0,\quad K=\gamma\,\Id_2+\varpi\,\epsilon,\quad \epsilon=\begin{pmatrix}0&-1\\ 1&0\end{pmatrix},\quad \gamma,v>0,\quad \varpi\in\mathbb{R}.
\end{equation}
For $v=1$ and $\varpi=2\mu$, these are the deterministic linearized equations of the $\chi$ sector in the dissipative $SU(2)\times U(1)$ scalar model of Minami and Hidaka, as read off from its inverse propagator~\cite[Section~III.C, Eq.~(59)]{Minami:2018}; see also~\cite[Eq.~(138)]{HidakaMinami:2020}. Here $\mu$ is their chemical potential and $\theta=(\chi_R^1,\chi_R^2)^{\top}$, and we keep only this quadratic sector, without noise or nonlinear interactions. The equations are invariant under constant shifts of $\theta$, so two branches are gapless. For $\varpi=0$ they are two copies of the telegrapher's equation of Maxwell--Cattaneo theory. For $\varpi\neq0$ the antisymmetric term couples them into the type-B propagating pair of~\cite[Eq.~(60)]{Minami:2018}, while the two gapped branches oscillate at zero momentum.

In the variables $\psi=(-v\,\partial_x\theta,\ \partial_t\theta)$, \eqref{eq:gold_model} takes the form \eqref{eq:aux_system} with
\begin{equation}
V=\begin{pmatrix}0&v\,\Id_2\\ v\,\Id_2&0\end{pmatrix},\qquad H=0_2\oplus K,\qquad P(\omega,k)=\det\left[(-\omega^2+v^2k^2)\,\Id_2-i\omega K\right].
\end{equation}
Since $V$ is real symmetric, with $\norm{V}=v$, and $H$ is accretive, with $\Re H=0_2\oplus\gamma\,\Id_2$, this realization is admissible if and only if $v\leq1$, the causality condition for the front speed $\nu=v$.

The hydrodynamic sector is two-dimensional, with
\begin{equation}
V_h=0,\quad \Phi=v\,\Id_2,\quad H_{nh}=K,\quad \mathcal D=v^2K^{-1},\quad \tau_\star=\norm{K^{-1}}=\frac{1}{\sqrt{\gamma^2+\varpi^2}},
\end{equation}
where we used that $K$ is normal, $KK^{\top}=K^{\top}K=(\gamma^2+\varpi^2)\Id_2$. In the basis $\mathbf g_\pm=(1,\mp i)^{\top}/\sqrt2$ of the doublet, $K=\mathrm{diag}(i\Omega_+,i\Omega_-)$ with $\Omega_\pm=\pm\varpi-i\gamma$, and the realization splits into two complex Maxwell--Cattaneo realizations,
\begin{equation}
P=P_+P_-,\qquad P_\pm(\omega,k)=-\omega^2+\Omega_\pm\omega+v^2k^2 .
\end{equation}
Each factor has a single hydrodynamic mode and a single nonhydrodynamic frequency, $\Omega_\pm$, with
\begin{equation}
\omega_{(\pm)}(k)=\frac{\Omega_\pm}{2}\left(1-\sqrt{1+\frac{4v^2k^2}{\Omega_\pm^2}}\right)=-iD_\pm k^2+O(k^4),\qquad D_\pm=-\frac{iv^2}{\Omega_\pm} .
\end{equation}
For $\varpi\neq0$ the eigenvalues $D_\pm$ of $\mathcal D$ are complex, and the two gapless modes propagate with quadratic dispersion. Reality of \eqref{eq:gold_model} only relates the two branches, $\omega_{(+)}(k)=-\overline{\omega_{(-)}(-\bar k)}$, so it does not force $D_\pm$ to be real, and Proposition~\ref{prop:sound} does not apply, since $V_h=0$.

The full realization saturates the general bound \eqref{D0_bound_general}, $\norm{\mathcal D}=\nu^2\tau_\star$, for all values of the parameters. It also saturates the first inequality of the matrix bound \eqref{eq:trace_bound_general} and the bound \eqref{eq:trace_of_D} on the trace. This follows from $K^{-1}=(\gamma\,\Id_2-\varpi\,\epsilon)/(\gamma^2+\varpi^2)$, which gives $\Re(H_{nh}^{-1})=\gamma\,\Id_2/(\gamma^2+\varpi^2)$: with $V_h=0$ and $\Phi=\nu\,\Id_2$,
\begin{equation}
\Re\mathcal D=\nu^2\norm{\Re(H_{nh}^{-1})}\,\Id_2,\qquad \tr\Re\mathcal D=\frac{2\nu^2\gamma}{\gamma^2+\varpi^2}=\norm{\Phi}^2\sum_n\frac{\gamma_n}{|\Omega_n|^2} ,
\end{equation}
where the $\Omega_n$ are $\Omega_\pm$. The second inequality in \eqref{eq:trace_bound_general} is saturated only for $\varpi=0$, where $\norm{\Re(H_{nh}^{-1})}=\tau_\star$ and $\Re\mathcal D=\nu^2\tau_\star\,\Id_2$.

Each factor $P_\pm$ has $n_h=1$, $v_h=0$, $\nu=v$ and $\tau_\star=1/|\Omega_\pm|$, and saturates both $|D|\leq\nu^2\tau_\star$ in \eqref{eq:1d_tau} and the trace bound in \eqref{eq:trace_bound},
\begin{equation}
|D_\pm|=\nu^2\tau_\star,\qquad \Re D_\pm=\nu^2\,\frac{\gamma}{|\Omega_\pm|^2} .
\end{equation}
Its two roots collide at $\omega=\Omega_\pm/2$, on the circle $|\omega|=\omega_\star$, at the two momenta $k=\pm i\Omega_\pm/(2v)$, of modulus $R_\star$, so $R\geq R_\star$ in Proposition~\ref{prop:R} is saturated as well. For $\varpi\neq0$ the frequencies $\Omega_\pm$ are not imaginary, so the spectrum is not purely relaxational. These saturations therefore lie outside the class considered in~\cite{Gavassino:2026seq}, although $H_{nh}$ is normal. They are instances of Proposition~\ref{prop:rigidity}(i) and (ii), which do not assume real diffusivities. The unit vectors $\mathbf g_\pm$ of the hydrodynamic sector obey $|\mathbf g_\pm^\dagger\mathcal D\,\mathbf g_\pm|=\nu^2\tau_\star$, and in the basis $\mathbf g_\pm$ of the two doublets the realization is the direct sum of two blocks \eqref{eq:JX_block} with $v=0$, $\phi=\nu$ and $\Omega_1=\Omega_\pm$. Saturation with a complex diffusivity thus fixes the block up to the phase of $\Omega_1$, which is tied to that of the diffusivity, $D_\pm=-i\nu^2/\Omega_\pm$. For $\varpi\neq0$ the two blocks are not Maxwell--Cattaneo theory, which requires $i\Omega_1=1/\tau_\star$, i.e., a real and positive diffusivity (Proposition~\ref{prop:rigidity}(ii)).

Since $H_{nh}$ is normal, Lemma~\ref{lem:tau_star}(ii) gives $\tau_\star=1/|\Omega_\pm|$, the inverse modulus of the gapped frequencies, rather than their damping time. By Lemma~\ref{lem:tau_star}(iii),
\begin{equation}
\tau_\star=\frac{1}{\sqrt{\gamma^2+\varpi^2}}\leq\frac{1}{\gamma}=\frac{1}{\lambda_{\min}(\Re H_{nh})},
\end{equation}
with strict inequality for $\varpi\neq0$. It is $\tau_\star$, not $1/\gamma$, that saturates the bounds. This is clearest in the limit $\gamma\to0^+$ at fixed $\varpi\neq0$. The gapless modes become nondissipative, $\Re D_\pm\to0$, and the gapped modes become purely oscillatory at zero momentum, which accretivity allows (Lemma~\ref{lem:kernel}). Nothing decays, yet $\tau_\star\to1/|\varpi|$ stays finite, and so do $|D_\pm|=\nu^2\tau_\star$ and the convergence radius $R=R_\star=\sqrt{\gamma^2+\varpi^2}/(2v)\to|\varpi|/(2v)$.

The current of Corollary~\ref{cor:current} for this realization is
\begin{equation}\label{eq:gold_current}
J^t=|\partial_t\theta|^2+v^2|\partial_x\theta|^2,\qquad J^x=-2v^2\,\partial_t\theta\cdot\partial_x\theta,\qquad \partial_tJ^t+\partial_xJ^x=-2\gamma\,|\partial_t\theta|^2 .
\end{equation}
It is twice the energy current of \eqref{eq:gold_model},\footnote{Its density is positive definite in the fields $\psi$ of the realization, which are derivatives of $\theta$. As a functional of $\theta$ it is invariant under constant shifts.} and it does not depend on $\varpi$: the antisymmetric term is gyroscopic, $\partial_t\theta\cdot\epsilon\,\partial_t\theta=0$, so it does no work. For $v=1$ and $\varpi=2\mu$ it is proportional to the current of $H-\mu N$ in the $\chi$ sector, at quadratic order, of the model of~\cite{Minami:2018}; in the equilibrium example considered there, the full stochastic model has a thermal stationary state.

\subsection{Non-normal \texorpdfstring{$H_{nh}$}{Hnh}}
\label{sec:ex_nonnormal}

When no admissible realization of $P$ has a normal $H_{nh}$, Proposition~\ref{prop:tauP} gives $\check\tau_\star>1/\min_n|\Omega_n|$ whenever $\deg P-n_h=2$, and, by the criterion at the beginning of Section~\ref{sec:examples}, the spectrum is not purely relaxational, even if all $\Omega_n$ are imaginary. Conformal BDNK sound is of this kind.

\subsubsection{Sound modes in conformal BDNK theory}
\label{sec:BDNK}

In conformal BDNK theory~\cite{Bemfica:2018,Kovtun:2019hdm} the stress-energy tensor is
\begin{equation}
\begin{aligned}
T^{\mu\rho}={}&\E\left(U^\mu U^\rho+\frac13\Delta^{\mu\rho}\right)-\eta\,\sigma^{\mu\rho}
+a_1\eta\left(\frac34\frac{(U\!\cdot\!\partial)\E}{\E}+\partial\!\cdot\!U\right)\left(U^\mu U^\rho+\frac13\Delta^{\mu\rho}\right)\\
&+a_2\eta\left[\left((U\!\cdot\!\partial)U^\mu+\frac14\frac{\Delta^{\mu\alpha}\partial_\alpha\E}{\E}\right)U^\rho+(\mu\leftrightarrow\rho)\right],
\end{aligned}
\end{equation}
with equations of motion $\partial_\mu T^{\mu\rho}=0$ and $\E$, $U^\mu$, $\Delta^{\mu\rho}$, $\sigma^{\mu\rho}$ and $\eta$ as in Section~\ref{sec:MIS}. The dimensionless parameters $a_{1,2}$ fix the hydrodynamic frame.

We linearize around equilibrium at rest as in Section~\ref{sec:MIS}, with $\delta\E$, $\delta u$, $w_0$, $c_s$ and $\bar\eta$ defined there, $\E$ and $U^\mu$ being here the BDNK-frame variables. The sound channel then obeys
\begin{equation}
\partial_t\delta T^{tt}+\partial_x\delta T^{tx}=0,\qquad \partial_t\delta T^{tx}+\partial_x\delta T^{xx}=0,
\end{equation}
where the perturbations of the stress-energy tensor are
\begin{equation}\label{eq:BDNK_tensor_lin}
\begin{aligned}
\delta T^{tt}&=\delta\E+a_1\bar\eta\,(\partial_t\delta\E+w_0\partial_x\delta u),\\
\delta T^{tx}&=w_0\delta u+a_2\bar\eta\,(w_0\partial_t\delta u+c_s^2\partial_x\delta\E),\\
\delta T^{xx}&=c_s^2\delta\E-\frac43\eta_0\,\partial_x\delta u+c_s^2a_1\bar\eta\,(\partial_t\delta\E+w_0\partial_x\delta u).
\end{aligned}
\end{equation}
For plane waves, with $s\equiv-i\omega$, these equations read $M\,(\delta\E/w_0,\delta u)^\top=0$, where
\begin{equation}\label{eq:BDNK_M}
M=\begin{pmatrix}s+a_1\bar\eta\,s^2-c_s^2a_2\bar\eta\,k^2&ik\,\big[1+(a_1+a_2)\bar\eta\,s\big]\\[2pt] ic_s^2k\,\big[1+(a_1+a_2)\bar\eta\,s\big]&s+a_2\bar\eta\,s^2-c_s^2(a_1-4)\bar\eta\,k^2\end{pmatrix} .
\end{equation}
For $\bar\eta\neq0$ and $a_1a_2(a_1+a_2)\neq0$, with
\begin{equation}
\phi\equiv2c_s\sqrt{\frac{1}{a_1}+\frac{1}{a_2}},\qquad \chi\equiv c_s\sqrt{1-\frac{4}{a_1}},\qquad A\equiv\frac{a_1^2+a_1a_2+a_2^2}{a_1a_2},
\end{equation}
the spectral curve of the sound channel, $P=\det M/(a_1a_2\bar\eta^2)$, is
\begin{equation}\label{eq:BDNK_curve}
\begin{aligned}
P(\omega,k)={}&(-i\omega)^2\left(-i\omega+\frac{1}{a_1\bar\eta}\right)\left(-i\omega+\frac{1}{a_2\bar\eta}\right)+(c_s^2+\phi^2+\chi^2)\,k^2(-i\omega)^2\\
&+\frac{c_s^2(4+a_1+a_2)}{a_1a_2\bar\eta}\,k^2(-i\omega)+\frac{c_s^2}{a_1a_2\bar\eta^2}\,k^2+c_s^2\chi^2k^4 .
\end{aligned}
\end{equation}
One checks by direct expansion that $P(\omega,k)=\det(-i\omega\Id+ikV+H)$ with
\begin{equation}
\label{eq:BDNK_VH}
V=\begin{pmatrix}0&c_s&0&0\\ c_s&0&\phi&0\\ 0&\phi&0&\chi\\ 0&0&\chi&0\end{pmatrix},\qquad
H=0_2\oplus H_{nh},\qquad
H_{nh}=\frac{1}{(a_1+a_2)\bar\eta}\begin{pmatrix}A&-1\\ 1&1\end{pmatrix}.
\end{equation}
Indeed, $-i\omega\Id+ikV+H$ is tridiagonal, and the recursion for the determinant of a tridiagonal matrix gives, with $\alpha_j\equiv1/(a_j\bar\eta)$ and $\bar\alpha\equiv1/[(a_1+a_2)\bar\eta]$,
\begin{equation}\label{eq:BDNK_factored}
\det(-i\omega\Id+ikV+H)=(s^2+c_s^2k^2)\big[(s+\alpha_1)(s+\alpha_2)+\chi^2k^2\big]+\phi^2k^2\,s\,(s+\bar\alpha) ,
\end{equation}
where we used $(s+A\bar\alpha)(s+\bar\alpha)+\bar\alpha^2=(s+\alpha_1)(s+\alpha_2)$. Its expansion is \eqref{eq:BDNK_curve}. In this form the spectral curve consists of ideal sound and a pair of gapped modes, coupled through $\phi$.

We take $\bar\eta>0$, since for $\bar\eta<0$ the sound attenuation would be negative and $\bar\eta=0$ is ideal hydrodynamics. For this realization,
\begin{equation}
\Re H_{nh}=\frac{1}{(a_1+a_2)\bar\eta}\,\mathrm{diag}(A,1),
\end{equation}
which is positive semidefinite if and only if $a_1,a_2>0$. Given this, $V$ is Hermitian, indeed real symmetric, if and only if $a_1\geq4$, so that $\chi$ is real. Since $V$ is tridiagonal with vanishing diagonal, its eigenvalues $\lambda$ obey
\begin{equation}\label{eq:BDNK_speeds}
\lambda^4-(c_s^2+\phi^2+\chi^2)\,\lambda^2+c_s^2\chi^2=0 ,
\end{equation}
and its norm is at most one if and only if
\begin{equation}\label{a2_const}
\nu^2=c_s^2\,\frac{a_1(2+a_2)+2\sqrt{a_1(a_1+a_1a_2+a_2^2)}}{a_1a_2}\leq1\iff\frac{1}{a_1}+\frac{3}{a_2}\leq1 .
\end{equation}
Hence this realization is admissible if and only if
\begin{equation}
a_1\geq4,\qquad a_2>0,\qquad \frac{1}{a_1}+\frac{3}{a_2}\leq1 .
\end{equation}
This is the closed parameter region in which Bemfica, Disconzi and Noronha established causality and linear stability~\cite[Theorems~1--2 and Section~V]{Bemfica:2018}. The strict inequalities also reproduce the conditions in~\cite[Eq.~(4.23)]{Kovtun:2019hdm}, where $a_1\eta$ and $a_2\eta$ are the coefficients of the scalar and vector first-order frame corrections. The realization above provides a direct spectral proof of these conditions.

The hydrodynamic sector is two-dimensional, and the nonhydrodynamic frequencies at zero momentum are $\Omega_j=-i\alpha_j$. In the basis $(\mathbf e_1,\mathbf e_2)$ of the first two components, \eqref{eq:sound_structure} holds, and $\Phi\mathbf e_2=(\phi,0)^{\top}$. Since the linearized equations are real and parity invariant, Proposition~\ref{prop:sound} gives the sound modes $\omega_\pm=\pm c_sk-\frac{i}{2}\Gamma_sk^2+O(k^3)$, with
\begin{equation}
\mathcal D=\begin{pmatrix}0&0\\0&\phi^2\,(H_{nh}^{-1})_{11}\end{pmatrix},\qquad \Gamma_s=\tr\mathcal D=\phi^2\,\frac{a_1a_2\bar\eta}{a_1+a_2}=\frac43\bar\eta ,
\end{equation}
where $H_{nh}^{-1}=\frac{a_1a_2\bar\eta}{a_1+a_2}\left(\begin{smallmatrix}1&1\\-1&A\end{smallmatrix}\right)$. This is the same value as in conformal MIS theory, consistently with the fact that the frame parameters $a_{1,2}$ do not enter the sound dispersion relations at order $k^2$. Proposition~\ref{prop:sound} bounds it in two ways,
\begin{equation}\label{eq:BDNK_bounds}
\Gamma_s\leq(\nu^2-c_s^2)\,\tau_\star,\qquad \Gamma_s\leq(\nu^2-c_s^2)\,(a_1+a_2)\,\bar\eta .
\end{equation}
The first is its part (c), with the time scale $\tau_\star=\norm{H_{nh}^{-1}}$ of the realization. The second is the trace bound of its part (b), which involves only intrinsic data, since $\sum_n\gamma_n/|\Omega_n|^2=(a_1+a_2)\,\bar\eta$.

What distinguishes conformal BDNK sound from the previous examples is its relaxation operator. In \eqref{eq:BDNK_VH}, $H_{nh}$ is not normal, because $A\geq3>1$, and this is a property of the spectral curve, not of the realization.

\begin{proposition}\label{prop:BDNK_nonnormal}
Every admissible realization of conformal BDNK sound has dimension four, and its $H_{nh}$ is not normal. More precisely, let $x\equiv1/a_1$ and $y\equiv1/a_2$. In an orthonormal basis of $\Nnh$ in which $H_{nh}$ is upper triangular,
\begin{equation}\label{eq:BDNK_schur}
H_{nh}=\frac{1}{\bar\eta}\begin{pmatrix}x&h\\0&y\end{pmatrix},\qquad 4xy\,d_0\leq|h|^2\leq4xy,\qquad d_0\equiv\frac{4x^3y}{(x+y)^2(x+y-4xy)+4x^3y} ,
\end{equation}
where $d_0>0$, and the time scale increases with $|h|$,
\begin{equation}\label{eq:BDNK_tau_h}
\tau_\star=\bar\eta\,\bigg[\frac{F+\sqrt{F^2-4x^2y^2}}{2x^2y^2}\bigg]^{1/2},\qquad F\equiv x^2+y^2+|h|^2 .
\end{equation}
\end{proposition}
\begin{proof}
Throughout, $s\equiv-i\omega$ and $p\equiv ik$.

\proofitem{The dimension and the zero-momentum spectrum.} By Corollary~\ref{cor:principal}, every admissible realization $(V,H)$ has dimension $\deg P=4$, and $c=1$. Since
\begin{equation}
\det(s\Id+H)=P(\omega,0)=s^2(s+\alpha_1)(s+\alpha_2) ,
\end{equation}
the eigenvalues of $H$ are $0$, $0$, $\alpha_1$ and $\alpha_2$. By Lemma~\ref{lem:kernel}, $H=0_2\oplus H_{nh}$ in an orthonormal basis, where $H_{nh}$ has the eigenvalues $\alpha_1=x/\bar\eta$ and $\alpha_2=y/\bar\eta$. A unitary change of basis in $\Nnh$ brings $H_{nh}$ to the Schur form in \eqref{eq:BDNK_schur} (Lemma~\ref{lem:schur}(iii)), and $H_{nh}$ is normal if and only if $h=0$. The Hermitian part of this form is positive semidefinite if and only if $|h|^2\leq4xy$. The squares of its singular values have the sum $F/\bar\eta^2$ and the product $x^2y^2/\bar\eta^4$, and $\tau_\star$ is the inverse of the smaller singular value, which gives \eqref{eq:BDNK_tau_h}.

\proofitem{A polynomial in three variables.} Let $H_{\rm d}\equiv\bar\eta H$ and
\begin{equation}\label{eq:BDNK_Q}
Q(s,p,t)\equiv\det(s\Id+pV+tH_{\rm d}) .
\end{equation}
For $t\neq0$, $Q(s,p,t)$ is $(\bar\eta t)^4P$ evaluated at $-i\omega=s/(\bar\eta t)$ and $ik=p/(\bar\eta t)$, so $Q$ is the same polynomial in every admissible realization, and \eqref{eq:BDNK_factored} gives
\begin{equation}
Q=(s^2-c_s^2p^2)\big[(s+xt)(s+yt)-\chi^2p^2\big]-\phi^2p^2\,s\,\Big(s+\frac{xy}{x+y}\,t\Big) .
\end{equation}
At $c_sp=1$, where $\chi^2p^2=1-4x$ and $\phi^2p^2=4(x+y)$, and with $z\equiv s^2-1$, it is a quadratic polynomial in $t$, $Q=a\,t^2+b\,t+c$, with
\begin{equation}\label{eq:BDNK_Q_quadratic}
a=xyz,\qquad b=s\big[(x+y)z-4xy\big],\qquad c=z(z+4x)-4(x+y)(z+1) .
\end{equation}

\proofitem{Nonreal roots bound $h$ from below.} Let $s$ and $p$ be real, and let $t_0$ be a nonreal root of $Q(s,p,\cdot)$, with a null vector $\mathbf v=(\mathbf u,\mathbf w)\neq0$ of $s\Id+pV+t_0H_{\rm d}$. If $\mathbf w=0$, then $H_{\rm d}\mathbf v=0$ and $(s\Id+pV)\mathbf v=0$, so that $\mathbf v$ is a null vector for every $t$ and $Q(s,p,\cdot)$ vanishes identically. Otherwise, since $\mathbf v^\dagger(s\Id+pV)\mathbf v$ is real, the imaginary part of $\mathbf v^\dagger(s\Id+pV+t_0H_{\rm d})\mathbf v=0$ reads $\mathbf w^\dagger N\mathbf w=0$, with the Hermitian matrix
\begin{equation}
N\equiv\frac{1}{2i}\bigg[t_0\begin{pmatrix}x&h\\0&y\end{pmatrix}-\bar t_0\begin{pmatrix}x&0\\ \bar h&y\end{pmatrix}\bigg]=\begin{pmatrix}x\,\Im t_0&t_0h/(2i)\\ -\bar t_0\bar h/(2i)&y\,\Im t_0\end{pmatrix} .
\end{equation}
Its diagonal entries are nonzero and have the same sign, so $N$ is definite unless $\det N\leq0$. Since $\mathbf w\neq0$, this requires
\begin{equation}\label{eq:BDNK_B1}
|h|^2\geq4xy\,\frac{(\Im t_0)^2}{|t_0|^2}
\end{equation}
whenever $Q(s,p,\cdot)$ does not vanish identically. For the quadratic \eqref{eq:BDNK_Q_quadratic} with $b^2<4ac$, the roots are $t_0=(-b\pm i\sqrt{4ac-b^2})/(2a)$, and $(\Im t_0)^2/|t_0|^2=1-b^2/(4ac)$.

\proofitem{A nonreal root.} Let $c_sp=1$ and $z=-4xy/(x+y)$. Since $0<x\leq1/4$, $-1<z<0$, so that $s=\sqrt{z+1}$ is real and $a\neq0$. Here $b=-8xys$ and
\begin{equation}
b^2-4ac=-\frac{256\,x^5y^3}{(x+y)^3}<0,\qquad 1-\frac{b^2}{4ac}=d_0 ,
\end{equation}
so \eqref{eq:BDNK_B1} gives the lower bound in \eqref{eq:BDNK_schur}. In particular $h\neq0$, and $H_{nh}$ is not normal.
\end{proof}

\noindent Three consequences follow. First, $\tau_\star$ is confined to an intrinsic window whose lower end is excluded. The expression \eqref{eq:BDNK_tau_h} equals $1/\min_n|\Omega_n|=\max\{a_1,a_2\}\,\bar\eta$ at $h=0$ and $\hat\tau_\star$ at $|h|^2=4xy$, in agreement with \eqref{eq:tau_2x2}, so that every admissible realization has
\begin{equation}\label{eq:BDNK_window}
\max\{a_1,a_2\}\,\bar\eta<\tau_\star\leq\hat\tau_\star\leq\tau_\Omega=\bar\eta\,\big(a_1^2+4a_1a_2+a_2^2\big)^{1/2} ,
\end{equation}
and its $\tau_\star$ is at least the value of \eqref{eq:BDNK_tau_h} at $|h|^2=4xy\,d_0$. In particular $\check\tau_\star>1/\min_n|\Omega_n|$. The realization \eqref{eq:BDNK_VH} has $|h|=2xy/(x+y)$, because $\norm{H_{nh}}_F^2=\alpha_1^2+\alpha_2^2+|h|^2/\bar\eta^2$ (Lemma~\ref{lem:schur}(i)).

Second, unlike conformal MIS theory, conformal BDNK sound cannot saturate the bounds \eqref{eq:BDNK_bounds}, and it stays well away from them, in every admissible realization. By Proposition~\ref{prop:rigidity}, a realization that saturates a bound with $\tau_\star$ is a direct sum that contains the MIS block \eqref{eq:MIS_block} or, for the bound of Proposition~\ref{prop:sound}(b), two Jin--Xin blocks \eqref{eq:JX_block}. With four fields, its relaxation operator would be diagonal, which Proposition~\ref{prop:BDNK_nonnormal} excludes. The distance from saturation can be made quantitative. By \eqref{a2_const}, $(\nu^2-c_s^2)/c_s^2=2\big(y+\sqrt{x+y+y^2}\big)$. Since $\Gamma_s=4c_s^2\bar\eta$ and $(x+y)/\big(y+\sqrt{x+y+y^2}\big)=\sqrt{x+y+y^2}-y$, every admissible realization has
\begin{equation}\label{eq:BDNK_ratio}
\frac{\Gamma_s}{(\nu^2-c_s^2)\,\tau_\star}=\frac{r}{(x+y)\,\tau_\star/\bar\eta},\qquad r\equiv2\Big(\sqrt{x+y+y^2}-y\Big)\leq1 .
\end{equation}
Here $r$ increases with $x$ and equals one at $x=1/4$, so that $r\leq1$ for $a_1\geq4$. By \eqref{eq:BDNK_window}, $(x+y)\,\tau_\star/\bar\eta>(x+y)\max\{a_1,a_2\}\geq2$, and therefore
\begin{equation}\label{eq:BDNK_half}
\frac{\Gamma_s}{(\nu^2-c_s^2)\,\tau_\star}<\frac12
\end{equation}
in every admissible realization, whereas saturation of the bounds with $\tau_\star$ in Proposition~\ref{prop:sound}(b) and (c) would require the values $2$ and $1$. The trace bound is no closer to saturation. The ratio of its two sides is $r/[(x+y)(a_1+a_2)]\leq1/4$, since $r\leq1$ and $(x+y)(a_1+a_2)=2+x/y+y/x\geq4$.

Third, since a purely relaxational spectral curve would have an admissible realization with Hermitian $H$ (Section~\ref{sec:examples}), conformal BDNK sound is not purely relaxational in the sense of~\cite{Gavassino:2026seq}.

\section{Outlook}
\label{sec:outlook}

We have shown that the modes of a hydrodynamic model around a homogeneous and isotropic thermal equilibrium state are covariantly stable if and only if they are the modes of an auxiliary dissipative symmetric-hyperbolic system whose characteristic speeds are bounded in magnitude by the speed of light. With this auxiliary realization we have addressed the three questions raised in the Introduction. First, the small-momentum expansion of a single hydrodynamic mode, and of each mode of a sound pair, has a convergence radius that is bounded from below. Second, the diffusivities and the sound attenuation obey two-sided bounds that do not follow from the hydrohedron. Third, saturation of one of the upper bounds with $\tau_\star$ by a mode slower than the front speed fixes a sector of the realization, which decouples from all the other fields. Every bound has a version that depends on the spectral curve alone, and none requires a purely relaxational spectrum or a normal relaxation operator. Table~\ref{tab:bounds} collects these results.

\paragraph{Questions not addressed.} We have left several questions aside, and we only indicate where they start. The first is the space of realizations. The time scale $\tau_\star$ depends on the realization, and our bounds on $D$, $\Gamma_s$ and $R$, which do not, are sharpest with its minimum over the realizations to which they apply. This is $\check\tau_\star$, or $\check\tau_\star^{\rm s}$ for the improved sound bound, and we know it only in special cases (Section~\ref{sec:realization_bounds}). Finding it in general requires understanding the set of admissible realizations of $P$. A similarity $S$ maps a realization $(V,H)$ to the pair $(SVS^{-1},SHS^{-1})$, which has the same spectral curve, so this set decomposes into similarity classes. There can be more than one of them: in the Goldstone model with $\varpi=0$, the realizations of Section~\ref{sec:realization_bounds} with $\beta\neq0$ are not similar to the one with $\beta=0$, because their relaxation operator is not diagonalizable. Two steps are then needed. The first is to characterize the admissible realizations within a class, i.e., the similarities that preserve the conditions \eqref{eq:VH_conditions}, of which the family $(V,S_\vartheta HS_\vartheta^{-1})$ of Section~\ref{sec:realization_dependence} is an example, and to find how $\tau_\star$ varies over them. In the family of Section~\ref{sec:realization_dependence} it varies as much as the window \eqref{eq:tau_window} allows, from $1/\min_n|\Omega_n|$ to $\hat\tau_\star$. This is an example, however, and in general we do not know which values of $\tau_\star$ the admissible realizations of a given $P$ attain. The second is to understand how the classes make up the whole set: how many there are, how $\tau_\star$ varies across them, and in which of them $\check\tau_\star$ is attained.

The second is the relation between a model and its realizations. Theorem~\ref{thm:main} establishes it only at the level of the spectral curve: the two have the same modes, but in general neither the same fields nor the same order in time, and having the same modes does not make two initial-value problems equivalent. Appendix~\ref{sec:hyperbolicity} gives two first-order models with a covariantly stable spectral curve that no constant change of variables brings to the form \eqref{eq:aux_system} with an admissible $(V,H)$, and one of them is only weakly hyperbolic. Carrying the energy estimate and the current of Section~\ref{sec:current} over from the realization to the model therefore requires more than the modes: it requires a map between the solutions of the two systems that loses no information and that is bounded, together with its inverse, uniformly in time in the norms of the estimate. The time-dependent map of Appendix~\ref{sec:hyperbolicity} shows that the second property does not follow from the first: it is invertible, but it costs one derivative. A map with both properties carries the energy estimate over, but the current that it carries over need not be local: the nonlocal map of the same appendix has both properties, and the energy that it gives is nonlocal in the fields of the model. Such a map is immediate when the realization is obtained from the model by an invertible change of variables, as in Maxwell--Cattaneo theory, the Jin--Xin system and MIS sound,\footnote{For $D>0$, $a>v_h^2$ and $\bar\eta>0$, respectively, where the changes of variables of Section~\ref{sec:examples} are invertible.} where the current of Corollary~\ref{cor:current} is the known information or entropy current of the model (Section~\ref{sec:examples}). Conformal BDNK sound is different. It is of second order in time, and we obtained its realization from the spectral curve alone, so that the relation between its fields and those of the realization remains open, and so does the construction of an information current. BDNK theory thus provides a natural arena for further work in this direction.

The third is anisotropy. Our analysis uses a single momentum slice, which suffices for isotropic states. For anisotropic states it applies direction by direction: on every slice $\mathbf k=k\mathbf n$, with $\mathbf n$ a real unit vector, all our bounds hold under their assumptions, with a front speed, hydrodynamic speeds and diffusivities that depend on $\mathbf n$ and the same zero-momentum spectrum. Equilibria in uniform motion are the simplest example~\cite{Gavassino:2026boosts}, for which Lemma~\ref{lem:boost} gives the realization along the boost, where the bounds that assume parity invariance need not apply. A current in all spatial directions, however, would follow from a single system $(\partial_t+V^i\partial_i+H)\psi=0$, with Hermitian $V^i$ and accretive $H$, whose spectral curve is $P(\omega,\mathbf k)$ or, with more fields, a power of it, and determinantal representations of this kind need not exist, not even for the principal part of $P$: in more than three variables there are hyperbolic polynomials that admit none~\cite{Branden:2011}. For the principal part they exist in $2+1$ dimensions, by the Helton--Vinnikov theorem~\cite{Helton:2007,Lewis:2005}. At the price of doubling the fields, i.e., of representing the square of the principal part, this case also covers the states with an axis of symmetry in $3+1$ dimensions, such as superfluids with a nonzero superfluid velocity, magnetohydrodynamics in a uniform magnetic field and anisotropic hydrodynamics with one preferred direction. We refer to~\cite{Helton:2007,Branden:2011,Vinnikov:2026} for the mathematical problems that arise beyond these cases, and for the full polynomial with its dissipative terms.

The fourth is the gradient expansion beyond second order, for which we have only given the Cauchy estimates \eqref{eq:cauchy} and \eqref{eq:cauchy_sound} and the hydrohedron bounds with our lower bound on $R$ in place of $R$. The realization also constrains the phase velocity $\omega(k)/k$ of a hydrodynamic mode at complex momenta, and this leads to sharp bounds on cumulative sums of squared coefficients at every order, saturated by the same models that saturate the diffusivity bounds, which we will present elsewhere.

\paragraph{Holographic generalization.} We believe that our approach has the right structure to generalize to holographic QFTs whose large-$N$, strong-coupling limit admits a description in terms of classical Einstein gravity with a negative cosmological constant, possibly coupled to matter. This generalization requires expressing linearized perturbations of asymptotically anti-de Sitter black branes in the same language, with $V$ and $H$ replaced by operators acting on bulk radial profiles. The main subtleties are finding suitable operator domains, boundary conditions, inner products and norms such that the analog of $V$ remains bounded and self-adjoint and the analog of $H$ remains accretive.

Two features of our results are relevant here. First, the quasinormal modes of a holographic channel typically include a tower with $\Omega_n\sim a\,n$ at large $n$ and $\Im a<0$, such as $a=2\pi T(\pm1-i)$ for the AdS$_5$ black brane~\cite{Kovtun:2005},\footnote{A channel can contain several such towers with different spacings, or none. One tower suffices for what follows, because all the terms $\gamma_n/|\Omega_n|^2$ are nonnegative.} whose terms $\gamma_n/|\Omega_n|^2$ decay like $(-\Im a/|a|^2)/n$. The sum $\sum_n\gamma_n/|\Omega_n|^2$ then diverges. For a mode slower than the front speed, the trace bound of Proposition~\ref{prop:1d} and the gap bound of Corollary~\ref{cor:gap} give no finite upper bound, and the operator-norm time scale $\tau_\star$ becomes the natural candidate for a finite bound. Second, $\tau_\star^{-1}$ is a pseudospectral gap, and quasinormal-mode problems have been found to be strongly non-normal in the channels and norms studied so far~\cite{Arean:2023,Cownden:2024,Carballo:2024,Carballo:2025,Garcia-Farina:2026qug}. Establishing bounded invertibility of the nonhydrodynamic sector, so that $\tau_\star$ is finite, is therefore the key step. We hope to report on progress in this direction in the near future.

\section*{Acknowledgments}

We thank Lorenzo Gavassino and Michal P. Heller for discussions. This work has received funding from the European Research Council (ERC) under the European Union’s Horizon Europe research and innovation programme (grant number: 101089093 / project acronym: High-TheQ). Views and opinions expressed are however those of the authors only and do not necessarily reflect those of the European Union or the European Research Council. Neither the European Union nor the granting authority can be held responsible for them. 

Agentic AI (GPT--6.2 Astra and Claude Fable 5.2) assisted with literature searches and several mathematical arguments, and provided a cross-check of all results independent of the one carried out by the author. 

\appendix

\section[Covariantly stable models that are not dissipative symmetric-hyperbolic systems]{Covariantly stable models that are not\\ dissipative symmetric-hyperbolic systems}
\label{sec:hyperbolicity}

The covariantly stable polynomial spectral curves considered in this work are those of symmetric-hyperbolic systems with dissipative relaxation terms, but a model with such a spectral curve need not be such a system, not even after a constant change of variables. This appendix gives the two simplest examples. Both are models of first order with two fields,
\begin{equation}\label{eq:first_order_model}
\partial_t\varphi+A_1\partial_x\varphi+A_0\varphi=0 ,
\end{equation}
with spectral curve $\det(-i\omega\Id+ikA_1+A_0)$.

\paragraph{Dissipative symmetrizers.} Suppose that an invertible constant change of variables $\psi=Q\varphi$ brings such a model to the form \eqref{eq:aux_system} with an admissible pair $(V,H)$, where $V=QA_1Q^{-1}$ and $H=QA_0Q^{-1}$. Then the matrix $\Sigma_\varphi\equiv Q^\dagger Q$ is positive definite, because $\varphi^\dagger\Sigma_\varphi\varphi=\norm{Q\varphi}^2$ vanishes only for $\varphi=0$, and it obeys
\begin{equation}\label{eq:symmetrizer}
\Sigma_\varphi A_1=A_1^\dagger\Sigma_\varphi,\qquad \Sigma_\varphi A_0+A_0^\dagger\Sigma_\varphi\succeq0 .
\end{equation}
The first relation holds because $V$ is Hermitian, since $\Sigma_\varphi A_1=Q^\dagger VQ$, and the second because $H$ is accretive, since $\Sigma_\varphi A_0+A_0^\dagger\Sigma_\varphi=2\,Q^\dagger(\Re H)\,Q$. We call a Hermitian matrix that obeys \eqref{eq:symmetrizer} a dissipative symmetrizer of the model. The first condition makes the quadratic form $\varphi^\dagger\Sigma_\varphi\varphi$ compatible with the fluxes: the flux terms in its time derivative combine into a total derivative. With the second, the current with density $\varphi^\dagger\Sigma_\varphi\varphi$ and flux $\varphi^\dagger\Sigma_\varphi A_1\varphi$ has nonpositive divergence, by the computation in the proof of Corollary~\ref{cor:current}, and it provides an energy estimate when $\Sigma_\varphi$ is positive definite.

A constant change of variables to an admissible realization therefore requires a positive definite dissipative symmetrizer,\footnote{The converse also holds: if $\Sigma_\varphi$ is a positive definite dissipative symmetrizer and the eigenvalues of $A_1$ lie in $[-1,1]$, then $Q=\Sigma_\varphi^{1/2}$ brings the model to the form \eqref{eq:aux_system} with an admissible pair.} and neither of the two models below has one. Both examples follow the same steps. The spectral curve of the model is covariantly stable, and we first display an admissible realization of it. We then solve \eqref{eq:symmetrizer} for the model and find that all its positive semidefinite solutions have a zero eigenvalue, so that no invertible $Q$ exists. In the first example the obstruction is the first condition in \eqref{eq:symmetrizer}, i.e., $V$. In the second, the first condition has positive definite solutions, and the obstruction is the second condition, i.e., $H$. Last, we describe the maps that do relate the model to its admissible realization, and what they cost.

\paragraph{First example: fluxes that cannot be symmetrized.} For real $\lambda$ with $|\lambda|\leq1$, consider the model
\begin{equation}\label{eq:weak}
\partial_t\varphi_1+\lambda\,\partial_x\varphi_1+\partial_x\varphi_2=0,\qquad \partial_t\varphi_2+\lambda\,\partial_x\varphi_2=0 ,
\end{equation}
with $A_1=\left(\begin{smallmatrix}\lambda&1\\0&\lambda\end{smallmatrix}\right)$ and $A_0=0$. Its spectral curve is $P=(-i\omega+ik\lambda)^2$.

\proofitem{Admissible realization.} The spectral curve $P$ is covariantly stable. By Corollary~\ref{cor:principal}, both eigenvalues of $V$ are equal to the characteristic speed $\lambda$, so an admissible realization has $V=\lambda\,\Id_2$. By Lemma~\ref{lem:kernel}(i), $\dim\ker H$ is the multiplicity of the root $\omega=0$ of $P(\omega,0)=(-i\omega)^2$. Hence $\dim\ker H=2$, i.e., $H=0$. The only admissible realization is thus the system
\begin{equation}\label{eq:strong}
\partial_t\psi_1+\lambda\,\partial_x\psi_1=0,\qquad \partial_t\psi_2+\lambda\,\partial_x\psi_2=0 .
\end{equation}

\proofitem{Obstruction.} Since $A_0=0$, the second condition in \eqref{eq:symmetrizer} holds for every $\Sigma_\varphi$. The Hermitian matrices with $\Sigma_\varphi A_1=A_1^\dagger\Sigma_\varphi$ are $\Sigma_\varphi=\left(\begin{smallmatrix}0&q\\q&r\end{smallmatrix}\right)$ with real $q$ and $r$, by the entries $(1,2)$ and $(2,2)$ of this condition. They are positive semidefinite only for $q=0$ and $r\geq0$, because their first diagonal entry vanishes. Every positive semidefinite dissipative symmetrizer is thus a nonnegative multiple of $\mathrm{diag}(0,1)$, which has a zero eigenvalue, and no invertible $Q$ exists. The obstruction is $V$: a Hermitian $V=QA_1Q^{-1}$ would make $A_1$ diagonalizable, which it is not. The current that is left, with density $|\varphi_2|^2$, does not control $\varphi_1$.

\proofitem{Comparison with the admissible realization.} Table~\ref{tab:hyperbolicity} compares the model \eqref{eq:weak} with its admissible realization \eqref{eq:strong}. They have the same modes and the same signal speed, so the spectral curve cannot tell them apart: they differ in the eigenvectors at the double root, not in the frequencies. The entries of the table for \eqref{eq:weak} are obtained as follows.

\begin{table}[!ht]
\centering
\small
\renewcommand{\arraystretch}{1.5}
\begin{tabular}{@{}>{\raggedright\arraybackslash}p{0.25\textwidth}>{\raggedright\arraybackslash}p{0.29\textwidth}>{\raggedright\arraybackslash}p{0.38\textwidth}@{}}
\toprule
 & System \eqref{eq:strong} & Model \eqref{eq:weak} \\
\midrule
Plane waves at $k\neq0$ & two, with $\omega=\lambda k$ & one, $\varphi\propto(1,0)$, with $\omega=\lambda k$ \\
General solution & $\psi_i=f_i(x-\lambda t)$ & $\varphi_2=g(x-\lambda t)$, \newline $\varphi_1=f(x-\lambda t)-t\,g'(x-\lambda t)$ \\
Growth & none & linear in $t$, at a rate proportional to $|k|$ \\
Signal speed & $|\lambda|$ & $|\lambda|$ \\
Initial-value problem & well posed in $L^2$ & solvable with the loss of one derivative \\
Positive semidefinite dissipative symmetrizers & every $\Sigma\succeq0$ & the nonnegative multiples of $\mathrm{diag}(0,1)$ \\
Lower-order terms & it remains well posed & it can become ill posed \\
\bottomrule
\end{tabular}
\caption{A strongly and a weakly hyperbolic system with the spectral curve $P=(-i\omega+ik\lambda)^2$.}
\label{tab:hyperbolicity}
\end{table}

\proofitem{Solutions.} At $k\neq0$ and $\omega=\lambda k$, the kernel of $-i\omega\Id+ikA_1$ is spanned by $(1,0)$, which gives the only plane wave. The second equation in \eqref{eq:weak} gives $\varphi_2=g(x-\lambda t)$, and the first, $(\partial_t+\lambda\partial_x)\varphi_1=-g'(x-\lambda t)$, then gives $\varphi_1=f(x-\lambda t)-t\,g'(x-\lambda t)$, with signal speed $|\lambda|$. At a given real $k\neq0$, the second solution is $\varphi=(-ikt,1)\,e^{ik(x-\lambda t)}$. It grows linearly in time with $\Im\omega=0$, which covariant stability does not see.

\proofitem{The initial-value problem.} Since $f=\varphi_1(0,\cdot)$ and $g=\varphi_2(0,\cdot)$, the general solution gives $\norm{\varphi_1(t)}\leq\norm{\varphi_1(0)}+t\,\norm{\partial_x\varphi_2(0)}$ in $L^2$, with equality for $\varphi_1(0)=0$. As a consequence, $\norm{\varphi(t)}$ is bounded by the initial data only together with their first derivative, which is the analytic counterpart of \eqref{eq:weak} being weakly but not strongly hyperbolic: the eigenvalues of $A_1$ are real, but $A_1$ is not diagonalizable. Lower-order terms can make \eqref{eq:weak} ill posed: adding $\varepsilon\,\varphi_1$, with real $\varepsilon\neq0$, to its second equation gives $(\omega-\lambda k)^2=-i\varepsilon k$, so that for real $k\neq0$ one of the two modes grows exponentially, with rate $\Im\omega=\sqrt{|\varepsilon k|/2}$, which is unbounded in $k$.

\proofitem{Maps between the two systems.} Maps with derivatives and constant coefficients do not replace the missing $Q$: in either direction, they lose at least one of the two arbitrary profiles of the general solution. If $\psi=Q\varphi$, with $Q$ now a matrix of differential operators with constant coefficients, maps the solutions of \eqref{eq:weak} to solutions of \eqref{eq:strong}, then $(\partial_t+\lambda\partial_x)\psi_i=-Q_{i1}\,\partial_x\varphi_2$ must vanish for all solutions. Hence $Q_{i1}$ is a multiple of $\partial_t+\lambda\partial_x$, and on solutions $\psi$ depends only on $\varphi_2$. Conversely, if $\varphi=R\psi$ maps the solutions of \eqref{eq:strong} to solutions of \eqref{eq:weak}, then $\varphi_1$ is a function of $x-\lambda t$, and the first equation in \eqref{eq:weak} gives $\partial_x\varphi_2=0$: the map reaches only solutions with constant $\varphi_2$. A map whose coefficients depend on time does exist, $\psi_1=\varphi_1+t\,\partial_x\varphi_2$ and $\psi_2=\varphi_2$, but it costs one derivative, as in Table~\ref{tab:hyperbolicity}.

\paragraph{Second example: symmetric fluxes without a dissipative relaxation term.} A strongly hyperbolic model need not have a positive definite dissipative symmetrizer either. Consider the model
\begin{equation}\label{eq:oneway}
\partial_t\varphi_1+\lambda_1\partial_x\varphi_1+b\,\varphi_2=0,\qquad \partial_t\varphi_2+\lambda_2\partial_x\varphi_2+d\,\varphi_2=0 ,
\end{equation}
with real $\lambda_1\neq\lambda_2$ in $[-1,1]$, $b\neq0$ and $d>0$, so that $A_1=\mathrm{diag}(\lambda_1,\lambda_2)$ and $A_0=\left(\begin{smallmatrix}0&b\\0&d\end{smallmatrix}\right)$. The field $\varphi_2$ is damped and evolves on its own, and it acts as a source for $\varphi_1$.

\proofitem{Admissible realization.} The spectral curve is $(-i\omega+ik\lambda_1)(-i\omega+ik\lambda_2+d)$, which is covariantly stable and does not depend on $b$. The system with $b=0$, in which the two fields decouple, is an admissible realization of it, with $V=\mathrm{diag}(\lambda_1,\lambda_2)$ and $H=\mathrm{diag}(0,d)$.

\proofitem{Obstruction.} The first condition in \eqref{eq:symmetrizer} is no obstruction here. Since $\lambda_1\neq\lambda_2$, the Hermitian matrices with $\Sigma_\varphi A_1=A_1^\dagger\Sigma_\varphi$ are $\Sigma_\varphi=\mathrm{diag}(\sigma_1,\sigma_2)$, which are positive definite for $\sigma_{1,2}>0$. For them,
\begin{equation}
\Sigma_\varphi A_0+A_0^\dagger\Sigma_\varphi=\begin{pmatrix}0&\sigma_1b\\ \sigma_1\bar b&2\sigma_2d\end{pmatrix}
\end{equation}
is positive semidefinite only for $\sigma_1=0$, because its first diagonal entry vanishes. Every positive semidefinite dissipative symmetrizer is thus a nonnegative multiple of $\mathrm{diag}(0,1)$, which has a zero eigenvalue, and no invertible $Q$ exists. The obstruction is $H$: the fluxes are symmetric, but the relaxation term is not dissipative in any of the positive definite quadratic forms compatible with them. The quadratic form that is left, $\sigma_2|\varphi_2|^2$, does not see $\varphi_1$. For $\sigma_2>0$, a matrix $Q$ with $Q^\dagger Q=\mathrm{diag}(0,\sigma_2)$ retains only $\varphi_2$, whose equation has the spectral curve $-i\omega+ik\lambda_2+d$: the hydrodynamic mode $\omega=\lambda_1k$, whose plane waves are $\varphi\propto(1,0)$, is lost.

\proofitem{The positive definite quadratic forms can increase.} The positive definite quadratic forms compatible with the fluxes are $\sigma_1|\varphi_1|^2+\sigma_2|\varphi_2|^2$ with $\sigma_{1,2}>0$, and on solutions they obey
\begin{equation}\label{eq:balance_example}
\partial_t\big(\varphi^\dagger\Sigma_\varphi\varphi\big)+\partial_x\big(\varphi^\dagger\Sigma_\varphi A_1\varphi\big)=-2\sigma_2d\,|\varphi_2|^2-2\sigma_1\Re\big(b\,\bar\varphi_1\varphi_2\big) .
\end{equation}
The first term on the right-hand side is the damping of $\varphi_2$. The second comes from the source $-b\,\varphi_2$ in the equation for $\varphi_1$. It has no definite sign and it is linear in $\varphi_2$, so it can dominate the first one when $\varphi_2$ is small: for $\varphi_2=-\alpha\,\bar b\,\varphi_1$ with $0<\alpha<\sigma_1/(\sigma_2d)$, the right-hand side is $2\alpha|b|^2(\sigma_1-\alpha\sigma_2d)|\varphi_1|^2>0$. Whatever the values of $\sigma_{1,2}$, there are thus initial data for which $\int\varphi^\dagger\Sigma_\varphi\varphi\,\d x$ increases. This is not an instability: $\varphi_2$ decays as $e^{-dt}$ and acts as a source for $\varphi_1$, so that, by variation of constants, $\norm{\varphi_1(t)}\leq\norm{\varphi_1(0)}+|b|\int_0^t\norm{\varphi_2(s)}\,\d s\leq\norm{\varphi_1(0)}+(|b|/d)\norm{\varphi_2(0)}$ in $L^2$. The solutions are bounded by their initial data, but none of these quadratic forms decreases monotonically.

\proofitem{Origin of the obstruction.} It is a mismatch between the equilibrium states and the conserved density. The homogeneous static solutions are $\varphi\propto(1,0)$, which spans $\ker A_0$, and the conserved density is $d\,\varphi_1-b\,\varphi_2=\mathbf u^\dagger\varphi$, with $\mathbf u=(d,-\bar b)$ spanning $\ker A_0^\dagger$. In an admissible realization the two kernels coincide, and a positive definite dissipative symmetrizer maps $\ker A_0$ onto $\ker A_0^\dagger$: Lemma~\ref{lem:kernel}, applied to the accretive matrix $\Sigma_\varphi A_0$, gives $\ker(\Sigma_\varphi A_0)=\ker(A_0^\dagger\Sigma_\varphi)$. No invertible diagonal matrix maps $(1,0)$ to a multiple of $(d,-\bar b)$. In physical terms, the coupling between the two fields is one-way. In the variables $(d\,\varphi_1-b\,\varphi_2,\varphi_2)$ the relaxation matrix is $\mathrm{diag}(0,d)$, which is dissipative, but the flux matrix is $\left(\begin{smallmatrix}\lambda_1&b(\lambda_1-\lambda_2)\\0&\lambda_2\end{smallmatrix}\right)$: the relaxing field enters the flux of the conserved density, while the gradient of the density does not enter the equation for the relaxing field. Such a coupling does not contribute to the determinant, so the spectral curve does not see it, whereas the flux couplings of an admissible realization are reciprocal, because $V$ is Hermitian.

\proofitem{A nonlocal map.} The model is related to its admissible realization with $b=0$ by a map that is nonlocal, but bounded in $L^2$ together with its inverse. The operator $K\equiv[d+(\lambda_2-\lambda_1)\partial_x]^{-1}$ multiplies the Fourier transform by $[d+i(\lambda_2-\lambda_1)k]^{-1}$. It is therefore bounded in $L^2$, and its operator norm, $\norm{K}\equiv\sup_{f\neq0}\norm{Kf}/\norm{f}$ with $\norm{f}$ the $L^2$ norm, is the supremum of the modulus of this factor over real $k$, which is its value at $k=0$: $\norm{K}=1/d$. The fields $\psi_1=\varphi_1-b\,K\varphi_2$ and $\psi_2=\varphi_2$ solve the system with $b=0$, because the second equation of the model is $(\partial_t+\lambda_1\partial_x)\varphi_2=-K^{-1}\varphi_2$. The inverse map is $\varphi_1=\psi_1+b\,K\psi_2$ and $\varphi_2=\psi_2$. Let $E\equiv\int(|\psi_1|^2+|\psi_2|^2)\,\d x$, $\norm{\varphi}^2\equiv\int(|\varphi_1|^2+|\varphi_2|^2)\,\d x$ and $\beta\equiv|b|/d$. Then
\begin{equation}\label{eq:nonlocal_energy}
\frac{\d E}{\d t}=-2d\int|\varphi_2|^2\,\d x\leq0,\qquad (1+\beta)^{-2}\norm{\varphi}^2\leq E\leq(1+\beta)^{2}\norm{\varphi}^2 .
\end{equation}
The first relation holds because, in the system with $b=0$, $|\psi_1|^2$ is transported with speed $\lambda_1$, while $\partial_t|\psi_2|^2+\lambda_2\partial_x|\psi_2|^2=-2d\,|\psi_2|^2$ with $\psi_2=\varphi_2$. The second holds because $\norm{b\,K}=\beta$, so that $\norm{\psi_1}\leq\norm{\varphi_1}+\beta\norm{\varphi_2}$ and $\norm{\varphi_1}\leq\norm{\psi_1}+\beta\norm{\psi_2}$: the map and its inverse have operator norm at most $1+\beta$. Hence $E$ is a positive definite quadratic form of the model that does not increase, and $\sqrt E$ is equivalent to the $L^2$ norm, which gives the energy estimate $\norm{\varphi(t)}\leq(1+\beta)^2\norm{\varphi(0)}$. It is, however, nonlocal in $\varphi$. Unlike the time-dependent map of the first example, this map costs no derivative: the model keeps the energy estimate of its admissible realization, with an energy that is not local in the fields.\footnote{A local current with nonpositive divergence exists at the cost of one derivative. With $C\equiv K^{-1}=d+(\lambda_2-\lambda_1)\partial_x$, the fields $u=C\varphi_1-b\,\varphi_2$ and $v=C\varphi_2$ solve the system with $b=0$, so that $\partial_t(|u|^2+|v|^2)+\partial_x(\lambda_1|u|^2+\lambda_2|v|^2)=-2d\,|v|^2$, and $\int(|u|^2+|v|^2)\,\d x$ is equivalent to the square of the $H^1$ norm of $\varphi$.}

\section{Saturation of the trace bounds}
\label{sec:trace_examples}

The models of Section~\ref{sec:examples} that saturate the trace bounds saturate the bounds with $\tau_\star$ as well, so that, for modes strictly slower than the front speed, a block of Proposition~\ref{prop:rigidity} decouples in each of them: Maxwell--Cattaneo theory, the linearized Jin--Xin system and each factor of the Goldstone model for a single mode, the pair of Jin--Xin systems of Section~\ref{sec:sound_sharp} for sound, and MIS sound for sound with a purely hydrodynamic flux. In this appendix we deform one model for each case of Proposition~\ref{prop:trace_saturation}, in such a way that the trace bound remains saturated, the bound with $\tau_\star$ does not, and the spectral curve becomes irreducible. The conditions of Proposition~\ref{prop:trace_saturation} involve $H$ only through $\Re(H_{nh}^{-1})$, and accordingly we deform only the relaxation operator: the matrix $V$ is that of the original model, extended by a row and a column of zeros when a nonhydrodynamic field is added. Throughout, $s=-i\omega$. Since the spectral curve of a direct sum is the product of the spectral curves of its blocks, no realization of an irreducible spectral curve is a direct sum, and in this sense nothing decouples.

\subsection{A diffusive mode}
\label{sec:trace_MC}

In Maxwell--Cattaneo theory (Section~\ref{sec:MC}), the flux $q$ of the conserved density $\rho$ relaxes at the rate $1/\tau$. With $\nu^2=D/\tau$, its equations \eqref{rho_eq} and \eqref{q_eq} read
\begin{equation}\label{eq:trace_MC_original}
\partial_t\rho+\partial_xq=0,\qquad \partial_tq+\nu^2\partial_x\rho=-\frac{q}{\tau} .
\end{equation}
Suppose instead that the flux is not damped directly, but is coupled with a frequency $\varpi>0$ to a second nonhydrodynamic field $\chi$, which relaxes at the rate $2\gamma>0$,
\begin{equation}\label{eq:trace_MC_eqs}
\partial_t\rho+\partial_xq=0,\qquad \partial_tq+\nu^2\partial_x\rho=\varpi\,\chi,\qquad \partial_t\chi+2\gamma\,\chi=-\varpi\,q .
\end{equation}
Eliminating $\chi$ gives a relaxation equation for the flux that is of second order in time,
\begin{equation}\label{eq:trace_MC_flux}
\partial_t^2q+2\gamma\,\partial_tq+\varpi^2q=-\nu^2\,(\partial_t+2\gamma)\,\partial_x\rho .
\end{equation}
A homogeneous flux thus behaves as a damped oscillator, and for slow variations \eqref{eq:trace_MC_flux} reduces to Fick's law, $q=-D\,\partial_x\rho$ with $D=2\gamma\nu^2/\varpi^2$. Maxwell--Cattaneo theory is recovered when $\chi$ relaxes fast, i.e., for $\gamma\to\infty$ at fixed $\tau\equiv2\gamma/\varpi^2$: then $\chi\to-\varpi q/(2\gamma)$, and the second equation in \eqref{eq:trace_MC_eqs} becomes the second equation in \eqref{eq:trace_MC_original}.

For $\nu>0$, and with $\psi=(\rho,q/\nu,\chi/\nu)$, the equations \eqref{eq:trace_MC_eqs} take the form \eqref{eq:aux_system} with
\begin{equation}\label{eq:trace_example}
V=\begin{pmatrix}0&\nu&0\\ \nu&0&0\\ 0&0&0\end{pmatrix},\qquad H=0\oplus H_{nh},\qquad H_{nh}=\begin{pmatrix}0&-\varpi\\ \varpi&2\gamma\end{pmatrix},
\end{equation}
which is the realization \eqref{eq:MC_VH} of Maxwell--Cattaneo theory with one more field and a new relaxation operator. Since $\norm{V}=\nu$ and $\Re H_{nh}=\mathrm{diag}(0,2\gamma)\succeq0$, it is admissible if and only if $\nu\leq1$. The hydrodynamic sector is one-dimensional, with $v_h=0$ and
\begin{equation}\label{eq:trace_example_B}
\Phi=\begin{pmatrix}\nu\\0\end{pmatrix},\qquad H_{nh}^{-1}=\frac{1}{\varpi^2}\begin{pmatrix}2\gamma&\varpi\\ -\varpi&0\end{pmatrix},\qquad \Re(H_{nh}^{-1})=\frac{2\gamma}{\varpi^2}\begin{pmatrix}1&0\\ 0&0\end{pmatrix}.
\end{equation}
The conditions \eqref{eq:trace_criterion_one} of Proposition~\ref{prop:trace_saturation}(i) hold: $\norm{\Phi}^2=\nu^2$, and $\Re(H_{nh}^{-1})=\mathbf w\mathbf w^\dagger$ with $\mathbf w=(\sqrt{2\gamma}/\varpi,0)^{\top}$, which is proportional to $\Phi$. The nonhydrodynamic frequencies are the roots of $\Omega^2+2i\gamma\,\Omega-\varpi^2=0$,
\begin{equation}\label{eq:trace_example_Omega}
\Omega_\pm=-i\gamma\pm\sqrt{\varpi^2-\gamma^2} .
\end{equation}
Both are damped, and for $\varpi>\gamma$ they are not imaginary. Since $\sum_n\gamma_n/|\Omega_n|^2=\tr\Re(H_{nh}^{-1})$ by \eqref{eq:trace_estimate}, and $\tau_\star^2$ is the larger eigenvalue of $(H_{nh}^{-1})^\dagger H_{nh}^{-1}$,
\begin{equation}\label{eq:trace_example_D}
D=\Phi^\dagger H_{nh}^{-1}\Phi=\frac{2\gamma\,\nu^2}{\varpi^2}=\nu^2\sum_n\frac{\gamma_n}{|\Omega_n|^2}<\nu^2\tau_\star ,\qquad \tau_\star=\hat\tau_\star=\frac{\gamma+\sqrt{\gamma^2+\varpi^2}}{\varpi^2} .
\end{equation}
The trace bound in \eqref{eq:trace_bound} is thus saturated, and the bound with $\tau_\star$ is not, in this or in any other admissible realization of the same spectral curve (Section~\ref{sec:saturation}). The ratio of the two sides of the latter,
\begin{equation}\label{eq:trace_example_ratio}
\frac{D}{\nu^2\tau_\star}=\frac{2}{1+\sqrt{1+\varpi^2/\gamma^2}} ,
\end{equation}
tends to one in the Maxwell--Cattaneo limit, where $\varpi^2/\gamma^2=2/(\gamma\tau)\to0$. The spectral curve,
\begin{equation}\label{eq:trace_example_P}
P=s\,(s^2+2\gamma s+\varpi^2)+\nu^2k^2\,(s+2\gamma) ,
\end{equation}
is irreducible: the diffusive mode and the two nonhydrodynamic modes are the three branches of a single algebraic function $\omega(k)$.

\subsection{A pair of sound modes}
\label{sec:trace_sound}

In the model of Section~\ref{sec:sound_sharp}, the fluxes of the conserved densities $e$ and $m$ contain the nonhydrodynamic fields $q$ and $\pi$, which relax with the same time $\tau$. Let them relax with different times, $\tau_q$ and $\tau_\pi$,
\begin{equation}\label{eq:trace_sound_eqs}
\begin{aligned}
&\partial_te+\partial_x(c_sm+q)=0,&\qquad &\tau_q\,\partial_tq+q=-\phi^2\tau_q\,\partial_xe+c_s\tau_q\,\partial_x\pi,\\
&\partial_tm+\partial_x(c_se+\pi)=0,&\qquad &\tau_\pi\,\partial_t\pi+\pi=-\phi^2\tau_\pi\,\partial_xm+c_s\tau_\pi\,\partial_xq,
\end{aligned}
\end{equation}
with $c_s>0$, $\phi>0$ and $\tau_q,\tau_\pi>0$. For $\tau_q=\tau_\pi=\tau$ and $\phi^2=D/\tau$, these are the equations of Section~\ref{sec:sound_sharp}. With $\psi=(e,m,q/\phi,\pi/\phi)$, they take the form \eqref{eq:aux_system} with
\begin{equation}\label{eq:trace_example_sound}
V=\begin{pmatrix}0&c_s&\phi&0\\ c_s&0&0&\phi\\ \phi&0&0&-c_s\\ 0&\phi&-c_s&0\end{pmatrix},\qquad H=\mathrm{diag}\big(0,0,\tau_q^{-1},\tau_\pi^{-1}\big) .
\end{equation}
Since $V^2=\nu^2\Id_4$ with $\nu^2=c_s^2+\phi^2$, this realization is admissible if and only if $c_s^2+\phi^2\leq1$. The equations are real, and the spectral curve,
\begin{equation}\label{eq:trace_example_sound_P}
P=\Big(s^2+\frac{s}{\tau_q}+\nu^2k^2\Big)\Big(s^2+\frac{s}{\tau_\pi}+\nu^2k^2\Big)+\frac{c_s^2k^2}{\tau_q\tau_\pi} ,
\end{equation}
is even in $k$, so that Proposition~\ref{prop:sound}(b) applies, with
\begin{equation}\label{eq:trace_example_sound_sectors}
V_h=\begin{pmatrix}0&c_s\\ c_s&0\end{pmatrix},\qquad \Phi=\phi\,\Id_2,\qquad H_{nh}=\mathrm{diag}\big(\tau_q^{-1},\tau_\pi^{-1}\big),\qquad \Omega_n=-\frac{i}{\tau_q},\ -\frac{i}{\tau_\pi} .
\end{equation}
Here $\Phi\Phi^\dagger=(\nu^2-c_s^2)\,\Id_2$, so the condition \eqref{eq:trace_criterion} of Proposition~\ref{prop:trace_saturation}(ii) holds whatever the relaxation operator is, and $\Re(H_{nh}^{-1})=\mathrm{diag}(\tau_q,\tau_\pi)$ has rank two. Accordingly,
\begin{equation}\label{eq:trace_example_sound_Gamma}
\Gamma_s=\tr\mathcal D=\phi^2\,(\tau_q+\tau_\pi)=(\nu^2-c_s^2)\sum_n\frac{\gamma_n}{|\Omega_n|^2}\leq2\,(\nu^2-c_s^2)\,\tau_\star ,\qquad \tau_\star=\max\{\tau_q,\tau_\pi\} .
\end{equation}
The trace bound in \eqref{eq:sound_general} is saturated for all $\tau_q$ and $\tau_\pi$, and the bound with $\tau_\star$ only for $\tau_q=\tau_\pi$. For $\tau_q\neq\tau_\pi$ no other admissible realization saturates it either, since $\tau_\star\geq1/\min_n|\Omega_n|=\max\{\tau_q,\tau_\pi\}$ in all of them by \eqref{eq:tau_window}. For $\tau_q=\tau_\pi$, the curve \eqref{eq:trace_example_sound_P} is the product of the two Jin--Xin curves $P_\pm$ of Section~\ref{sec:sound_sharp}. For $\tau_q\neq\tau_\pi$ it is irreducible: the two sound modes and the two nonhydrodynamic modes are the four branches of a single algebraic function. In this example $V$ and $H$ are real symmetric, so the spectrum is purely relaxational and the relaxation operator is normal. The fact that nothing decouples is therefore not tied to a non-normal relaxation operator.

\subsection{Sound with a purely hydrodynamic flux}
\label{sec:trace_MIS}

In MIS sound with a general speed of sound (Section~\ref{sec:MIS}), the shear stress $\pi$ relaxes at the rate $1/\tau_\pi$. With $\phi^2=4\bar\eta/(3\tau_\pi)$, its equations read
\begin{equation}\label{eq:trace_MIS_original}
\partial_t\delta\E+w_0\,\partial_x\delta u=0,\qquad
w_0\,\partial_t\delta u+\partial_x(c_s^2\,\delta\E+w_0\,\pi)=0,\qquad
\partial_t\pi+\phi^2\partial_x\delta u=-\frac{\pi}{\tau_\pi} .
\end{equation}
As in Section~\ref{sec:trace_MC}, suppose instead that the shear stress is damped through its coupling to a second nonhydrodynamic field $\chi$, i.e., replace the third equation by
\begin{equation}\label{eq:trace_MIS_eqs}
\partial_t\pi+\phi^2\partial_x\delta u=\varpi\,\chi,\qquad \partial_t\chi+2\gamma\,\chi=-\varpi\,\pi .
\end{equation}
Eliminating $\chi$ gives
\begin{equation}\label{eq:trace_MIS_stress}
\partial_t^2\pi+2\gamma\,\partial_t\pi+\varpi^2\pi=-\phi^2\,(\partial_t+2\gamma)\,\partial_x\delta u ,
\end{equation}
which for slow variations reduces to the constitutive relation $\pi=-\tfrac43\bar\eta\,\partial_x\delta u$ with $\tfrac43\bar\eta=2\gamma\phi^2/\varpi^2$, and MIS sound is recovered for $\gamma\to\infty$ at fixed $\tau_\pi\equiv2\gamma/\varpi^2$.

For $c_s>0$ and $\phi>0$, and with $\psi=(c_s\delta\E/w_0,\ \delta u,\ \pi/\phi,\ \chi/\phi)$, the equations take the form \eqref{eq:aux_system} with
\begin{equation}\label{eq:trace_example_flux}
V=\begin{pmatrix}0&c_s&0&0\\ c_s&0&\phi&0\\ 0&\phi&0&0\\ 0&0&0&0\end{pmatrix},\qquad H=0\oplus H_{nh} ,
\end{equation}
where $H_{nh}$ is the matrix in \eqref{eq:trace_example}, acting on the last two components. The first block of $V$ is the matrix $V_{\rm s}$ of \eqref{eq:MIS_block}, with $\phi_s=\phi$, and the realization is admissible if and only if $\nu^2=c_s^2+\phi^2\leq1$. The equations are real, the spectral curve,
\begin{equation}\label{eq:trace_example_flux_P}
P=s^2\,(s^2+2\gamma s+\varpi^2)+k^2\big[\nu^2(s^2+2\gamma s+\varpi^2)-\phi^2\varpi^2\big] ,
\end{equation}
is even in $k$, and \eqref{eq:sound_structure} holds with $\mathbf e_1$ the first basis vector, as in MIS theory: the flux of the energy density is purely hydrodynamic. Proposition~\ref{prop:sound}(c) therefore applies, with $\Phi\mathbf e_2=(\phi,0)^{\top}$ and $\Re(H_{nh}^{-1})$ as in \eqref{eq:trace_example_B}, and the conditions \eqref{eq:trace_criterion_flux} of Proposition~\ref{prop:trace_saturation}(iii) hold. Hence
\begin{equation}\label{eq:trace_example_flux_Gamma}
\Gamma_s=(\Phi\mathbf e_2)^\dagger H_{nh}^{-1}(\Phi\mathbf e_2)=\frac{2\gamma\,\phi^2}{\varpi^2}=(\nu^2-c_s^2)\sum_n\frac{\gamma_n}{|\Omega_n|^2}<(\nu^2-c_s^2)\,\tau_\star ,
\end{equation}
with $\tau_\star=\hat\tau_\star$ as in \eqref{eq:trace_example_D}. The trace bound in \eqref{eq:sound_special} is saturated, and the bound with $\tau_\star$ is not, in this or in any other admissible realization that satisfies \eqref{eq:sound_structure} (Section~\ref{sec:saturation}). As in \eqref{eq:trace_example_ratio}, the ratio $\Gamma_s/[(\nu^2-c_s^2)\,\tau_\star]$ tends to one in the MIS limit. The curve \eqref{eq:trace_example_flux_P} is again irreducible: the two sound modes and the two nonhydrodynamic modes are the four branches of a single algebraic function.

\bibliographystyle{JHEP}
\bibliography{refs}

\end{document}